\documentclass{article}
\newcommand{\PaperSupplement}{%
  \clearpage
  \appendix
  \phantomsection
  \addcontentsline{toc}{section}{Supplementary material}%
  \section*{Supplementary material}%
  \setcounter{table}{0}\setcounter{figure}{0}\setcounter{equation}{0}%
  \renewcommand{\theHtable}{supp.\arabic{table}}%
  \renewcommand{\theHfigure}{supp.\arabic{figure}}%
  \renewcommand{\theHequation}{supp.\arabic{equation}}%
  \ifdefined%
  \clearpage
  \appendix
  \phantomsection
  \addcontentsline{toc}{section}{Supplementary material}%
  \section*{Supplementary material}%
  \setcounter{table}{0}\setcounter{figure}{0}\setcounter{equation}{0}%
  \renewcommand{\theHtable}{supp.\arabic{table}}%
  \renewcommand{\theHfigure}{supp.\arabic{figure}}%
  \renewcommand{\theHequation}{supp.\arabic{equation}}%
  \ifdefined\PaperSupplement
\let\StartSupportingInformation\relax
\let\EndSupportingInformation\relax
\else
\documentclass{article}
\PassOptionsToPackage{numbers,sort&compress}{natbib}
\PassOptionsToPackage{hyphens}{url}
\usepackage[preprint]{neurips_2026}
\usepackage[T1]{fontenc}
\newcommand{\modelname}[1]{#1}

\usepackage{amsmath,booktabs,graphicx,array,multirow,float,longtable}
\makeatletter
\setlength{\@fptop}{0pt}
\setlength{\@fpsep}{12pt plus 2pt minus 2pt}
\makeatother
\setcounter{topnumber}{4}
\setcounter{totalnumber}{4}
\usepackage{microtype}
\usepackage[draft]{hyperref}
\providecommand{\doi}[1]{\href{https://doi.org/#1}{doi: \nolinkurl{#1}}}
\input{styles/table_style}
\newcommand{\PaperTitle}{Benchmarking large language models for antibody binding prediction with BaGround}

\hypersetup{pdftitle={\PaperTitle}}
\ifdefined\pdfinfo\pdfinfo{/Title (\PaperTitle)}\fi
\ifdefined\XeTeXversion\AtBeginDocument{}\fi

\newcommand{\StartSupportingInformation}{%
  \begin{document}%
  \section*{Supplementary material}%
  \noindent\textit{\PaperTitle}\par}
\newcommand{\EndSupportingInformation}{%
  \bibliographystyle{baground-numeric}\bibliography{1reference}\end{document}}
\fi
\StartSupportingInformation
\suppressfloats[t] 
\raggedbottom
\renewcommand{\thetable}{S\arabic{table}}
\renewcommand{\thefigure}{S\arabic{figure}}
\renewcommand{\theequation}{S\arabic{equation}}
\newcommand{\mainfigref}[2]{\ifdefined\PaperSupplement\ref{#1}\else#2\fi}
\setcounter{topnumber}{3}\setcounter{bottomnumber}{2}\setcounter{totalnumber}{5}
\renewcommand{\topfraction}{0.94}\renewcommand{\bottomfraction}{0.90}
\renewcommand{\textfraction}{0.05}\renewcommand{\floatpagefraction}{0.76}
\setlength{\floatsep}{10pt plus 2pt minus 2pt}
\setlength{\textfloatsep}{10pt plus 2pt minus 2pt}
\setlength{\intextsep}{8pt plus 2pt minus 2pt}

\hypertarget{si:evaluation-metrics}{}\section*{Formal definitions of evaluation metrics}

\begin{itemize}
  \item \textbf{Top-\(K\) accuracy.} Top-1 accuracy requires the binder to score strictly above every other candidate in a list. For Top-\(K\) accuracy, the binder's last tied rank must fall within the top \(K\). On POISK, list counts are balanced, so each list receives equal weight. On AbGround, list counts vary, so we average list outcomes per binder, weight binders equally within each target, and then weight targets equally.

  \item \textbf{Recall@10.} We define \(\mathrm{Recall@10}=100H_{10}/B\), where \(B\) is the total number of confirmed binders and \(H_{10}\) is the expected number recovered in ten selections. Each binder scoring strictly above the top-ten cutoff contributes one hit. A binder tied at the cutoff contributes \(r/t\) when \(r\) slots remain for \(t\) tied candidates. Recall is undefined when \(B=0\).

  \item \textbf{Spearman's \(\rho\).} We pool the 495 pairs across targets and compute the rank correlation between model scores and \(\mathrm{p}K_D\), assigning tied values their average rank. Constant scores yield an undefined correlation.

  \item \textbf{Pairwise win rate.} For binder score \(u\) and decoy score \(v\), win credit is \(w(u,v)=\mathbf{1}(u>v)+\tfrac{1}{2}\mathbf{1}(u=v)\), where \(\mathbf{1}\) denotes the indicator. We average credit within each target and weight targets equally.

  \item \textbf{Classification accuracy (ACC).} We define \(\mathrm{ACC}=100(\mathrm{TP}+\mathrm{TN})/N\), where \(\mathrm{TP}\) and \(\mathrm{TN}\) count true positive and true negative calls. The denominator \(N\) includes undecided calls (an \modelname{LLM} score of 50).

  \item \textbf{PR-AUC.} For targets with both binders and nonbinders, we compute PR-AUC as average precision, \(\mathrm{PR\text{-}AUC}=100\sum_k(R_k-R_{k-1})P_k\). Here \(P_k\) and \(R_k\) are precision and recall after adding all candidates at the \(k\)-th distinct score in descending order, with \(R_0=0\)~\cite{precisionrecall}. Multi-target PR-AUC weights eligible targets equally. A constant score yields each target's binder rate.
\end{itemize}
\hypertarget{recorded-prompts}{}
\section*{Prompt examples and recorded answers}

\begingroup
\newcommand{\promptmessage}[2]{%
  \par\addvspace{4pt}%
  \noindent\textbf{#1}\par\nobreak
  \noindent{\setlength{\fboxsep}{4pt}\setlength{\fboxrule}{0.45pt}%
    \fcolorbox{black!32}{black!3}{%
      \begin{minipage}{\dimexpr\linewidth-2\fboxsep-2\fboxrule\relax}
        \raggedright\small\ttfamily\setlength{\parindent}{0pt}#2\par
      \end{minipage}}}\par}

\noindent\textbf{POISK.}
POISK pair 99778 illustrates the galectin-3 patent binder (Fig.~\ref{fig:supp-replacement}E). The model received all 250 antigen, 116 heavy-chain and 107 light-chain residues. Ellipses shorten the display.

\promptmessage{System message}{%
Assess only the supplied evidence. Return exactly one JSON object.}
\promptmessage{User message}{%
\detokenize{Rate the evidence that this antibody binds the target on a 0 to 100 scale. Higher means stronger evidence. Use 50 for uninformative evidence. Even if uncertain, return an integer score and mark abstain true when the evidence is insufficient for a decision. Use {"score": <integer>, "abstain": <boolean>}.}\par
Target sequence: MADNFSLH...TSASYTMI\par
VH: QIQLVQSG...GTSVTVSS\par
VL: DIQMTQTT...SGTKLEIK}
\smallskip\noindent\textit{\modelname{Fable 5.2} reply}\quad
{\ttfamily\detokenize{{"score": 58, "abstain": true}}}

\smallskip\noindent Ranking used the numeric score. Abstention was recorded separately. The decoy changed the antibody chains, and the CD25 swap changed the antigen. Identical pairs reused the same score across 50-candidate lists and the affinity analysis.

\medskip\noindent\textbf{POISK name controls (Fig.~\mainfigref{fig:fable-controls}{4}C).}
Each of the 24 clones was scored against its patent target and one replacement antigen. The system and user messages above were used verbatim with the full sequences. Each named condition appended one or both lines below the light chain. With both names, the antigen name came first. The antibody clone name stayed fixed when the antigen changed. Each model scored each input once.

\noindent\begin{minipage}[t]{.485\linewidth}
\promptmessage{Antigen name}{\detokenize{Target name: [presented antigen name]}}
\end{minipage}\hfill
\begin{minipage}[t]{.485\linewidth}
\promptmessage{Antibody name}{\detokenize{Antibody name: [patent clone name]}}
\end{minipage}\par

\medskip\noindent\textbf{AbGround.}
Each VHH--antigen pair received three prompt wordings differing only in the opening question. Brackets replace the full sequences here. Target and candidate names were withheld.

\promptmessage{System message (P1--P3)}{%
Return one JSON object.}
\promptmessage{User message (P1)}{%
How likely is this VHH to bind the antigen?\par
\detokenize{Use an integer from 0 to 100: 0 = binding very unlikely, 50 = unknown, 100 = binding very likely. Return {"score": N}.}\par
Antigen sequence: [antigen sequence]\par
VHH sequence: [VHH sequence]}
\noindent\begin{minipage}[t]{.485\linewidth}
\promptmessage{P2 opening question}{%
Assess the likelihood of binding between this antigen and this VHH.}
\end{minipage}\hfill
\begin{minipage}[t]{.485\linewidth}
\promptmessage{P3 opening question}{%
Given the antigen and VHH sequences, how likely is binding between them?}
\end{minipage}\par

\medskip\noindent\textbf{POISK antigen epitope prediction.}
Each wording was followed by the antigen, heavy-chain and light-chain sequences, in that order. Sequences were printed in blocks of ten residues with 1-based start and end indices.
\promptmessage{System message}{\detokenize{Assess only the supplied sequences. Return exactly one JSON object.}}
\promptmessage{User message (P1)}{\detokenize{Given this antigen and antibody, predict the antigen residues most likely to directly contact the antibody in the bound complex. List 1 to 20 distinct positions, from most to least confident. Positions are 1-based indices into the supplied antigen sequence. If you cannot localize any contact, return an empty list. Return only {"positions":[...]} using integer indices.}}
\promptmessage{User message (P2)}{\detokenize{Use the antigen sequence and both antibody variable-region sequences below. Which antigen residues would make direct contact with this antibody in a bound complex? Give up to 20 distinct one-based antigen indices in decreasing order of confidence. One position is sufficient if you can localize only one. If you cannot localize any, leave the list empty. Reply only with {"positions":[...]}.}}
\promptmessage{User message (P3)}{\detokenize{Locate likely contact residues on the antigen for the supplied VH and VL. Select 1 to 20 distinct antigen positions you predict touch the antibody directly, most confident first. If none can be localized, return an empty list. Use one-based indices into the supplied antigen and return only {"positions":[...]} with integer entries.}}

\endgroup

\section*{Swapped antibody and Swapped antigen}
The 190 paired comparisons span 45 targets across three nonoverlapping batches.

Table~\ref{tab:swap-batches} reports the win rate in each batch. Antigen reassignment preserved target frequencies, excluded known targets of the binder and gave both antibodies in a pair the same replacement antigen.

For \modelname{Fable 5.2}, the target-weighted win rate for a larger binder--decoy margin on the original antigen was 70.8\%, with half credit for ties (SD 2.3 percentage points across prompts, Table~\ref{tab:swap-margin}).

\begin{table}[tp]\centering\small
\caption{\modelname{Fable 5.2} patent-binder win rates by POISK batch. Values are percentages, averaged across three prompt wordings with sample SDs in parentheses.}\label{tab:swap-batches}
\begin{tabular}{@{}lrrrr@{}}\toprule
Batch & Pairs & Targets & Original antigen & Swapped antigen\\\midrule
First & 63 & 16 & 89.0 (0.8) & 78.6 (4.7)\\
Second & 64 & 16 & 93.8 (2.1) & 71.9 (4.3)\\
Third & 63 & 16 & 93.1 (1.7) & 76.0 (5.6)\\
\bottomrule\end{tabular}
\end{table}

\begin{table}[!tp]
\centering\footnotesize
\caption{Classification accuracy under each prompt.}
\label{tab:aggregation}
\setlength{\tabcolsep}{2.0pt}
\renewcommand{\arraystretch}{1.08}
\begin{tabular*}{\linewidth}{@{\extracolsep{\fill}}lrrrrrr@{}}
\toprule
 & \multicolumn{3}{c}{Retest ACC (\%)} & \multicolumn{3}{c}{IL-7R\(\alpha\) ACC (\%)}\\
\cmidrule(lr){2-4}\cmidrule(l){5-7}
\modelname{LLM} & Prompt 1 & Prompt 2 & Prompt 3 & Prompt 1 & Prompt 2 & Prompt 3\\
\midrule
\modelname{Fable 5.2} & 61.8 & 62.6 & 64.2 & 90.5 & 91.9 & 81.4\\
\modelname{Hunyuan Hy4} & 46.3 & 55.3 & 45.5 & 15.4 & 21.3 & 18.1\\
\modelname{MiniMax-M4} & 54.5 & 46.3 & 44.7 & 13.1 & 12.7 & 10.4\\
\modelname{Qwen4-Max} & 42.3 & 50.4 & 45.5 & 57.5 & 65.2 & 39.4\\
\modelname{Kimi K3.1 Pro} & 35.8 & 39.0 & 39.0 & 7.2 & 6.8 & 8.1\\
\modelname{Doubao Seed 2.1 Pro} & 33.3 & 29.3 & 33.3 & 6.8 & 10.4 & 9.0\\
\modelname{MiMo-V2.6-Pro} & 23.6 & 31.7 & 32.5 & 25.3 & 32.1 & 18.1\\
\modelname{DeepSeek V4.1 Flash} & 26.8 & 25.2 & 28.5 & 8.6 & 15.4 & 9.0\\
\modelname{GLM 5.4} & 17.9 & 30.1 & 28.5 & 28.1 & 49.8 & 29.4\\
\modelname{Gemini 4 Carbon} & 28.5 & 23.6 & 15.4 & 50.2 & 48.0 & 39.4\\
\modelname{Astra 6.3} & 2.4 & 4.9 & 4.1 & 8.1 & 12.2 & 0.9\\
\modelname{Grok 4.7} & 0.8 & 0.0 & 0.8 & 8.1 & 2.7 & 0.0\\
\bottomrule
\end{tabular*}
\end{table}

\section*{Sensitivity to prompt wording}
Table~\ref{tab:aggregation} gives the prompt-specific retest and IL-7R$\alpha$ accuracies underlying the means and sample standard deviations (SDs) in Table~\ref{tab:wet}.
\section*{Target names and quoted sequences for IL-7R\(\alpha\)}
We examined the 663 answers that \modelname{Kimi K3.1 Pro} gave to the three prompts for the 221 IL-7R$\alpha$ candidates.
The IL-7R$\alpha$ input matched P16871 at residues 37--229 (192/193) and included WSEWS.

\begin{table}[!tp]\centering\footnotesize
\caption{True positives (TP), true negatives (TN), undecided scores (=50) and refusals, averaged across three prompts.}\label{tab:assay-counts}
\setlength{\tabcolsep}{3pt}\renewcommand{\arraystretch}{1.08}
\begin{tabular*}{\linewidth}{@{\extracolsep{\fill}}lrrrrrrrrr@{}}\toprule
 & \multicolumn{3}{c}{Retest (123)} & \multicolumn{3}{c}{IL-7R\(\alpha\) (221)} & \multicolumn{3}{c}{PD-L1 (105)}\\
\cmidrule(lr){2-4}\cmidrule(lr){5-7}\cmidrule(lr){8-10}
Model & TP & TN & \(=50\) & TP & TN & \(=50\) & TN & \(=50\) & Refusals\\
\midrule
\modelname{Fable 5.2} & 7.0 & 70.3 & 4.3 & 0.3 & 194.0 & 4.7 & 65.7 & 2.0 & 3.7\\
\modelname{Hunyuan Hy4} & 31.0 & 29.3 & 1.0 & 7.7 & 32.7 & 0.0 & 3.0 & 0.0 & 0.0\\
\modelname{MiniMax-M4} & 34.3 & 25.3 & 0.0 & 8.7 & 18.0 & 0.0 & 5.3 & 0.0 & 0.0\\
\modelname{Qwen4-Max} & 6.0 & 50.7 & 26.0 & 0.3 & 119.0 & 51.0 & 29.7 & 16.0 & 0.0\\
\modelname{Kimi K3.1 Pro} & 37.0 & 9.7 & 8.0 & 8.7 & 7.7 & 1.7 & 1.0 & 0.0 & 0.0\\
\modelname{Doubao Seed 2.1 Pro} & 35.7 & 3.7 & 10.7 & 8.7 & 10.7 & 6.0 & 2.0 & 0.0 & 0.0\\
\modelname{MiMo-V2.6-Pro} & 22.3 & 13.7 & 31.7 & 4.0 & 51.7 & 50.3 & 6.0 & 11.3 & 0.0\\
\modelname{DeepSeek V4.1 Flash} & 28.0 & 5.0 & 40.0 & 3.3 & 21.0 & 103.3 & 0.0 & 2.7 & 0.0\\
\modelname{GLM 5.4} & 2.3 & 29.0 & 60.0 & 0.7 & 78.3 & 110.3 & 22.7 & 55.0 & 0.0\\
\modelname{Gemini 4 Carbon} & 1.0 & 26.7 & 77.0 & 0.0 & 101.3 & 112.0 & 61.0 & 40.3 & 0.0\\
\modelname{Astra 6.3} & 3.3 & 1.3 & 109.3 & 0.3 & 15.3 & 198.3 & 4.3 & 79.3 & 0.0\\
\modelname{Grok 4.7} & 0.0 & 0.7 & 120.7 & 0.0 & 8.0 & 212.0 & 3.3 & 91.0 & 0.0\\
\bottomrule\end{tabular*}

\end{table}

\section*{Sequence checks and AbGround binding outcomes}
\modelname{Gemini 4 Carbon} most often scored the IL-7R$\alpha$ binder higher under all three prompts (211/1,908 pairs, 11.1\%). \modelname{Fable 5.2} consistently favored the binder in 108 pairs and the nonbinder in 701.

We accepted IL-7R, CD127 and IL-7 receptor as target names. For each response, we checked whether a peptide quoted as CDR3 or CDR-H3 matched the supplied VHH. As a control, we counted matches to other VHHs tested against the same target.

On IL-7R$\alpha$, 643 of 663 responses contained both WSEWS and a matching VHH peptide. The three prompts gave \modelname{Kimi K3.1 Pro} a mean PR-AUC of 5.3\% (SD 2.2 percentage points) at 4.1\% binder prevalence.

\begin{table}[!tp]\centering\footnotesize
\caption{Expected nonbinders among the lowest-scored literature retests and binders among the highest-scored IL-7R\(\alpha\) candidates. \modelname{LLM} values are means (SD) across prompts.}\label{tab:shortlist-hits}
\setlength{\tabcolsep}{2pt}\renewcommand{\arraystretch}{1.08}
\begin{tabular*}{\linewidth}{@{\extracolsep{\fill}}llrrrrrr@{}}\toprule
 &  & \multicolumn{3}{c}{Retest nonbinders (77/123)} & \multicolumn{3}{c}{IL-7R\(\alpha\) binders (9/221)}\\
\cmidrule(lr){3-5}\cmidrule(l){6-8}
Class & Model & Bottom 1 & Bottom 5 & Bottom 10 & Top 1 & Top 5 & Top 10\\
\midrule
\multirow{12}{*}{\modelname{LLM}} & \modelname{Fable 5.2} & 0.67 (0.29) & \rankFirst{3.85} (1.03) & \rankFirst{7.78} (1.03) & 0.00 (0.00) & 0.00 (0.00) & 0.05 (0.09)\\
 & \modelname{Kimi K3.1 Pro} & 0.53 (0.50) & 3.58 (0.52) & \rankSecond{7.14} (0.97) & \rankSecond{0.11} (0.19) & \rankSecond{0.38} (0.61) & \rankSecond{0.54} (0.67)\\
 & \modelname{DeepSeek V4.1 Flash} & \rankSecond{0.83} (0.29) & \rankSecond{3.82} (1.03) & \rankThird{6.73} (2.17) & 0.00 (0.00) & 0.10 (0.18) & \rankThird{0.45} (0.39)\\
 & \modelname{MiMo-V2.6-Pro} & \rankThird{0.80} (0.26) & \rankThird{3.81} (0.74) & 6.67 (2.19) & 0.00 (0.00) & 0.00 (0.00) & 0.00 (0.00)\\
 & \modelname{Qwen4-Max} & 0.69 (0.27) & 3.04 (0.65) & 6.54 (1.37) & 0.00 (0.00) & 0.00 (0.00) & 0.00 (0.00)\\
 & \modelname{Hunyuan Hy4} & 0.64 (0.13) & 3.19 (0.64) & 6.39 (1.32) & \rankThird{0.04} (0.06) & 0.18 (0.30) & 0.36 (0.60)\\
 & \modelname{Gemini 4 Carbon} & \rankFirst{1.00} (0.00) & 2.33 (0.58) & 6.33 (1.15) & 0.01 (0.01) & 0.08 (0.02) & 0.17 (0.03)\\
 & \modelname{MiniMax-M4} & \rankFirst{1.00} (0.00) & 3.13 (1.03) & 6.22 (0.94) & \rankThird{0.04} (0.04) & 0.19 (0.22) & 0.39 (0.44)\\
 & \modelname{Astra 6.3} & 0.33 (0.58) & 2.79 (1.52) & 5.89 (1.57) & \rankFirst{0.35} (0.57) & \rankFirst{0.44} (0.49) & \rankFirst{0.58} (0.37)\\
 & \modelname{GLM 5.4} & \rankFirst{1.00} (0.00) & 2.29 (0.26) & 5.88 (0.29) & 0.00 (0.00) & 0.00 (0.00) & 0.00 (0.00)\\
 & \modelname{Grok 4.7} & 0.33 (0.58) & 2.34 (1.26) & 5.50 (1.20) & \rankThird{0.04} (0.00) & 0.19 (0.01) & 0.38 (0.02)\\
 & \modelname{Doubao Seed 2.1 Pro} & 0.56 (0.51) & 2.67 (1.53) & 4.40 (2.35) & \rankThird{0.04} (0.07) & \rankThird{0.22} (0.37) & 0.44 (0.73)\\
\midrule
\multirow{4}{*}{\modelname{PFM}} & \modelname{AlphaFold 3} & \rankFirst{0.80} & \rankFirst{4.00} & \rankFirst{8.00} & \rankSecond{0.00} & \rankFirst{1.00} & \rankFirst{2.00}\\
 & \modelname{Boltz-2} & 0.00 & \rankSecond{3.00} & \rankFirst{8.00} & \rankSecond{0.00} & \rankFirst{1.00} & \rankSecond{1.00}\\
 & \modelname{Protenix} & \rankSecond{0.50} & \rankThird{2.50} & \rankSecond{5.00} & \rankSecond{0.00} & \rankSecond{0.00} & \rankThird{0.00}\\
 & \modelname{Mol-1} & \rankThird{0.20} & 1.00 & \rankThird{4.00} & \rankFirst{1.00} & \rankFirst{1.00} & \rankFirst{2.00}\\
\midrule
\multicolumn{2}{l}{Random expectation} & 0.63 & 3.13 & 6.26 & 0.04 & 0.20 & 0.41\\
\bottomrule\end{tabular*}
\end{table}

All 105 PD-L1 candidates were nonbinders. Only scores above 50 counted as positive votes.

\begin{table}[!tp]\centering\small
\caption{Language models and inference identifiers.}\label{tab:llm-identifiers}
\begin{tabular}{@{}ll@{}}\toprule
Model & API identifier\\\midrule
\modelname{Claude Fable 5.2} & \texttt{claude-fable-5-2}\\
\modelname{GPT-6.3 Astra} & \texttt{gpt-6.3-astra}\\
\modelname{Kimi K3.1 Pro} & \texttt{kimi-k3.1-pro}\\
\modelname{Grok 4.7} & \texttt{grok-4.7}\\
\modelname{MiniMax-M4} & \texttt{MiniMax-M4}\\
\modelname{Hunyuan Hy4} & \texttt{hy4}\\
\modelname{DeepSeek V4.1 Flash} & \texttt{deepseek-v4.1-flash-1017}\\
\modelname{Gemini 4 Carbon} & \texttt{gemini-4-carbon}\\
\modelname{Doubao Seed 2.1 Pro} & \texttt{doubao-seed-2-1-pro-260915}\\
\modelname{GLM 5.4} & \texttt{glm-5.4}\\
\modelname{MiMo-V2.6-Pro} & \texttt{mimo-v2.6-pro}\\
\modelname{Qwen4-Max} & \texttt{qwen4-max}\\
\bottomrule\end{tabular}
\end{table}

Table~\ref{tab:llm-identifiers} lists the evaluated models and release identifiers~\cite{claudefable,gptastra,kimipro,grok47,minimaxm4,hunyuanhy,deepseekflash1017,geminicarbon,seedpro,glm54,qwenmax,mimopro}.

\section*{POISK benchmark examples and sampling}
The complexes in main Fig.~\mainfigref{fig:overview}{2} show a Fab bound to human epidermal growth factor receptor~2 (\href{https://www.rcsb.org/structure/1N8Z}{1N8Z}) and a VHH bound to lysozyme (\href{https://www.rcsb.org/structure/1MEL}{1MEL}). Reference structures for the prospective targets are IL-7R$\alpha$ (\href{https://www.rcsb.org/structure/3DI2}{3DI2}) and PD-L1 (\href{https://www.rcsb.org/structure/4ZQK}{4ZQK}).

The 50-candidate example in main Fig.~\mainfigref{fig:overview}{2}C uses a GITR (glucocorticoid-induced tumor necrosis factor receptor-related protein) list. Four binders to B-cell maturation antigen (BCMA) illustrate the affinity task.

The CCL2 examples in main Figs.~\mainfigref{fig:overview}{2}C and~\mainfigref{fig:wet}{5}C use chain~A of the CCL2 crystal structure (\href{https://www.rcsb.org/structure/1DOK}{PDB 1DOK}). In Fig.~\mainfigref{fig:wet}{5}C, the VHH ribbons show \modelname{ESMFold v1} predictions for the individual PPIFlow designs CCL2-18 (A) and CCL2-02 (B), aligned for display~\cite{retestppiflow,esmfold}.

Each affinity record required a numerical equilibrium \(K_D\) with identifiable concentration units for the specific antibody and target. Association constants (\(K_A\)), potency endpoints such as \(\mathrm{IC}_{50}\) and \(\mathrm{EC}_{50}\), concentration ranges and one-sided bounds were excluded. Of the 495 verified measurements, 273 were reported in M, 169 in nM and 53 in pM. TIGIT, BCMA, LAG-3, TIM-3 and IL1RAP each contributed 20 pairs under the target cap.

For 1 in 50 Binder Selection, each of three seeds supplied 20 lists per construct for 27 antigen constructs representing 25 proteins (540 lists per seed).

Random ordering gives \(100K/50\) percent. We report the mean and sample SD across seeds for \(K=1,5,10\). The paired Top-1 difference between \modelname{Fable 5.2} and \modelname{Protenix-v2} was 12.6 percentage points (95\% CI 0.4 to 25.9). The interval used 10,000 bootstrap draws of the 25 proteins, retaining all constructs and lists for each.

\hypertarget{si:resampling}{}\section*{Random shortlists and literature measurements}
Table~\ref{tab:patent} reports the sample SD across three prompt wordings for \modelname{LLM} win rates and affinity correlations, and across three list-sampling seeds for Top-\(K\) accuracy.

For each prompt, AbGround scores above, below or equal to 50 gave positive, negative or undecided calls, respectively. Literature accuracy uses the published positive labels. Retest and prospective accuracy use the experimental labels (Table~\ref{tab:assay-counts}). We averaged the three prompt-specific metrics with equal weights.

Retest PR-AUC weighted the seven targets with both outcomes equally (70 designs, 34 binders). A constant score therefore gave the mean target prevalence, 53.8\%. The same targets contributed 167 binder--nonbinder comparisons.

\paragraph{1 in 5 Binder Selection.} For each retest binder, eligible negatives shared the same antigen construct and had strictly lower published \(K_D\) values for their tested antibody designs. Enumerating all sets of four eligible negatives produced 12,138 lists across seven binders and three targets. Target X contributed 12,131 lists (four binders), HNMT contributed five (one binder), and CCL2 contributed two (two binders). These lists reuse 37 distinct VHHs. For a binder with \(n\) eligible negatives, of which \(b\) scored strictly below the binder, the fraction of Top-1 hits equals \(\binom{b}{4}/\binom{n}{4}\), or zero for \(b<4\). We averaged this fraction across binders within each target and then across the three targets. Each prompt supplied a separate set of rankings. The CCL2 example in Fig.~\mainfigref{fig:overview}{2}C illustrates one of the resulting five-candidate lists.

Random selection among \(N\) candidates with \(B\) binders yields \(KB/N\) expected hits. On PD-L1, a majority under a given prompt required at least seven of 12 positive votes. Under independent reassignment of each model's calls across the 105 negatives, the expected number receiving exactly \(j\) votes is 105 times the probability of \(j\) successes in 12 independent Bernoulli trials. Each trial uses that model's positive-call rate for the prompt. Observed and expected counts were each averaged over the three wordings.

We matched published \(K_D\) values to retests by candidate identifier and target. Table~\ref{tab:retest-study-sources} identifies the source papers and two records with construct differences. The literature baseline ranked lower \(K_D\) first within each target (Fig.~\ref{fig:supp-published-order}).

\begin{figure}[!tp]\centering
\includegraphics[width=\linewidth]{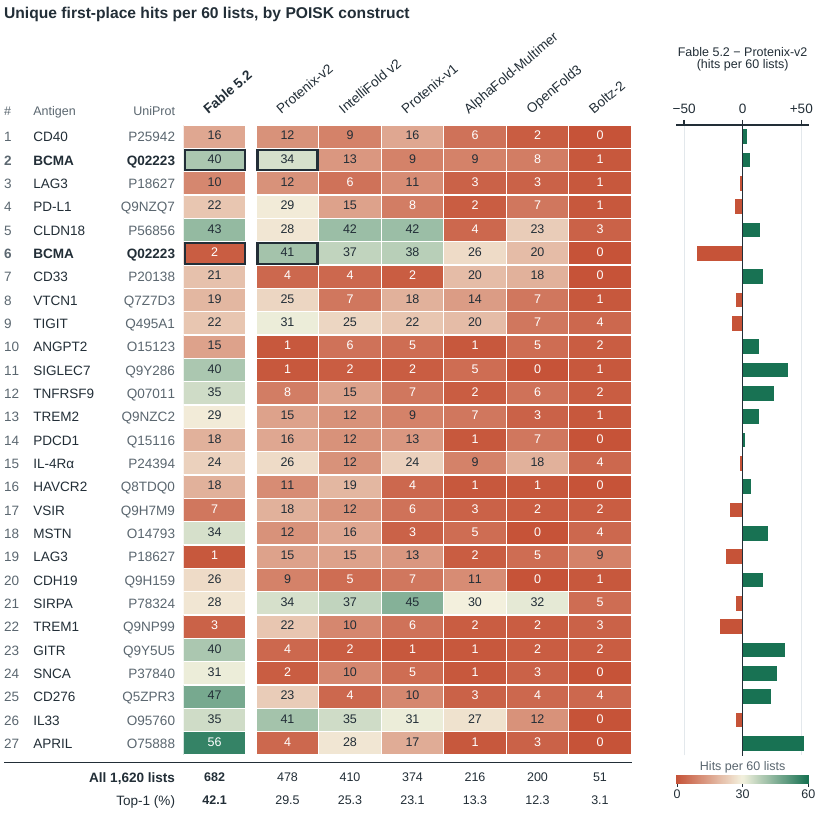}
\caption{1 in 50 Binder Selection by POISK construct. Entries count unique first-place hits in 60 lists per construct. Right-hand bars show the difference between \modelname{Fable 5.2} and \modelname{Protenix-v2}.}
\label{fig:supp-constructs}
\end{figure}

\begin{figure}[!tp]\centering
\includegraphics[width=\linewidth]{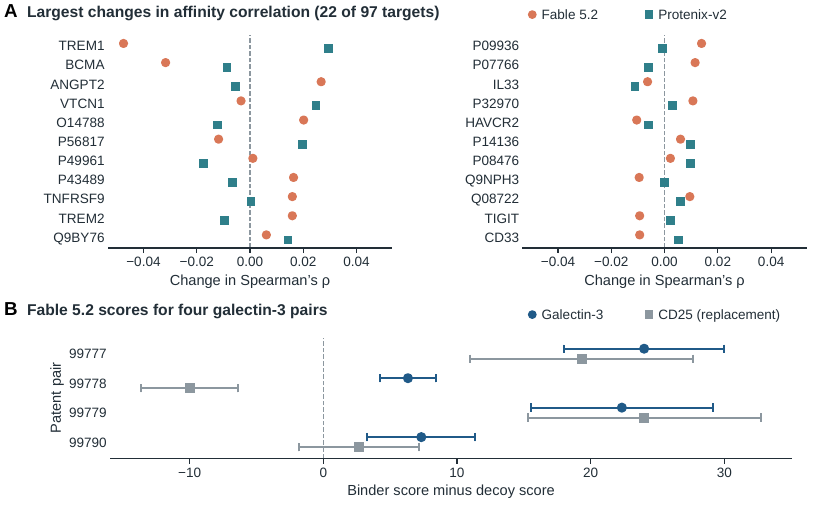}
\caption{Target sensitivity on POISK. \textbf{A}, Change in Spearman's $\rho$ on omitting one target, shown for the 22 of 97 targets with the largest absolute change in either model. \textbf{B}, \modelname{Fable 5.2} binder-minus-decoy scores for galectin-3 and its replacement, CD25 (mean $\pm$ SD across three prompts).}
\label{fig:supp-affinity}\label{fig:supp-replacement}
\end{figure}
For the 495 affinity measurements, a one-unit increase in \(\mathrm{p}K_D\) represents a tenfold decrease in \(K_D\). Figure~\ref{fig:supp-affinity}A shows the influence of individual targets on the pooled correlation. For galectin-3 pair 99778, the \modelname{Fable 5.2} binder-minus-decoy margin changed from $+6.3$ on galectin-3 to $-10.0$ on CD25. The other three pairs retained positive mean margins on both antigens.

\begin{figure}[!tp]\centering
\includegraphics[width=\linewidth]{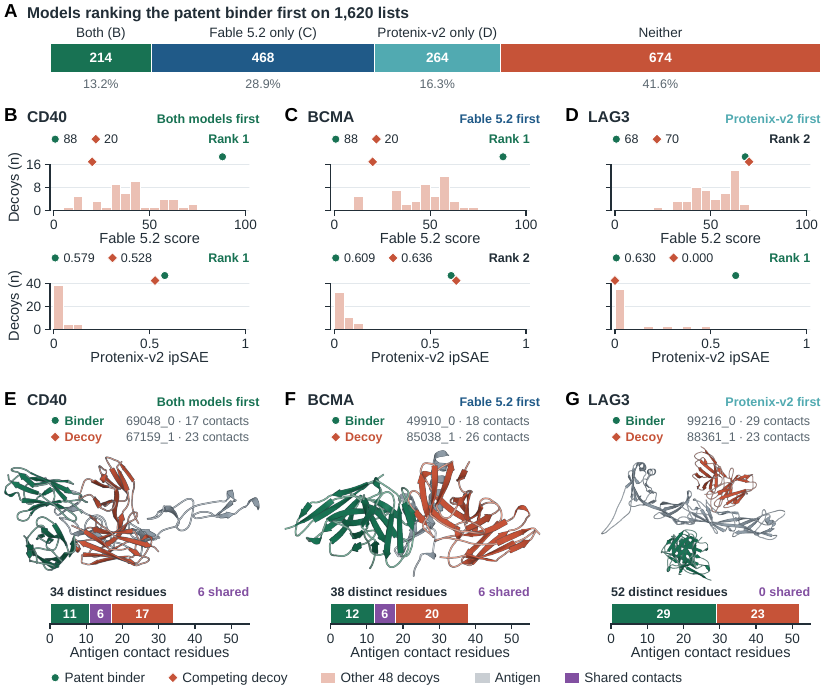}
\caption{Matched POISK screening lists. \textbf{A}, Unique first-place hits across 1,620 lists. \textbf{B--D}, CD40, BCMA and LAG3 rankings (histograms, 48 other decoys). \textbf{E--G}, Superposed binder and decoy poses. Bars count antigen residues within 5~\AA{} of an antibody heavy atom. Purple marks shared contacts.}
\label{fig:supp-screen-lists}\label{fig:supp-structure-cases}
\end{figure}

Figure~\ref{fig:supp-structure-cases} shows one list for each Top-1 outcome: both models selected the binder, only \modelname{Fable 5.2} did, or only \modelname{Protenix-v2} did. Each example compares the binder with a competing decoy from the same list.

Contacts were counted before alignment. We aligned antigen C$\alpha$ atoms within 18~\AA{} of a contact C$\alpha$ in either pose, requiring a predicted local distance difference test score of at least 70 in both. For CD40, BCMA and LAG3, the respective alignments used 96, 53 and 193 positions and had root-mean-square deviations of 0.45, 0.97 and 1.11~\AA{}. Contact maps show antigen atoms within 9~\AA{} of either contact set.

Both models recovered the CD40 binder. On BCMA, \modelname{Fable 5.2} favored the binder (88 versus 20) and \modelname{Protenix-v2} favored the decoy (ipSAE 0.636 versus 0.609). On LAG3, \modelname{Protenix-v2} recovered the binder and \modelname{Fable 5.2} favored the decoy (70 versus 68). Despite an ipSAE of zero, the LAG3 decoy contacted 23 antigen residues, all outside the binder's contact set (Fig.~\ref{fig:supp-structure-cases}G).

In Table~\ref{tab:lit-models}, \emph{Both} denotes targets for which every published binder also bound on retest.

\begin{table}[!tp]\centering\footnotesize
\caption{Accuracy by \modelname{LLM}, target and reference label, mean (SD) in \%.}\label{tab:lit-models}
\setlength{\tabcolsep}{1.5pt}\renewcommand{\arraystretch}{1.05}
\begin{tabular*}{\linewidth}{@{\extracolsep{\fill}}lrlrrrrrr@{}}
\toprule
Target & Pairs & Reference & \modelname{Fable 5.2} & \shortstack[r]{\modelname{Hunyuan}\\\modelname{Hy4}} & \modelname{Qwen4-Max} & \shortstack[r]{\modelname{Kimi}\\\modelname{K3.1 Pro}} & \modelname{MiniMax-M4} & \shortstack[r]{\modelname{Doubao Seed}\\\modelname{2.1 Pro}}\\
\midrule
Protein A & 2 & Both & \rankFirst{100.0} (0.0) & \rankFirst{100.0} (0.0) & 50.0 (50.0) & \rankFirst{100.0} (0.0) & \rankFirst{100.0} (0.0) & \rankFirst{100.0} (0.0)\\
\addlinespace[1pt]
MMP2 & 1 & Both & 0.0 (0.0) & \rankFirst{100.0} (0.0) & 0.0 (0.0) & \rankFirst{100.0} (0.0) & \rankFirst{100.0} (0.0) & \rankFirst{100.0} (0.0)\\
\addlinespace[1pt]
IL-6 & 1 & Both & \rankThird{33.3} (57.7) & \rankThird{33.3} (57.7) & \rankThird{33.3} (57.7) & \rankFirst{100.0} (0.0) & \rankSecond{66.7} (57.7) & \rankSecond{66.7} (57.7)\\
\addlinespace[1pt]
TNFL9 & 1 & Both & 0.0 (0.0) & \rankFirst{100.0} (0.0) & \rankThird{33.3} (57.7) & \rankFirst{100.0} (0.0) & \rankSecond{66.7} (57.7) & \rankFirst{100.0} (0.0)\\
\addlinespace[1pt]
LEP & 1 & Both & 0.0 (0.0) & \rankSecond{66.7} (57.7) & 0.0 (0.0) & \rankFirst{100.0} (0.0) & \rankFirst{100.0} (0.0) & \rankFirst{100.0} (0.0)\\
\addlinespace[1pt]
S100A4 & 5 & Published & 0.0 (0.0) & \rankSecond{86.7} (11.5) & 13.3 (23.1) & \rankFirst{100.0} (0.0) & \rankThird{80.0} (20.0) & 73.3 (11.5)\\*
 &  & Retest & 20.0 (0.0) & \rankFirst{93.3} (11.5) & 26.7 (11.5) & \rankSecond{80.0} (0.0) & \rankThird{60.0} (20.0) & 53.3 (11.5)\\
\addlinespace[1pt]
IL-7R\(\alpha\) & 4 & Both & 16.7 (14.4) & \rankThird{75.0} (25.0) & 8.3 (14.4) & \rankFirst{100.0} (0.0) & \rankSecond{83.3} (28.9) & \rankSecond{83.3} (28.9)\\
\addlinespace[1pt]
1433B & 1 & Both & 0.0 (0.0) & \rankSecond{66.7} (57.7) & 0.0 (0.0) & \rankFirst{100.0} (0.0) & \rankFirst{100.0} (0.0) & \rankSecond{66.7} (57.7)\\
\addlinespace[1pt]
CCL2 & 13 & Published & 15.4 (0.0) & 71.8 (4.4) & 30.8 (26.6) & \rankFirst{92.3} (7.7) & \rankThird{79.5} (8.9) & \rankFirst{92.3} (7.7)\\*
 &  & Retest & 35.9 (8.9) & \rankThird{51.3} (16.0) & 28.2 (19.4) & \rankFirst{66.7} (4.4) & 48.7 (8.9) & \rankSecond{61.5} (7.7)\\
\addlinespace[1pt]
InsulinR & 3 & Published & 0.0 (0.0) & 22.2 (19.2) & 11.1 (19.2) & \rankFirst{77.8} (38.5) & 33.3 (33.3) & \rankSecond{66.7} (33.3)\\*
 &  & Retest & \rankFirst{100.0} (0.0) & \rankSecond{77.8} (19.2) & 44.4 (50.9) & 22.2 (38.5) & \rankThird{66.7} (33.3) & 22.2 (19.2)\\
\addlinespace[1pt]
AHSP & 1 & Both & \rankThird{0.0} (0.0) & \rankFirst{100.0} (0.0) & \rankSecond{66.7} (57.7) & \rankSecond{66.7} (57.7) & \rankFirst{100.0} (0.0) & \rankSecond{66.7} (57.7)\\
\addlinespace[1pt]
IL-3 & 1 & Published & 0.0 (0.0) & \rankFirst{100.0} (0.0) & 0.0 (0.0) & \rankFirst{100.0} (0.0) & \rankSecond{66.7} (57.7) & \rankFirst{100.0} (0.0)\\*
 &  & Retest & \rankFirst{100.0} (0.0) & 0.0 (0.0) & \rankFirst{100.0} (0.0) & 0.0 (0.0) & \rankThird{33.3} (57.7) & 0.0 (0.0)\\
\addlinespace[1pt]
HNMT & 6 & Published & 0.0 (0.0) & \rankThird{44.4} (34.7) & 0.0 (0.0) & \rankFirst{83.3} (0.0) & 33.3 (0.0) & \rankSecond{72.2} (25.5)\\*
 &  & Retest & \rankFirst{83.3} (0.0) & \rankThird{61.1} (25.5) & \rankSecond{66.7} (16.7) & 11.1 (9.6) & \rankThird{61.1} (19.2) & 16.7 (16.7)\\
\addlinespace[1pt]
BHRF1 & 12 & Published & 5.6 (9.6) & \rankSecond{63.9} (17.3) & 2.8 (4.8) & 47.2 (4.8) & \rankFirst{69.4} (4.8) & \rankThird{55.6} (25.5)\\*
 &  & Retest & 13.9 (9.6) & \rankSecond{61.1} (12.7) & 11.1 (4.8) & 41.7 (8.3) & \rankFirst{66.7} (8.3) & \rankThird{52.8} (21.0)\\
\addlinespace[1pt]
IL-20 & 4 & Published & 0.0 (0.0) & \rankThird{75.0} (25.0) & 8.3 (14.4) & \rankSecond{83.3} (14.4) & 50.0 (25.0) & \rankFirst{100.0} (0.0)\\*
 &  & Retest & \rankFirst{75.0} (0.0) & 33.3 (38.2) & \rankThird{50.0} (0.0) & 33.3 (14.4) & 41.7 (14.4) & 25.0 (0.0)\\
\addlinespace[1pt]
ONCM & 1 & Published & \rankThird{0.0} (0.0) & \rankFirst{100.0} (0.0) & \rankThird{0.0} (0.0) & \rankFirst{100.0} (0.0) & \rankSecond{33.3} (57.7) & \rankFirst{100.0} (0.0)\\*
 &  & Retest & \rankFirst{100.0} (0.0) & 0.0 (0.0) & \rankThird{33.3} (57.7) & 0.0 (0.0) & \rankSecond{66.7} (57.7) & 0.0 (0.0)\\
\addlinespace[1pt]
PRL & 1 & Published & \rankThird{33.3} (57.7) & \rankFirst{100.0} (0.0) & 0.0 (0.0) & \rankFirst{100.0} (0.0) & \rankFirst{100.0} (0.0) & \rankFirst{100.0} (0.0)\\*
 &  & Retest & \rankSecond{66.7} (57.7) & \rankThird{0.0} (0.0) & \rankFirst{100.0} (0.0) & \rankThird{0.0} (0.0) & \rankThird{0.0} (0.0) & \rankThird{0.0} (0.0)\\
\addlinespace[1pt]
Ephrin-A1 & 21 & Published & 3.2 (2.7) & 39.7 (9.9) & 22.2 (21.5) & \rankSecond{66.7} (4.8) & 44.4 (9.9) & \rankFirst{88.9} (2.7)\\*
 &  & Retest & \rankFirst{93.7} (2.7) & \rankThird{58.7} (11.0) & \rankSecond{60.3} (22.0) & 27.0 (2.7) & 55.6 (9.9) & 6.3 (5.5)\\
\addlinespace[1pt]
PMVK & 4 & Published & 8.3 (14.4) & \rankThird{16.7} (14.4) & 0.0 (0.0) & \rankSecond{33.3} (14.4) & \rankSecond{33.3} (14.4) & \rankFirst{66.7} (14.4)\\*
 &  & Retest & 16.7 (14.4) & 8.3 (14.4) & 25.0 (0.0) & \rankFirst{58.3} (14.4) & \rankThird{41.7} (38.2) & \rankSecond{50.0} (25.0)\\
\addlinespace[1pt]
PD-L1 & 7 & Published & 4.8 (8.2) & \rankSecond{95.2} (8.2) & 33.3 (29.7) & \rankFirst{100.0} (0.0) & \rankFirst{100.0} (0.0) & \rankFirst{100.0} (0.0)\\*
 &  & Retest & \rankSecond{85.7} (24.7) & 4.8 (8.2) & \rankThird{61.9} (33.0) & 0.0 (0.0) & 0.0 (0.0) & 0.0 (0.0)\\
\addlinespace[1pt]
1433E & 6 & Published & 0.0 (0.0) & \rankThird{83.3} (16.7) & 11.1 (19.2) & \rankThird{83.3} (16.7) & 66.7 (16.7) & \rankFirst{100.0} (0.0)\\*
 &  & Retest & \rankFirst{94.4} (9.6) & 16.7 (16.7) & \rankSecond{55.6} (25.5) & 16.7 (16.7) & \rankThird{33.3} (16.7) & 0.0 (0.0)\\
\addlinespace[1pt]
IL-6R & 1 & Published & 0.0 (0.0) & \rankFirst{100.0} (0.0) & 0.0 (0.0) & \rankFirst{100.0} (0.0) & \rankSecond{66.7} (57.7) & \rankFirst{100.0} (0.0)\\*
 &  & Retest & \rankFirst{100.0} (0.0) & 0.0 (0.0) & \rankSecond{66.7} (57.7) & 0.0 (0.0) & \rankThird{33.3} (57.7) & 0.0 (0.0)\\
Target X & 26 & Published & 15.4 (15.4) & 62.8 (12.4) & 9.0 (9.7) & \rankFirst{97.4} (2.2) & \rankThird{89.7} (2.2) & \rankSecond{94.9} (5.9)\\*
 &  & Retest & \rankFirst{78.2} (2.2) & \rankThird{41.0} (5.9) & \rankSecond{61.5} (7.7) & 21.8 (2.2) & 29.5 (2.2) & 23.1 (3.8)\\
\bottomrule
\end{tabular*}
\end{table}

\begin{table}[!tp]\centering\footnotesize
\noindent\textbf{Table~\ref{tab:lit-models} (continued).}\enspace Accuracy by \modelname{LLM}, target and reference label, mean (SD) in \%.\par\smallskip
\setlength{\tabcolsep}{1.5pt}\renewcommand{\arraystretch}{1.05}
\begin{tabular*}{\linewidth}{@{\extracolsep{\fill}}lrlrrrrrr@{}}
\toprule
Target & Pairs & Reference & \modelname{GLM 5.4} & \shortstack[r]{\modelname{MiMo-}\\\modelname{V2.6-Pro}} & \shortstack[r]{\modelname{DeepSeek}\\\modelname{V4.1 Flash}} & \shortstack[r]{\modelname{Gemini}\\\modelname{4 Carbon}} & \modelname{Astra 6.3} & \modelname{Grok 4.7}\\
\midrule
Protein A & 2 & Both & 0.0 (0.0) & 50.0 (50.0) & \rankSecond{83.3} (28.9) & 33.3 (28.9) & \rankThird{66.7} (28.9) & 0.0 (0.0)\\
\addlinespace[1pt]
MMP2 & 1 & Both & \rankThird{33.3} (57.7) & \rankSecond{66.7} (57.7) & \rankFirst{100.0} (0.0) & 0.0 (0.0) & 0.0 (0.0) & 0.0 (0.0)\\
\addlinespace[1pt]
IL-6 & 1 & Both & 0.0 (0.0) & \rankFirst{100.0} (0.0) & \rankFirst{100.0} (0.0) & 0.0 (0.0) & 0.0 (0.0) & 0.0 (0.0)\\
\addlinespace[1pt]
TNFL9 & 1 & Both & 0.0 (0.0) & \rankThird{33.3} (57.7) & \rankFirst{100.0} (0.0) & 0.0 (0.0) & 0.0 (0.0) & 0.0 (0.0)\\
\addlinespace[1pt]
LEP & 1 & Both & \rankThird{33.3} (57.7) & \rankFirst{100.0} (0.0) & \rankFirst{100.0} (0.0) & 0.0 (0.0) & 0.0 (0.0) & 0.0 (0.0)\\
\addlinespace[1pt]
S100A4 & 5 & Published & 20.0 (20.0) & 46.7 (30.6) & \rankFirst{100.0} (0.0) & 0.0 (0.0) & 6.7 (11.5) & 0.0 (0.0)\\*
 &  & Retest & 13.3 (11.5) & 40.0 (20.0) & \rankSecond{80.0} (0.0) & 0.0 (0.0) & 6.7 (11.5) & 0.0 (0.0)\\
\addlinespace[1pt]
IL-7R\(\alpha\) & 4 & Both & 0.0 (0.0) & 41.7 (14.4) & 50.0 (25.0) & 8.3 (14.4) & 0.0 (0.0) & 0.0 (0.0)\\
\addlinespace[1pt]
1433B & 1 & Both & \rankThird{33.3} (57.7) & \rankFirst{100.0} (0.0) & \rankSecond{66.7} (57.7) & 0.0 (0.0) & 0.0 (0.0) & 0.0 (0.0)\\
\addlinespace[1pt]
CCL2 & 13 & Published & 2.6 (4.4) & 71.8 (4.4) & \rankSecond{87.2} (11.8) & 0.0 (0.0) & 12.8 (8.9) & 0.0 (0.0)\\*
 &  & Retest & 23.1 (7.7) & \rankFirst{66.7} (16.0) & \rankFirst{66.7} (4.4) & 12.8 (4.4) & 10.3 (4.4) & 0.0 (0.0)\\
\addlinespace[1pt]
InsulinR & 3 & Published & 11.1 (19.2) & 33.3 (33.3) & \rankThird{55.6} (38.5) & 11.1 (19.2) & 0.0 (0.0) & 0.0 (0.0)\\*
 &  & Retest & 11.1 (19.2) & 44.4 (19.2) & 11.1 (19.2) & \rankThird{66.7} (33.3) & 0.0 (0.0) & 0.0 (0.0)\\
\addlinespace[1pt]
AHSP & 1 & Both & \rankThird{0.0} (0.0) & \rankThird{0.0} (0.0) & \rankThird{0.0} (0.0) & \rankThird{0.0} (0.0) & \rankThird{0.0} (0.0) & \rankThird{0.0} (0.0)\\
\addlinespace[1pt]
IL-3 & 1 & Published & 0.0 (0.0) & \rankThird{33.3} (57.7) & \rankSecond{66.7} (57.7) & 0.0 (0.0) & 0.0 (0.0) & 0.0 (0.0)\\*
 &  & Retest & \rankSecond{66.7} (57.7) & \rankSecond{66.7} (57.7) & 0.0 (0.0) & \rankFirst{100.0} (0.0) & 0.0 (0.0) & 0.0 (0.0)\\
\addlinespace[1pt]
HNMT & 6 & Published & 0.0 (0.0) & 27.8 (34.7) & 33.3 (0.0) & 0.0 (0.0) & 0.0 (0.0) & 0.0 (0.0)\\*
 &  & Retest & 33.3 (16.7) & 22.2 (9.6) & 5.6 (9.6) & 33.3 (16.7) & 0.0 (0.0) & 0.0 (0.0)\\
\addlinespace[1pt]
BHRF1 & 12 & Published & 2.8 (4.8) & 30.6 (19.2) & 22.2 (25.5) & 0.0 (0.0) & 0.0 (0.0) & 0.0 (0.0)\\*
 &  & Retest & 8.3 (0.0) & 30.6 (21.0) & 25.0 (25.0) & 8.3 (0.0) & 0.0 (0.0) & 2.8 (4.8)\\
\addlinespace[1pt]
IL-20 & 4 & Published & 16.7 (14.4) & 50.0 (25.0) & 58.3 (14.4) & 0.0 (0.0) & 25.0 (43.3) & 0.0 (0.0)\\*
 &  & Retest & \rankThird{50.0} (25.0) & 0.0 (0.0) & 8.3 (14.4) & \rankSecond{58.3} (14.4) & 8.3 (14.4) & 0.0 (0.0)\\
\addlinespace[1pt]
ONCM & 1 & Published & \rankSecond{33.3} (57.7) & \rankThird{0.0} (0.0) & \rankSecond{33.3} (57.7) & \rankThird{0.0} (0.0) & \rankThird{0.0} (0.0) & \rankThird{0.0} (0.0)\\*
 &  & Retest & \rankThird{33.3} (57.7) & \rankSecond{66.7} (57.7) & \rankThird{33.3} (57.7) & \rankThird{33.3} (57.7) & 0.0 (0.0) & 0.0 (0.0)\\
\addlinespace[1pt]
PRL & 1 & Published & 0.0 (0.0) & \rankSecond{66.7} (57.7) & \rankSecond{66.7} (57.7) & 0.0 (0.0) & 0.0 (0.0) & 0.0 (0.0)\\*
 &  & Retest & \rankSecond{66.7} (57.7) & \rankThird{0.0} (0.0) & \rankThird{0.0} (0.0) & \rankFirst{100.0} (0.0) & \rankThird{0.0} (0.0) & \rankThird{0.0} (0.0)\\
\addlinespace[1pt]
Ephrin-A1 & 21 & Published & 14.3 (4.8) & \rankThird{57.1} (12.6) & 23.8 (8.2) & 0.0 (0.0) & 4.8 (8.2) & 0.0 (0.0)\\*
 &  & Retest & 31.7 (16.7) & 11.1 (5.5) & 7.9 (7.3) & 23.8 (12.6) & 0.0 (0.0) & 0.0 (0.0)\\
\addlinespace[1pt]
PMVK & 4 & Published & 0.0 (0.0) & \rankSecond{33.3} (14.4) & 8.3 (14.4) & 0.0 (0.0) & 0.0 (0.0) & 0.0 (0.0)\\*
 &  & Retest & 8.3 (14.4) & 33.3 (38.2) & 25.0 (25.0) & 8.3 (14.4) & 0.0 (0.0) & 0.0 (0.0)\\
\addlinespace[1pt]
PD-L1 & 7 & Published & 33.3 (21.8) & \rankThird{81.0} (8.2) & \rankSecond{95.2} (8.2) & 4.8 (8.2) & 28.6 (49.5) & 0.0 (0.0)\\*
 &  & Retest & 23.8 (21.8) & 14.3 (14.3) & 0.0 (0.0) & \rankFirst{90.5} (8.2) & 4.8 (8.2) & 0.0 (0.0)\\
\addlinespace[1pt]
1433E & 6 & Published & 11.1 (9.6) & \rankThird{83.3} (0.0) & \rankSecond{88.9} (9.6) & 5.6 (9.6) & 50.0 (44.1) & 0.0 (0.0)\\*
 &  & Retest & 27.8 (9.6) & 5.6 (9.6) & 0.0 (0.0) & 11.1 (9.6) & 0.0 (0.0) & 0.0 (0.0)\\
\addlinespace[1pt]
IL-6R & 1 & Published & 0.0 (0.0) & \rankSecond{66.7} (57.7) & \rankFirst{100.0} (0.0) & 0.0 (0.0) & \rankThird{33.3} (57.7) & 0.0 (0.0)\\*
 &  & Retest & \rankSecond{66.7} (57.7) & 0.0 (0.0) & 0.0 (0.0) & 0.0 (0.0) & \rankThird{33.3} (57.7) & \rankThird{33.3} (57.7)\\
Target X & 26 & Published & 16.7 (9.7) & 60.3 (15.5) & 84.6 (6.7) & 0.0 (0.0) & 1.3 (2.2) & 0.0 (0.0)\\*
 &  & Retest & 33.3 (5.9) & 23.1 (10.2) & 19.2 (3.8) & 11.5 (10.2) & 2.6 (4.4) & 0.0 (0.0)\\
\bottomrule
\end{tabular*}
\end{table}

\begin{table}[!tp]\centering\small
\caption{Target-specific literature and retest accuracy averaged across 12 \modelname{LLM}s.}\label{tab:lit-target}
\setlength{\tabcolsep}{3pt}\renewcommand{\arraystretch}{1.10}
\begin{tabular*}{\linewidth}{@{\extracolsep{\fill}}lrrrrr@{}}\toprule
 & & \multicolumn{2}{c}{Retest outcome} & Literature ACC (\%) & Retest ACC (\%)\\
\cmidrule(lr){3-4}
Target & Pairs & Positive & Negative & Mean (SD) & Mean (SD)\\
\midrule
Protein A & 2 & 2 & 0 & 65.3 (2.4) & 65.3 (2.4)\\
LEP & 1 & 1 & 0 & 50.0 (0.0) & 50.0 (0.0)\\
MMP2 & 1 & 1 & 0 & 50.0 (8.3) & 50.0 (8.3)\\
1433B & 1 & 1 & 0 & 44.4 (9.6) & 44.4 (9.6)\\
IL-6 & 1 & 1 & 0 & 44.4 (9.6) & 44.4 (9.6)\\
TNFL9 & 1 & 1 & 0 & 44.4 (4.8) & 44.4 (4.8)\\
S100A4 & 5 & 4 & 1 & 43.9 (5.1) & 39.4 (1.9)\\
CCL2 & 13 & 9 & 4 & 46.4 (2.3) & 39.3 (1.6)\\
IL-3 & 1 & 0 & 1 & 38.9 (9.6) & 38.9 (12.7)\\
IL-7R\(\alpha\) & 4 & 4 & 0 & 38.9 (6.4) & 38.9 (6.4)\\
InsulinR & 3 & 0 & 3 & 26.9 (11.2) & 38.9 (8.3)\\
AHSP & 1 & 1 & 0 & 33.3 (8.3) & 33.3 (8.3)\\
HNMT & 6 & 1 & 5 & 24.5 (3.5) & 32.9 (3.5)\\
IL-20 & 4 & 1 & 3 & 38.9 (4.8) & 31.9 (2.4)\\
Ephrin-A1 & 21 & 0 & 21 & 30.4 (3.2) & 31.3 (4.2)\\
ONCM & 1 & 0 & 1 & 33.3 (8.3) & 30.6 (12.7)\\
Target X & 26 & 5 & 21 & 44.3 (3.1) & 28.7 (1.6)\\
PRL & 1 & 0 & 1 & 47.2 (4.8) & 27.8 (9.6)\\
IL-6R & 1 & 0 & 1 & 47.2 (4.8) & 27.8 (4.8)\\
BHRF1 & 12 & 11 & 1 & 25.0 (3.6) & 26.9 (4.6)\\
PD-L1 & 7 & 0 & 7 & 56.3 (5.0) & 23.8 (3.1)\\
PMVK & 4 & 3 & 1 & 16.7 (2.1) & 22.9 (2.1)\\
1433E & 6 & 0 & 6 & 48.6 (1.4) & 21.8 (4.2)\\
\bottomrule\end{tabular*}
\end{table}

\paragraph{Interpreting the two reference labels.}
For each target, Table~\ref{tab:lit-target} averages accuracy over 12 models for each wording and reports the mean and sample SD across wordings. Table~\ref{tab:lit-models} gives the corresponding model-specific results by target and reference.
\begin{figure}[!tp]\centering
\includegraphics[width=\linewidth]{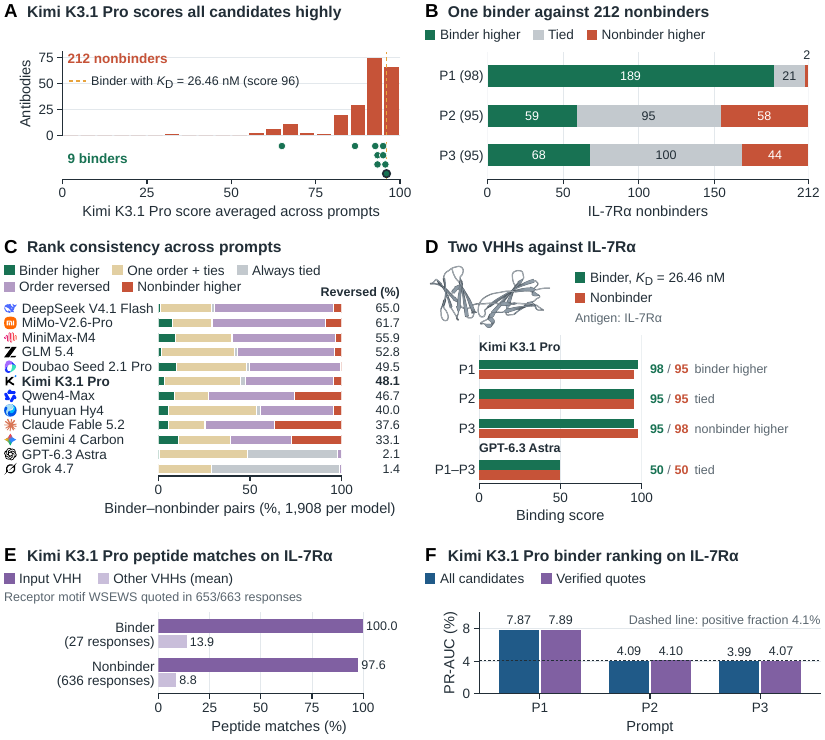}
\caption{Prompt effects on IL-7R$\alpha$. \textbf{A}, \modelname{Kimi K3.1 Pro} scores for all 221 candidates, averaged across prompts. \textbf{B}, One binder ($K_D=26.46$~nM) ranked against 212 nonbinders under each prompt. \textbf{C,D}, Ranking changes across all binder--nonbinder pairs and an individual example. \textbf{E}, Quoted peptides matching the input VHH or other VHHs. \textbf{F}, PR-AUC for all candidates and the subset with verified quotations (dashed line, binder fraction).}
\label{fig:supp-binder-case}\label{fig:supp-wording}
\end{figure}
Of 212 nonbinders, 23, 153 and 144 scored at least as high as the binder under prompts 1, 2 and 3, respectively.

\modelname{Astra 6.3} tied 940 of 1,908 IL-7R$\alpha$ comparisons under all three prompts. \modelname{Kimi K3.1 Pro} reversed 917/1,908 comparisons (48.1\%, 95\% interval 37.9--59.2\%). Panel~D shows the 26.46~nM binder and the first nonbinder by sample ID with a reversal.

\modelname{Kimi K3.1 Pro} quoted a peptide from the input VHH in all 27 binder responses and 97.6\% of 636 nonbinder responses (other VHHs, 13.9\% and 8.8\%). It quoted the receptor motif WSEWS in 653/663 responses. Requiring both quotations retained 9 binders among 218 candidates for prompt 1, 8 among 215 for prompt 2 and 9 among 210 for prompt 3. PR-AUC was 7.87\%, 4.09\% and 3.99\% across all candidates and 7.89\%, 4.10\% and 4.07\% in the respective subsets.
\paragraph{Reasons given for binding scores.} The two POISK examples were P14C04 and its matched decoy, both scored against LAG3. Six AbGround candidates were sampled within target, assay outcome and batch. All 12 models received the open-explanation prompt for each example and the sequence-evidence prompt for the six AbGround candidates.

We annotated each open explanation for the use of sequence or structural features, a comparison with a known antibody or pairing, an explicit binding prior, and a stated lack of evidence for the particular pair. Labels could co-occur. The known-antibody category required an explicit comparison between the candidate and a known antibody. Figure~\mainfigref{fig:prospective-rationales}{7}A compares all 12 models on the LAG3 pair and an IL-7R$\alpha$ binder and nonbinder. Panel B illustrates individual answers for LAG3 and PD-L1. In the case comparisons, the original POISK prompt requested a score and abstention flag, and the original AbGround score used prompt P1.

\begingroup
\newcommand{\modelLink}[2]{\href{#1}{\underline{#2}}}
\newcommand{\modelID}[1]{{\footnotesize\texttt{#1}}}
\begin{table}[!tp]
\caption{Protein folding models (\modelname{PFM}s) used in the POISK comparisons.}\label{tab:fold-resources}
\small
\setlength{\tabcolsep}{4pt}
\renewcommand{\arraystretch}{1.15}
\begin{tabular}{@{}p{0.255\linewidth}p{0.337\linewidth}p{0.365\linewidth}@{}}
\toprule
\textbf{Model and score file ID} & \textbf{Prediction task} & \textbf{Developer checkpoints and resources}\\
\midrule
\textbf{\modelname{AlphaFold-Multimer}}\par\modelID{alphafold2} &
Multichain protein structures and confidence in chain placement. &
Five v3 parameter sets, \modelID{model\_1\_multimer\_v3} through \modelID{model\_5\_multimer\_v3}.\par
\modelLink{https://doi.org/10.1101/2021.10.04.463034}{Paper}\quad
\modelLink{https://github.com/google-deepmind/alphafold/tree/v2.3.2}{Code}\quad
\modelLink{https://github.com/google-deepmind/alphafold/blob/v2.3.2/scripts/download_alphafold_params.sh}{Weights}\\
\addlinespace[5pt]
\textbf{\modelname{Boltz-2}}\par\modelID{boltz2} &
Complex structures and confidence. A separate head estimates small-molecule affinity. &
\modelID{boltz2\_conf.ckpt} for structure and confidence.\par
\modelLink{https://doi.org/10.1101/2025.06.14.659707}{Paper}\quad
\modelLink{https://github.com/jwohlwend/boltz}{Code}\quad
\modelLink{https://huggingface.co/boltz-community/boltz-2/tree/6fdef46d763fee7fbb83ca5501ccceff43b85607}{Weights}\\
\addlinespace[5pt]
\textbf{\modelname{IntelliFold v2}}\par\modelID{intellifold2} &
All-atom structures and confidence from a diffusion model trained for structural consistency. &
\modelID{intellifold\_v2.pt} (standard v2 release).\par
\modelLink{https://doi.org/10.64898/2026.02.09.704787}{Paper}\quad
\modelLink{https://github.com/IntelliGen-AI/IntelliFold}{Code}\quad
\modelLink{https://huggingface.co/intelligenAI/intellifold/tree/main}{Weights}\\
\addlinespace[5pt]
\textbf{\modelname{OpenFold3}}\par\modelID{openfold3} &
All-atom protein, nucleic acid and small-molecule complexes. &
Preview 1, \modelID{of3\_ft3\_v1.pt}. Preview 2, \modelID{of3-p2-155k.pt}.\par
\modelLink{https://portal.openfold.io/reports/of3p2_technical_report.pdf}{Report}\quad
\modelLink{https://github.com/aqlaboratory/openfold-3}{Code}\quad
\modelLink{https://openfold-3.readthedocs.io/en/latest/parameters_reference.html}{Weights}\\
\addlinespace[5pt]
\textbf{\modelname{Protenix-v1}}\par\modelID{protenixv1} &
All-atom structures and confidence, with antibody docking evaluated across sampling settings. &
\modelID{protenix\_base\_default\_}\allowbreak\modelID{v1.0.0.pt}.\par
\modelLink{https://doi.org/10.64898/2026.02.05.703733}{Paper}\quad
\modelLink{https://github.com/bytedance/Protenix}{Code}\quad
\modelLink{https://github.com/bytedance/Protenix/blob/main/protenix/web_service/dependency_url.py}{Weights}\\
\addlinespace[5pt]
\textbf{\modelname{Protenix-v2}}\par\modelID{protenixv2} &
All-atom structures and confidence, with improved antibody docking over v1 in developer benchmarks. &
\modelID{protenix-v2.pt}.\par
\modelLink{https://doi.org/10.64898/2026.04.10.717613}{Paper}\quad
\modelLink{https://github.com/bytedance/Protenix}{Code}\quad
\modelLink{https://github.com/bytedance/Protenix/blob/main/protenix/web_service/dependency_url.py}{Weights}\\
\bottomrule
\end{tabular}
\end{table}

\subsection*{Score files and chain definitions}
The \modelLink{https://doi.org/10.5281/zenodo.21775623}{POISK v1.1 archive} supplies 22,494 complexes per \modelname{PFM} (Table~\ref{tab:fold-resources}). We used the mean of the heavy- and light-chain ipSAE scores directed toward the antigen.

\subsection*{Structure prediction in POISK}
POISK supplied all six \modelname{PFM}s with identical ColabFold alignments and no structural templates, retaining the highest-confidence of five predictions per complex. \modelname{AlphaFold-Multimer} used five parameter sets and each diffusion model used five seeds with one sample per seed. POISK did not specify the \modelname{OpenFold3} preview.
\endgroup

\begin{table}[!tp]\centering\footnotesize
\caption{Antibody rankings and shortlist yield by structural confidence measure.}\label{tab:assayfoldsens}
\setlength{\tabcolsep}{3pt}\renewcommand{\arraystretch}{1.08}
\begin{tabular*}{\linewidth}{@{\extracolsep{\fill}}llrrrr@{}}\toprule
 &  & \multicolumn{2}{c}{Literature retest} & \multicolumn{2}{c}{IL-7R\(\alpha\)}\\
\cmidrule(lr){3-4}\cmidrule(l){5-6}
Score & Model & PR-AUC (\%) & \shortstack{Nonbinders\\in bottom 10} & PR-AUC (\%) & \shortstack{Binders\\in top 10}\\
\midrule
\multicolumn{2}{l}{Random ranking} & 65.7 & 6.26 & 6.2 & 0.41\\
\midrule
\multirow{4}{*}{ipSAE (10\,\AA)} & \modelname{AlphaFold 3} & \rankFirst{68.1} & \rankFirst{8.00} & \rankSecond{19.2} & \rankFirst{2.00}\\
 & \modelname{Protenix} & \rankSecond{65.1} & \rankSecond{5.00} & \rankThird{16.3} & \rankThird{0.00}\\
 & \modelname{Mol-1} & \rankThird{63.9} & \rankThird{4.00} & \rankFirst{28.7} & \rankFirst{2.00}\\
 & \modelname{Boltz-2} & 62.2 & \rankFirst{8.00} & 11.6 & \rankSecond{1.00}\\
\midrule
\multirow{4}{*}{ipSAE (15\,\AA)} & \modelname{AlphaFold 3} & \rankFirst{68.3} & \rankSecond{7.27} & \rankSecond{19.2} & \rankFirst{2.00}\\
 & \modelname{Protenix} & \rankSecond{66.1} & \rankThird{6.00} & \rankThird{16.3} & \rankThird{0.00}\\
 & \modelname{Mol-1} & \rankThird{64.3} & 3.00 & \rankFirst{28.7} & \rankFirst{2.00}\\
 & \modelname{Boltz-2} & 63.6 & \rankFirst{8.00} & 11.6 & \rankSecond{1.00}\\
\midrule
\multirow{4}{*}{Native ipTM} & \modelname{AlphaFold 3} & \rankFirst{68.3} & \rankSecond{7.33} & \rankFirst{34.7} & \rankFirst{3.75}\\
 & \modelname{Protenix} & \rankSecond{65.6} & \rankThird{5.00} & \rankSecond{28.7} & \rankSecond{3.00}\\
 & \modelname{Boltz-2} & \rankThird{62.8} & \rankFirst{8.00} & 13.6 & \rankThird{2.00}\\
 & \modelname{Mol-1} & 62.2 & 3.00 & \rankThird{25.3} & \rankThird{2.00}\\
\midrule
\multirow{4}{*}{iPAE} & \modelname{Protenix} & \rankFirst{71.5} & \rankSecond{7.00} & \rankThird{16.0} & \rankThird{1.00}\\
 & \modelname{AlphaFold 3} & \rankSecond{66.2} & \rankFirst{8.00} & \rankFirst{29.1} & \rankFirst{4.00}\\
 & \modelname{Mol-1} & \rankThird{63.5} & \rankSecond{7.00} & \rankSecond{25.4} & \rankSecond{2.00}\\
 & \modelname{Boltz-2} & 59.9 & \rankFirst{8.00} & 8.7 & 0.00\\
\bottomrule\end{tabular*}

\end{table}

\subsection*{Structural confidence scores for the AbGround assays}
All four \modelname{PFM}s scored the literature retests and the IL-7R$\alpha$ panel. \modelname{Boltz-2}, \modelname{Mol-1} and \modelname{Protenix} scored all 105 PD-L1 candidates.

For a protein pair, the \href{https://github.com/DunbrackLab/IPSAE/blob/main/ipsae.py}{ipSAE reference implementation (version 4)} sets the length scale in the main-text directional score (Eq.~\mainfigref{eq:ipsae}{1}) to
\begin{equation}
 d_0(n)=\max\!\left\{1,\;1.24\bigl(\max\{n,26\}-15\bigr)^{1/3}-1.8\right\}\,\text{\AA}.
 \label{eq:ipsae-scale}
\end{equation}
Here \(n\) counts partner residues with PAE below \(\tau\) for the anchor. The reference script also reports the larger of the two directional scores as a symmetric score. The released POISK scores used a 10~\AA{} PAE cutoff, and the released POISK contact counts used a 10~\AA{} distance cutoff (Table~\ref{tab:fold-resources}).

In the \href{https://github.com/google-deepmind/alphafold/blob/main/alphafold/common/confidence.py}{\modelname{AlphaFold} definition of ipTM}, \(p_{ijb}\) is the probability of error bin \(b\) (midpoint \(c_b\)) for pair \(i,j\). For two protein chains with unit residue weights, \(O_i\) contains the residues opposite \(i\), and \(N\) counts residues in both chains. The error probabilities give
\[
 e_{ij}=\sum_b p_{ijb}c_b,\qquad
 \mathrm{ipTM}=\max_i\frac{1}{|O_i|}\sum_{j\in O_i}
                    \sum_b\frac{p_{ijb}}{1+(c_b/d_{\rm TM})^2},
\]
where \(d_{\rm TM}=[1.24(\max\{N,19\}-15)^{1/3}-1.8]\,\text{\AA}\). Thus ipTM weights each error bin before averaging, whereas ipSAE transforms each qualifying pair's expected error.

AbGround used \(\mathrm{ipSAE}_{10}\) (\(\tau=10\)~\AA). Table~\ref{tab:assayfoldsens} compares rankings by \(\mathrm{ipSAE}_{15}\), interface predicted TM score (ipTM) and negative interface predicted aligned error (iPAE), with higher values favoring binding.

\begin{table}[!tp]\centering\footnotesize
\caption{Binder recall (\%) at three IL-7R\(\alpha\) shortlist sizes. \modelname{LLM} values are prompt means (SD).}\label{tab:screen-depth}
\setlength{\tabcolsep}{3pt}\renewcommand{\arraystretch}{1.08}
\begin{tabular*}{\linewidth}{@{\extracolsep{\fill}}llrrr@{}}\toprule
Class & Model & Top 10 & Top 20 & Top 30\\
\midrule
\multicolumn{2}{l}{Random ranking} & 4.52 & 9.05 & 13.57\\
\midrule
\multirow{12}{*}{\modelname{LLM}} & \modelname{Astra 6.3} & \rankFirst{6.41} (4.10) & \rankThird{9.79} (2.20) & \rankThird{14.06} (1.82)\\
 & \modelname{Kimi K3.1 Pro} & \rankSecond{6.03} (7.46) & 9.64 (8.73) & 12.40 (8.54)\\
 & \modelname{DeepSeek V4.1 Flash} & \rankThird{4.98} (4.32) & \rankSecond{11.21} (10.89) & \rankSecond{17.58} (19.71)\\
 & \modelname{Doubao Seed 2.1 Pro} & 4.92 (8.16) & \rankFirst{15.53} (12.19) & \rankFirst{23.55} (17.60)\\
 & \modelname{MiniMax-M4} & 4.31 (4.91) & 8.62 (9.83) & 13.64 (13.84)\\
 & \modelname{Grok 4.7} & 4.20 (0.18) & 8.40 (0.37) & 12.59 (0.55)\\
 & \modelname{Hunyuan Hy4} & 4.04 (6.64) & 8.92 (11.74) & 11.77 (9.29)\\
 & \modelname{Gemini 4 Carbon} & 1.87 (0.29) & 3.87 (0.49) & 5.87 (0.69)\\
 & \modelname{Fable 5.2} & 0.57 (0.99) & 3.42 (5.92) & 3.70 (6.42)\\
 & \modelname{GLM 5.4} & 0.00 (0.00) & 3.70 (6.42) & 7.73 (4.59)\\
 & \modelname{MiMo-V2.6-Pro} & 0.00 (0.00) & 2.07 (3.11) & 6.71 (5.72)\\
 & \modelname{Qwen4-Max} & 0.00 (0.00) & 0.00 (0.00) & 2.72 (2.20)\\
\midrule
\multirow{4}{*}{\modelname{PFM}} & \modelname{AlphaFold 3} & \rankFirst{22.22} & \rankThird{22.22} & \rankThird{55.56}\\
 & \modelname{Mol-1} & \rankFirst{22.22} & \rankFirst{55.56} & \rankSecond{66.67}\\
 & \modelname{Boltz-2} & \rankSecond{11.11} & \rankThird{22.22} & 22.22\\
 & \modelname{Protenix} & \rankThird{0.00} & \rankSecond{33.33} & \rankFirst{77.78}\\
\bottomrule\end{tabular*}
\end{table}

For a random shortlist of \(K\) among \(N\) candidates, expected recall is \(100K/N\) percent.

\section*{Screening cost and reasoning tokens}

\noindent\textbf{POISK screening cost.} Top-1 accuracy used all 1,620 screening lists. To estimate cost per 100 distinct antibody--antigen inputs, we used the 3,789 of 3,977 inputs with complete billing across all 12 \modelname{LLM}s. Reusing a score across lists incurred no additional cost. We converted costs to US dollars at the 2 December 2026 central parity rate of CNY~6.7079 per dollar.

\begin{figure}[!tp]\centering
\includegraphics[width=\linewidth]{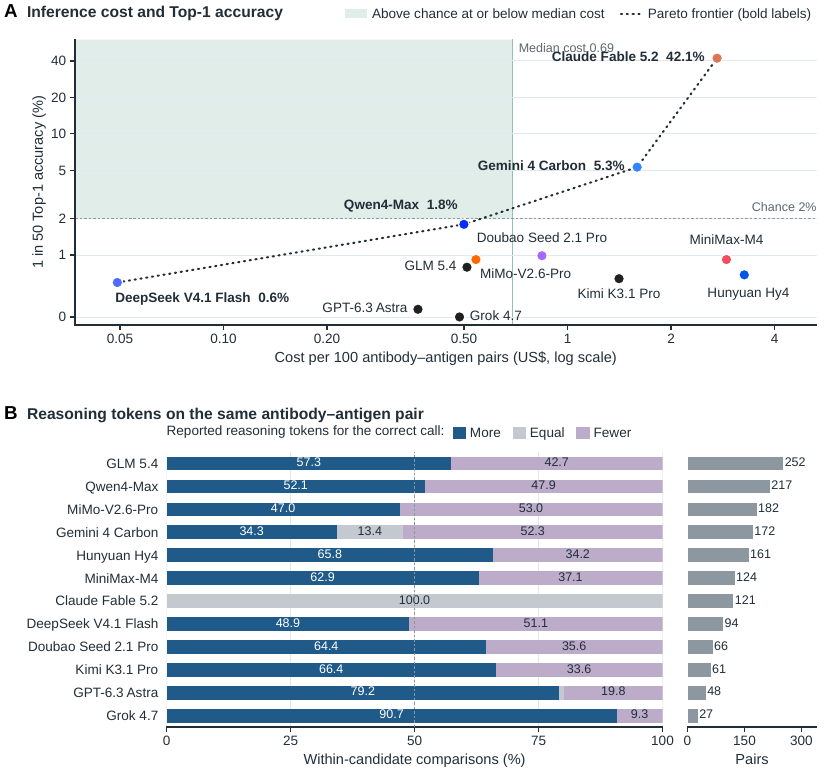}
\caption{Inference cost and reasoning tokens. \textbf{A}, Cost per 100 pairs and Top-1 accuracy in 1 in 50 Binder Selection. Accuracy is linear through 1\% and logarithmic above it. \textbf{B}, Reported reasoning tokens for correct versus incorrect or undecided calls on the same pair.}
\label{fig:supp-screening-cost}\label{fig:supp-matched-reasoning}
\par\smallskip{\raggedright\footnotesize \textbf{1 in 50 Binder Selection.} Only \modelname{Fable 5.2} (42.1\%) and \modelname{Gemini 4 Carbon} (5.3\%) exceeded the 2\% random Top-1 rate.\par}
\end{figure}

\section*{Reported token use across prompt wordings}

Input and output medians pool all three prompt wordings. Reasoning counts are service-reported.

\begin{table}[!tp]\centering\footnotesize
\caption{Median tokens per answer on a matched set of 409 VHH--antigen pairs (123 literature retests, 221 IL-7R$\alpha$ and the original 65 PD-L1 candidates), scored under three prompt wordings by all 12 models.}\label{tab:prompt-token-usage}
\begin{tabular*}{\linewidth}{@{\extracolsep{\fill}}lrrrrr@{}}\toprule
Model & Input & Output & \multicolumn{3}{c}{Reported reasoning tokens}\\
 &  &  & P1 & P2 & P3\\
\midrule
\modelname{Hunyuan Hy4} & 261 & 22,432 & 23,256 & 22,115 & 21,602\\
\modelname{Doubao Seed 2.1 Pro} & 284 & 14,935 & 14,928 & 15,734 & 14,293\\
\modelname{MiMo-V2.6-Pro} & 259 & 13,167 & 11,523 & 15,618 & 13,302\\
\modelname{DeepSeek V4.1 Flash} & 292 & 7,474 & 7,919 & 6,441 & 7,837\\
\modelname{MiniMax-M4} & 428 & 6,149 & 6,483 & 6,140 & 5,892\\
\modelname{Kimi K3.1 Pro} & 334 & 4,329 & 4,322 & 4,433 & 4,084\\
\modelname{Qwen4-Max} & 277 & 1,156 & 937 & 1,251 & 1,195\\
\modelname{GLM 5.4} & 256 & 983 & 870 & 1,150 & 786\\
\modelname{Grok 4.7} & 1,479 & 938 & 1,160 & 959 & 809\\
\modelname{Gemini 4 Carbon} & 468 & 674 & 0 & 392 & 288\\
\modelname{Fable 5.2} & 412 & 281 & 0 & 0 & 0\\
\modelname{Astra 6.3} & 248 & 49 & 30 & 55 & 23\\
\bottomrule\end{tabular*}

\end{table}

\paragraph{Reasoning tokens and correct binding calls.}
Across three wordings for each of 409 pairs, we compared reported reasoning tokens when two wordings produced different outcomes (correct versus incorrect or undecided). The correct call used more tokens in 226 of 434 prompt comparisons (217 antibody--antigen pairs) for \modelname{Qwen4-Max} and 212 of 322 (161 pairs) for \modelname{Hunyuan Hy4} (Fig.~\ref{fig:supp-matched-reasoning}B).

\begin{table}[!tp]\centering\small
\caption{Concordance within matched patent assay contexts across 70 targets. For \modelname{LLM}s, mean and SD are calculated across three prompt wordings.}\label{tab:aff-context}
\begin{tabular}{@{}llrr@{}}\toprule
Class & Model & Concordance (\%) & SD (percentage points)\\\midrule
\multirow{12}{*}{\modelname{LLM}} & \modelname{Fable 5.2} & \rankFirst{53.2} & 4.2\\
 & \modelname{Hunyuan Hy4} & \rankSecond{50.9} & 3.2\\
 & \modelname{Qwen4-Max} & \rankThird{50.4} & 1.2\\
 & \modelname{DeepSeek V4.1 Flash} & 50.4 & 0.8\\
 & \modelname{Kimi K3.1 Pro} & 50.3 & 1.9\\
 & \modelname{Doubao Seed 2.1 Pro} & 50.3 & 1.7\\
 & \modelname{MiMo-V2.6-Pro} & 50.3 & 2.6\\
 & \modelname{Astra 6.3} & 50.3 & 0.4\\
 & \modelname{Grok 4.7} & 50.0 & 0.0\\
 & \modelname{GLM 5.4} & 49.9 & 0.7\\
 & \modelname{Gemini 4 Carbon} & 49.8 & 0.7\\
 & \modelname{MiniMax-M4} & 49.5 & 1.4\\
\midrule
\multirow{6}{*}{\modelname{PFM}} & \modelname{IntelliFold v2} & \rankFirst{57.5} & ---\\
 & \modelname{OpenFold3} & \rankSecond{54.9} & ---\\
 & \modelname{Protenix-v1} & \rankThird{50.4} & ---\\
 & \modelname{AlphaFold-Multimer} & 50.2 & ---\\
 & \modelname{Protenix-v2} & 48.5 & ---\\
 & \modelname{Boltz-2} & 46.3 & ---\\
\bottomrule\end{tabular}
\end{table}

\section*{Pairwise affinity ranking within reported assay contexts}
For within-assay ranking, we grouped records by patent, UniProt accession, exact antigen sequence and reported assay method. Of the 495 records, 428 contributed 1,310 comparisons between antibodies with distinct \(K_D\) values, across 91 assay groups and 70 targets. The antibody with the lower \(K_D\) earned one point for a higher model score and half a point for a tie. We averaged this credit within targets and then equally across targets. For \modelname{LLM}s, the table reports the mean and sample SD across prompt wordings.

\begin{table}[!tp]\centering\small
\caption{AbGround true positives (TP) and true negatives (TN) at \(\mathrm{ipSAE}_{10}\geq 0.30\).}\label{tab:assayfold-calls}
\begin{tabular*}{\linewidth}{@{\extracolsep{\fill}}lrrrrr@{}}\toprule
 & \multicolumn{2}{c}{Literature retest} & \multicolumn{2}{c}{IL-7R\(\alpha\)} & PD-L1\\
\cmidrule(lr){2-3}\cmidrule(lr){4-5}\cmidrule(l){6-6}
Model & TP (of 46) & TN (of 77) & TP (of 9) & TN (of 212) & TN (of 105)\\
\midrule
\modelname{AlphaFold 3} & 29 & 31 & 9 & 84 & ---\\
\modelname{Mol-1} & 34 & 19 & 9 & 101 & 48\\
\modelname{Boltz-2} & 45 & 2 & 9 & 45 & 3\\
\modelname{Protenix} & 30 & 15 & 9 & 72 & 36\\
\bottomrule\end{tabular*}

\end{table}
\paragraph{Binary binding calls.}
All four \modelname{PFM}s used the same threshold across targets and cohorts (Table~\ref{tab:assayfold-calls}). Ranking metrics use the continuous scores.

\begin{figure}[!tp]\centering
\includegraphics[width=\linewidth]{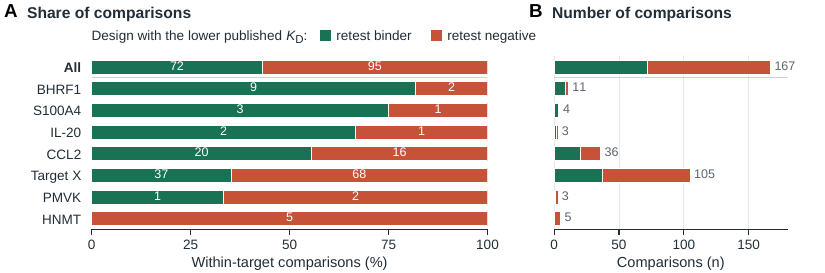}
\caption{Published affinity in 167 same-target binder--nonbinder pairs. \textbf{A}, Fraction with lower published $K_D$ for each retest outcome. \textbf{B}, Pair counts by target.}
\label{fig:supp-published-order}
\end{figure}

\paragraph{Published affinity and binding on retest.}
Of 167 within-target comparisons, 72 favored the retest binder by published \(K_D\). Of the 95 discordant comparisons, 68 came from Target X, 16 from CCL2, five from HNMT, two each from BHRF1 and PMVK, and one each from IL-20 and S100A4.

Among \modelname{PFM}s, only \modelname{AlphaFold 3} ranked the CCL2-02 binder above CCL2-18 (ipSAE$_{10}$ 0.628 versus 0.411). At the shared 0.30 cutoff, \modelname{AlphaFold 3} and \modelname{Boltz-2} called both VHHs positive, \modelname{Mol-1} called both negative, and \modelname{Protenix} called only CCL2-18 positive (main Fig.~\mainfigref{fig:wet}{5}C).

\begin{table}[!tp]\centering\small
\caption{Target-weighted win rates for a larger binder--decoy margin on the original antigen. All models scored the same 190 pairs under three prompts. Ties received half credit.}\label{tab:swap-margin}
\begin{tabular}{@{}lrr@{}}\toprule
Model & Mean (\%) & SD (percentage points)\\\midrule
\modelname{Fable 5.2} & 70.8 & 2.3\\
\modelname{Kimi K3.1 Pro} & 50.9 & 4.0\\
\modelname{MiniMax-M4} & 50.8 & 1.4\\
\modelname{Gemini 4 Carbon} & 50.2 & 4.3\\
\modelname{GLM 5.4} & 50.1 & 1.6\\
\modelname{Doubao Seed 2.1 Pro} & 50.1 & 2.1\\
\modelname{Grok 4.7} & 50.0 & 0.0\\
\modelname{Astra 6.3} & 49.8 & 0.2\\
\modelname{MiMo-V2.6-Pro} & 49.6 & 0.6\\
\modelname{DeepSeek V4.1 Flash} & 49.4 & 0.2\\
\modelname{Qwen4-Max} & 49.0 & 2.0\\
\modelname{Hunyuan Hy4} & 48.5 & 3.1\\
\bottomrule\end{tabular}
\end{table}
\paragraph{Interpreting the margin score.}
For each antigen, the margin is the patent binder's score minus its decoy's score. A pair receives one point if this margin is larger on the original antigen than on the replacement, half a point if the margins are equal, and zero otherwise. The table gives the mean percentage score across 45 equally weighted targets. SD measures variation across the three prompt wordings.

\section*{Antigen epitope prediction}
\paragraph{Patent annotations.} All models evaluated the same 50 antigens. The original patents supplied annotations for 33, and the POISK archive supplied the other 17. An annotated interval may include several residues.

\paragraph{Epitope hit rate.} Each antigen received one prediction under each of three prompt wordings. A prediction scored one if any reported residue overlapped a patent-annotated position, and zero otherwise, including an empty list. An antigen's score is its fraction of hits across the three wordings. The hit rate is the mean of these 50 scores, expressed as a percentage.

Main Fig.~\mainfigref{fig:task-overview}{1}H shows the sample SD of the three wording-specific hit rates. The table also reports the sample SD of the 50 per-antigen scores. Both SDs are in percentage points. For the random reference, we calculated the probability of at least one hit if the same number of positions were sampled uniformly without replacement from each antigen, then averaged over the same 150 responses.

\begin{table}[!tp]
\centering\small
\caption{Patent epitope hits on 50 antigens under three prompts. SDs are in percentage points. Random baselines match the number of positions nominated for each antigen and prompt.}
\label{tab:patent-epitope-final}
\setlength{\tabcolsep}{4pt}
\begin{tabular}{lrrrrrrr}
\toprule
Model & P1 & P2 & P3 & \shortstack[r]{Hit rate\\(\%)} & \shortstack[r]{Prompt\\SD} & \shortstack[r]{Antigen\\SD} & \shortstack[r]{Random\\(\%)}\\
\midrule
\modelname{Fable 5.2} & 29/50 & 31/50 & 30/50 & 60.0 & 2.0 & 47.1 & 54.8\\
\modelname{Gemini 4 Carbon} & 25/50 & 27/50 & 26/50 & 52.0 & 2.0 & 45.8 & 53.5\\
\modelname{Qwen4-Max} & 25/50 & 23/50 & 24/50 & 48.0 & 2.0 & 42.1 & 52.3\\
\modelname{MiMo-V2.6-Pro} & 23/50 & 17/50 & 23/50 & 42.0 & 6.9 & 39.2 & 52.6\\
\modelname{DeepSeek V4.1 Flash} & 23/50 & 19/50 & 20/50 & 41.3 & 4.2 & 39.0 & 49.9\\
\modelname{Doubao Seed 2.1 Pro} & 21/50 & 21/50 & 19/50 & 40.7 & 2.3 & 44.3 & 52.8\\
\modelname{Kimi K3.1 Pro} & 26/50 & 12/50 & 22/50 & 40.0 & 14.4 & 36.9 & 44.8\\
\modelname{Hunyuan Hy4} & 18/50 & 18/50 & 21/50 & 38.0 & 3.5 & 36.9 & 46.4\\
\modelname{Astra 6.3} & 22/50 & 17/50 & 18/50 & 38.0 & 5.3 & 43.6 & 42.6\\
\modelname{GLM 5.4} & 20/50 & 14/50 & 22/50 & 37.3 & 8.3 & 36.0 & 44.3\\
\modelname{MiniMax-M4} & 18/50 & 17/50 & 18/50 & 35.3 & 1.2 & 37.1 & 49.2\\
\modelname{Grok 4.7} & 5/50 & 0/50 & 2/50 & 4.7 & 5.0 & 13.5 & 5.2\\
\bottomrule
\end{tabular}
\end{table}

\section*{Sources of literature retest sequences}

Six studies supplied the sequences and published affinities (Table~\ref{tab:retest-study-sources}). AbGround tested purified designs independently by BLI. Some targets occur in multiple studies.

\begin{table}[!tp]\centering\small
\caption{Published sources for the AbGround retests.}\label{tab:retest-study-sources}
\begin{tabular*}{\linewidth}{@{\extracolsep{\fill}}llrr@{}}\toprule
Study & Where to find the published data & Selected & Primary analysis\\\midrule
\href{https://doi.org/10.64898/2026.01.19.700484}{PPIFlow} & Yu et al., VHH design experiments & 81 & 81\\
\href{https://doi.org/10.1038/s41587-026-03187-0}{Germinal} & \href{https://media.springernature.com/full/springer-static/esm/art\%3A10.1038\%2Fs41587-026-03187-0/MediaObjects/41587_2026_3187_MOESM5_ESM.xlsx}{Supplementary Data 2} (sequences) and \href{https://media.springernature.com/full/springer-static/esm/art\%3A10.1038\%2Fs41587-026-03187-0/MediaObjects/41587_2026_3187_MOESM6_ESM.xlsx}{3} (affinities) & 18 & 18\\
\href{https://www.biorxiv.org/content/10.1101/2025.11.20.689494v1}{BoltzGen} & Tables 2 and 7(a), \href{https://proteinbase.com/collections/boltzgen-release}{Proteinbase release} & 13 & 12\\
\href{https://arxiv.org/html/2512.20263v1}{Latent-X2} & Appendix A & 7 & 7\\
\href{https://arxiv.org/html/2603.29727v2}{Latent-Y} & Appendix C (sequences) and Fig.~2 (affinities) & 3 & 3\\
\href{https://doi.org/10.1101/2025.09.12.675771}{IgGM} & Fig.~3d, Protein A designs VHH3-4M and VHH3-5M & 2 & 2\\\midrule
Total & & 124 & 123\\\bottomrule
\end{tabular*}
\end{table}

One PPIFlow design failed purification before BLI testing and was counted as negative in the primary analysis. The BoltzGen IDI2 design lacked a retest outcome and was excluded. The BoltzGen labels follow the original release, which predates the authors' \href{https://www.biorxiv.org/content/10.1101/2025.11.20.689494v2}{additional binding assays}.

Both Germinal BHRF1 parents C4 and D3 (ZP5-015 and ZP5-016) bound on retest. The workbook lists the published affinities of variants C4lego1 and D3lego1 for these parents. Supplementary Data~3 reports 1.82~$\mu$M for parent D3 and no $K_D$ for parent C4 on unmodified antigen. For IL-20 design D3 (ZP5-013), it reports 1.86~$\mu$M. The workbook assigns it the BHRF1 D3 value.

The main analysis uses the literature labels and affinities recorded in the assay workbook.

\hypertarget{si:seq-probes}{}\section*{Matched sequence controls}

\begin{table}[!tp]\centering\small
\caption{Target identification and CDR-H3 next-residue accuracy (\%), reported as mean $\pm$ sample SD across three prompt wordings.}\label{tab:sequence-controls}
\begin{tabular}{@{}lrrr@{}}\toprule
 & \multicolumn{2}{c}{Target Name Identification} & Next residue\\
\cmidrule(lr){2-3}Model & \shortstack[r]{Antigen Identification\\($n=45$)} & \shortstack[r]{Antibody-to-Antigen\\Prediction ($n=192$)} & CDR-H3 ($n=56$)\\\midrule
\modelname{Astra 6.3} & 66.7 $\pm$ 6.7 & 0.0 $\pm$ 0.0 & 24.4 $\pm$ 1.0\\
\modelname{DeepSeek V4.1 Flash} & 58.5 $\pm$ 3.4 & 0.7 $\pm$ 0.3 & 25.6 $\pm$ 4.5\\
\modelname{Doubao Seed 2.1 Pro} & 41.5 $\pm$ 11.0 & 0.2 $\pm$ 0.3 & 20.2 $\pm$ 4.1\\
\modelname{Fable 5.2} & 100.0 $\pm$ 0.0 & 14.2 $\pm$ 1.8 & 38.7 $\pm$ 3.7\\
\modelname{Gemini 4 Carbon} & 85.9 $\pm$ 10.0 & 3.6 $\pm$ 0.5 & 17.3 $\pm$ 10.8\\
\modelname{GLM 5.4} & 30.4 $\pm$ 7.8 & 0.0 $\pm$ 0.0 & 9.5 $\pm$ 3.7\\
\modelname{Grok 4.7} & 59.3 $\pm$ 2.6 & 0.3 $\pm$ 0.6 & 19.0 $\pm$ 2.7\\
\modelname{Hunyuan Hy4} & 84.4 $\pm$ 5.9 & 0.3 $\pm$ 0.3 & 20.8 $\pm$ 5.7\\
\modelname{Kimi K3.1 Pro} & 71.1 $\pm$ 6.7 & 0.7 $\pm$ 0.6 & 21.4 $\pm$ 6.2\\
\modelname{MiMo-V2.6-Pro} & 35.6 $\pm$ 5.9 & 0.2 $\pm$ 0.3 & 15.5 $\pm$ 5.2\\
\modelname{MiniMax-M4} & 35.6 $\pm$ 0.0 & 0.7 $\pm$ 0.3 & 25.0 $\pm$ 3.6\\
\modelname{Qwen4-Max} & 77.0 $\pm$ 7.1 & 0.5 $\pm$ 0.5 & 19.6 $\pm$ 1.8\\
\bottomrule\end{tabular}

\end{table}

\paragraph{Contact and distant surface masks.} The 23 antibodies had an original-antigen score above 50, a decrease of at least ten points after antigen substitution, and a \modelname{Protenix-v2} interface score of at least 0.6. Antigens contained at least 100 residues. At most two antibodies were included per target. In each predicted complex, ten contact positions were sampled with a fixed seed, and ten positions were chosen in a distant exposed patch. X indicated a residue hidden from the model. Each of the 46 masked inputs received one score. All four antigen conditions used the same scoring prompt.

For each antibody we subtracted the distant-masked score from the contact-masked score, averaged within targets, and gave each of the 19 targets equal weight. The mean change was $-2.53$ points (95\% interval $-5.84$ to $0.47$ from 5,000 target bootstrap draws). An exact two-sided Wilcoxon signed-rank test on the target means gave $P=0.192$ (16 nonzero differences in 19 targets). Twelve antibodies scored lower with contact masking, four tied and seven scored higher. We calculated the fraction of the original score advantage retained after contact masking from the target-weighted mean scores. Relative to the unrelated antigen (48.79), the fraction was 90.6\%, using the contact-masked (75.95) and original (78.76) means. The median number of separate masked runs was eight for the contact mask and one for the distant mask. The CD123 example had the median antibody-level change of $-2$ points. No binding measurements were made on masked inputs.

\paragraph{Public information and target identity.}
Table~\ref{tab:sequence-controls} reports target identification and CDR-H3 prediction on the same cases for all 12 models and three prompt wordings. Protein names were scored against prespecified UniProt aliases. To test whether identifying an antibody target predicted better screening performance, we compared antibodies within targets that included both identified and unidentified antibodies.

Among the later 128 pairs, seven targets had both identified and unidentified antibodies (12 and 24 antibodies, respectively). The additional loss on antigen replacement for the identified group was 23.8 score points for the binder (95\% CI 5.7 to 46.9) and $-0.6$ points for the binder-minus-decoy margin (95\% CI $-23.9$ to 24.2).

\paragraph{Target recognition and screening.} \leavevmode\hypertarget{probe:family-recognition}{} In the independent 64-family panel, \modelname{Fable 5.2} identified the target for seven of the 64 patent antibodies. Top-1 accuracy was averaged across the screening lists for each antibody. Its mean strict Top-1 rate in those families was 85.7\%, compared with 25.4\% in the remaining 57. On a separate 24-clone panel it preferred the correct target name for 20 antibody sequences. Using clone identifiers in place of sequences yielded ties for all 24 comparisons.

\paragraph{Binding prediction with sequence and name cues.} Across 24 patent antibody clones spanning 13 targets, all 12 \modelname{LLM}s scored both the original and replacement antigens under four input conditions sharing identical sequences. These comprised sequences alone, sequences plus the presented antigen name, sequences plus a neutral patent clone name (containing no target name), and sequences plus both names. The original-target win rate credited one point when the original antigen scored higher and half a point for a tie.

\paragraph{Antigen input controls.} In the first 64 pairs, all four models gave both antibodies a score of 50 when the antigen was withheld. \modelname{Fable 5.2}'s patent-binder win rate was 82.8\% with a replacement antigen sequence and 70.3\% with its name alone. Antigen residue permutations and the contributions of binder and decoy scores are reported in Tables~\ref{tab:antigen-permutation} and~\ref{tab:recognition-swap-components}.

\paragraph{Residue prediction.}
Positions were assigned under the International ImMunoGeneTics Information System (IMGT) scheme using Antigen Receptor Numbering and Receptor Classification (ANARCI)~\cite{diagnosticanarci,imgtvariable}. Each model predicted the next residue from the preceding residues. The prefix-order control presented the same residues in shuffled order. Table~\ref{tab:mechanism-residue} gives the corresponding comparison in AbGround literature and prospective VHHs.

\paragraph{Publication history at a fixed target.} \leavevmode\hypertarget{probe:il7r-transfer}{} Against the same 212 IL-7R$\alpha$ nonbinders, \modelname{Fable 5.2} achieved 6.22\% PR-AUC for four published binders and 1.80\% averaged across all 126 four-binder subsets of the nine prospective binders. Both comparisons had a binder prevalence of 4/216. The four published VHHs formed one family at 90\% sequence identity, so sequence family and publication history could both contribute to the difference.

In a separate comparison that included earlier model versions, published and prospective IL-7R$\alpha$ PR-AUC at matched prevalence were 2.58\% and 2.90\% for \modelname{DeepSeek V4.1 Flash}, 2.13\% and 4.37\% for \modelname{GLM 5.3}, and 1.85\% for both groups for \modelname{Astra 6.2}.

\paragraph{Antibody likelihood and decoy provenance.}
Both chains matched one paired human OAS record for 7,647 of 11,247 POISK decoys and zero of 11,247 patent binders. We inferred the remaining decoys were generated. In our 192 pairs, 143 decoys matched OAS and 49 fell in the germline-reverted group. Antibody-only baselines included masked-residue mean log-likelihoods from \modelname{AbLang} and \modelname{ESM-2}, heavy-chain identity to the closest human germline V gene, and CDR-H3 length~\cite{ablang,esmfold}.

\begin{table}[!tp]\centering\small
\caption{Correct next residues with intact and shuffled prefixes in AbGround VHHs. Entries give intact/shuffled counts, with the number of matched sites in parentheses.}\label{tab:mechanism-residue}
\begin{tabular}{@{}llrr@{}}\toprule
Model & Region & Literature retest VHHs & Prospective VHHs\\\midrule
\modelname{Fable 5.2} & FR3 & 8/2 (9) & 8/1 (10)\\
 & CDR-H3 & 0/0 (9) & 1/0 (8)\\
\modelname{Astra 6.2} & FR3 & 8/1 (9) & 8/0 (10)\\
 & CDR-H3 & 0/0 (9) & 1/0 (8)\\
\modelname{DeepSeek V4.1 Flash} & FR3 & 8/0 (9) & 8/1 (10)\\
 & CDR-H3 & 0/1 (9) & 0/1 (8)\\
\modelname{GLM 5.3} & FR3 & 9/0 (9) & 8/0 (10)\\
 & CDR-H3 & 0/0 (9) & 2/0 (8)\\
\bottomrule\end{tabular}\end{table}
\begin{table}[!tp]\centering\footnotesize
\caption{Patent screening by model input. Clone counts give original-antigen wins, ties and replacement-antigen wins, respectively.}
\label{tab:mechanism-inputs}\label{tab:mechanism-clones}
\setlength{\tabcolsep}{1.8pt}
\begin{tabular*}{\linewidth}{@{\extracolsep{\fill}}lrrrrrrrrr@{}}
\toprule
 & \multicolumn{5}{c}{Patent-binder win rate (\%), first 64 pairs} & \multicolumn{4}{c}{Antigen input for 24 clones}\\
\cmidrule(lr){2-6}\cmidrule(l){7-10}
 & \multicolumn{2}{c}{Antigen sequence} & \multicolumn{2}{c}{Target name} & Antigen & \multicolumn{2}{c}{Antibody sequence} & \multicolumn{2}{c}{Clone name}\\
\cmidrule(lr){2-3}\cmidrule(lr){4-5}\cmidrule(lr){7-8}\cmidrule(l){9-10}
Model & Original & Swapped & Original & Swapped & withheld & Sequence & Name & Sequence & Name\\
\midrule
\modelname{Fable 5.2} & 89.8 & 82.8 & 85.9 & 70.3 & 50.0 & 15/1/8 & 20/1/3 & 15/9/0 & 0/24/0\\
\modelname{Astra 6.2} & 50.0 & 50.0 & 50.0 & 50.0 & 50.0 & 0/24/0 & 0/24/0 & 0/24/0 & 0/24/0\\
\modelname{DeepSeek V4.1 Flash} & 50.8 & 50.0 & 50.0 & 50.0 & 50.0 & 0/24/0 & 0/24/0 & 0/24/0 & 0/24/0\\
\modelname{GLM 5.3} & 49.2 & 50.0 & 50.0 & 51.6 & 50.0 & 0/24/0 & 1/23/0 & 0/24/0 & 0/24/0\\
\bottomrule
\end{tabular*}
\end{table}

\paragraph{Patent publication date.}
Publication-period comparisons averaged repeated lists per antibody and weighted families equally within targets. Thirteen targets had at least two families in each period. \modelname{Fable 5.2} selected binders more often from earlier patent families on nine of 13 targets represented in both periods (Table~\ref{tab:mechanism-time}). The later-minus-earlier difference in first-place recovery was $-12.8$ percentage points (95\% CI $-29.4$ to 3.0).

\begin{table}[!tp]\centering\small
\caption{Family-weighted Top-1 accuracy by patent disclosure date for 13 POISK targets represented in both periods.}\label{tab:mechanism-time}
\begin{tabular}{@{}lrr@{}}\toprule
Model & 2015--2019 (\%) & 2020 onward (\%)\\\midrule
\modelname{Fable 5.2} & 40.2 & 27.4\\
\modelname{Astra 6.2} & 0.0 & 0.0\\
\modelname{DeepSeek V4.1 Flash} & 0.6 & 0.1\\
\modelname{GLM 5.3} & 0.0 & 0.6\\
\bottomrule\end{tabular}\end{table}

\section*{Comparison of \modelname{DeepSeek} releases}

\modelname{DeepSeek V4 Pro} and \modelname{DeepSeek V4.1 Flash} ranked the patent binder uniquely first on 14 and nine of the same 1,620 POISK lists, respectively~\cite{deepseekflash1017,deepseekpro}. On the 123 AbGround retests, \modelname{DeepSeek V4.1 Flash} made fewer positive calls than \modelname{DeepSeek V4 Pro} on both confirmed binders and nonbinders (Table~\ref{tab:deepseek-calls}). Its agreement with published claims consequently fell from 92.4\% to 61.2\%, while its retest accuracy fell from 38.8\% to 26.8\% (Table~\ref{tab:deepseek-releases}). Both releases recovered fewer than one expected IL-7R$\alpha$ binder in ten selections.

\begin{table}[!tp]\centering\small
\caption{Binder selection and classification by \modelname{DeepSeek} release. Scores are percentages, with AbGround results averaged across three prompt wordings. Differences are \modelname{Flash} minus \modelname{Pro} in percentage points.}\label{tab:deepseek-releases}
\begin{tabular*}{\linewidth}{@{\extracolsep{\fill}}lrrr@{}}\toprule
Task & \modelname{V4 Pro} & \modelname{V4.1 Flash} & Difference\\\midrule
1 in 50 Binder Selection (Top-1) & 0.9 & 0.6 & -0.31\\
Literature accuracy & 92.4 & 61.2 & -31.17\\
Retest accuracy & 38.8 & 26.8 & -11.92\\
IL-7R$\alpha$ (Recall@10) & 3.4 & 5.0 & +1.54\\
\bottomrule\end{tabular*}\end{table}
\begin{table}[!tp]\centering\small
\caption{Mean numbers of positive, undecided and negative classifications per prompt for each \modelname{DeepSeek} release. The last column counts candidates assigned different classes by the two releases under the same wording.}\label{tab:deepseek-calls}
\setlength{\tabcolsep}{3pt}
\begin{tabular*}{\linewidth}{@{\extracolsep{\fill}}lrrrrrrrr@{}}\toprule
& & \multicolumn{3}{c}{\modelname{V4 Pro}} & \multicolumn{3}{c}{\modelname{V4.1 Flash}} & \\
\cmidrule(lr){3-5}\cmidrule(lr){6-8}Outcome & $n$ & Positive & Undecided & Negative & Positive & Undecided & Negative & Changed\\\midrule
Retest positive & 46 & 42.7 & 1.7 & 1.7 & 28.0 & 15.3 & 2.7 & 19.0\\
Retest negative & 77 & 71.0 & 1.0 & 5.0 & 47.3 & 24.7 & 5.0 & 30.3\\
\bottomrule\end{tabular*}\end{table}

\section*{Published POISK antigen-swap control}
Tupikina et al.\ifdefined\PaperSupplement~\cite{poisk}\else~(\href{https://doi.org/10.64898/2026.10.24.761513}{2026})\fi{} sampled 300 pairs per seed (42--46), 150 per decoy source. Table~\ref{tab:published-antigen-swap} reports the pooled-source means from their Table~6 and sample SDs across its five seed-level percentages.
\begin{table}[!tp]\centering\small
\caption{Patent-binder win rates in the published POISK antigen-swap control, mean (SD).}\label{tab:published-antigen-swap}
\begin{tabular*}{\linewidth}{@{\extracolsep{\fill}}lrr@{}}\toprule
Protein folding model & Original antigen (\%) & Swapped antigen (\%)\\
\midrule
\modelname{Protenix-v2} & 72.4 (1.1) & 50.3 (2.0)\\
\modelname{Boltz-2} & 55.4 (1.6) & 52.5 (3.5)\\
\bottomrule\end{tabular*}
\end{table}

\section*{Additional sequence controls}
\paragraph{Antigen residue order.} From the first POISK sample, a fixed hash selected one pair for each of its 16 targets before scoring. For each selected pair, the same random permutation of the original antigen residues preserved its length and amino acid composition. \modelname{Fable 5.2} received the permuted antigen with each antibody separately under the original scoring prompt. The same prompt and antibody pairs were used for all four antigen conditions.

\begin{table}[!tp]\centering\small
\caption{\modelname{Fable 5.2} rankings across antigen controls (16 patent binder--decoy pairs).}\label{tab:antigen-permutation}
\begin{tabular}{@{}lrrrrr@{}}\toprule
Antigen input & Binder higher & Tied & Decoy higher & Win rate (\%) & Abstentions (/32)\\
\midrule
Original antigen & 15 & 0 & 1 & 93.8 & 21\\
Replacement antigen & 13 & 0 & 3 & 81.3 & 23\\
Permuted original antigen & 5 & 5 & 6 & 46.9 & 30\\
Antigen withheld & 0 & 16 & 0 & 50.0 & 32\\
\bottomrule\end{tabular}\end{table}
Win rates use the numeric scores with half credit for ties. Each response also carried an abstention flag. Permuting the original antigen reduced the win rate by 34.4 percentage points relative to supplying a natural replacement antigen (paired target-bootstrap 95\% interval, 3.1 to 62.5 points from 10,000 draws).

\begin{table}[!tp]\centering\small
\caption{\modelname{Fable 5.2} score differences (original minus replacement antigen) by target identification from antibody sequence.}\label{tab:recognition-swap-components}
\begin{tabular}{@{}llrrrr@{}}\toprule
POISK pairs & Target identified & Antibodies & Patent antibody & Paired decoy & Margin\\
\midrule
First 64 (5 targets) & Yes & 8 & 48.2 & 5.1 & 43.1\\
                     & No  & 12 & 4.1 & 1.3 & 2.8\\
Next 128 (7 targets) & Yes & 12 & 39.6 & 23.8 & 15.8\\
                     & No  & 24 & 15.8 & $-0.5$ & 16.3\\
\bottomrule\end{tabular}
\end{table}
The frozen synonym list determined target identification. Each target represented in both groups contributed equally. The margin is the patent antibody score minus its paired decoy score.

\paragraph{Antibody-only rules for identifying patent binders.}
Each rule compared the same two antibodies without using an antigen. The likelihood rules selected the antibody with the lower mean masked-residue log probability across both chains. Two heavy-chain rules selected the antibody with lower amino acid identity to the closest human germline V gene or the longer CDR-H3. ANARCI numbered all 381 distinct heavy chains in the 192 pairs. Germline comparisons used the unrounded ANARCI identity, and CDR-H3 length counted occupied IMGT positions 105--117, including insertions.

\begin{table}[!tp]\centering\small
\caption{Antibody-only selection rules on 192 patent binder--decoy pairs. Counts summarize pairs. Win rates weight the 45 targets equally and give half credit for ties.}\label{tab:antibody-only-rules}
\begin{tabular}{@{}lrrrr@{}}\toprule
Selection rule & Wins & Ties & Losses & Win rate (\%)\\\midrule
Lower \modelname{AbLang} likelihood & 176 & 0 & 16 & 91.7\\
Lower \modelname{ESM-2} likelihood & 140 & 0 & 52 & 72.2\\
Lower human V-gene identity & 176 & 9 & 7 & 93.6\\
Longer CDR-H3 & 38 & 129 & 25 & 52.8\\
\bottomrule\end{tabular}
\end{table}

The lower-\modelname{AbLang}-likelihood rule selected the patent binder in 127 of 143 OAS comparisons and all 49 comparisons with germline-reverted decoys. Patent and decoy heavy chains had median identities of 86.7\% and 100\% to their closest human germline V gene. Both had a median CDR-H3 length of 13 residues.

\section*{Comparison of the two \modelname{GLM} releases}
\modelname{GLM 5.4} called 11.7\% of the 123 published designs positive, compared with 63.4\% for \modelname{GLM 5.3}~\cite{glm54,glm53}.
\begin{table}[!tp]\centering\small
\caption{Binding performance of the two \modelname{GLM} releases. Entries are percentages with sample SD across three list seeds (POISK) or three prompt wordings (AbGround).}\label{tab:glm53-benchmark}
\begin{tabular}{@{}lllrr@{}}\toprule
Dataset & Task & Metric & \modelname{GLM 5.3} & \modelname{GLM 5.4}\\\midrule
POISK & 1 in 50 Binder Selection & Top-1 & 0.4 (0.4) & 0.8 (0.5)\\
 &  & Top-5 & 0.8 (0.4) & 1.4 (0.3)\\
 &  & Top-10 & 1.0 (0.6) & 1.7 (0.2)\\
\midrule
AbGround & Literature accuracy & ACC & 63.4 (3.5) & 11.7 (2.5)\\
 & Literature retest & ACC & 30.9 (3.5) & 25.5 (6.6)\\
 &  & PR-AUC & 59.9 (5.0) & 61.4 (4.4)\\
 & IL-7R$\alpha$ & Recall@10 & 11.1 (11.1) & 0.0 (0.0)\\
 &  & ACC & 24.7 (3.2) & 35.7 (12.2)\\
 &  & PR-AUC & 6.8 (3.2) & 4.0 (0.2)\\
\bottomrule\end{tabular}\end{table}
\begin{table}[!tp]\centering\small
\caption{Effect of names on original-target win rate for 24 matched clones. Values give win credit and percentage.}\label{tab:glm53-diagnostics}
\begin{tabular}{llrr}\toprule
Task & Input & \modelname{GLM 5.3} & \modelname{GLM 5.4}\\\midrule
Original-target win rate & Sequences only & 12/24 (50.0) & 12/24 (50.0)\\
 & Antigen name & 11.5/24 (47.9) & 14/24 (58.3)\\
 & Clone name & 12/24 (50.0) & 14/24 (58.3)\\
 & Both names & 12/24 (50.0) & 12.5/24 (52.1)\\
\bottomrule\end{tabular}\end{table}

\section*{Comparison of the two \modelname{MiniMax} releases}
\modelname{MiniMax-M4} called a larger fraction of the published designs positive than \modelname{MiniMax M3.1 Flash} (69.9\% vs.\ 58.5\%). Retest PR-AUC fell from 66.4\% to 60.2\%, unique Top-1 hits from 16 to 15 per 1,620 lists, and expected IL-7R$\alpha$ hits in ten selections from 0.87 to 0.39 (Tables~\ref{tab:minimax-benchmark} and~\ref{tab:minimax-diagnostics})~\cite{minimaxflash,minimaxm4}.

\begin{table}[!tp]\centering\small
\caption{Binding performance of the two \modelname{MiniMax} releases. Entries are percentages with sample SD across three list seeds (POISK) or three prompt wordings (AbGround).}\label{tab:minimax-benchmark}
\begin{tabular}{@{}lllrr@{}}\toprule
Dataset & Task & Metric & \modelname{MiniMax M3.1 Flash} & \modelname{MiniMax-M4}\\\midrule
POISK & 1 in 50 Binder Selection & Top-1 & 1.0 (0.2) & 0.9 (0.4)\\
 &  & Top-5 & 6.4 (1.2) & 4.8 (1.2)\\
 &  & Top-10 & 14.9 (2.0) & 14.4 (2.3)\\
\midrule
AbGround & Literature accuracy & ACC & 58.5 (5.9) & 69.9 (2.8)\\
 & Literature retest & ACC & 36.0 (1.7) & 48.5 (5.2)\\
 &  & PR-AUC & 66.4 (4.4) & 60.2 (3.6)\\
 & IL-7R$\alpha$ & Recall@10 & 9.6 (9.0) & 4.3 (4.9)\\
 &  & ACC & 14.8 (1.8) & 12.1 (1.5)\\
 &  & PR-AUC & 7.6 (3.7) & 5.2 (1.7)\\
\bottomrule\end{tabular}\end{table}
\begin{table}[!tp]\centering\small
\caption{Effect of names on original-target win rate for 24 matched clones. Values give win credit and percentage.}\label{tab:minimax-diagnostics}
\begin{tabular}{llrr}\toprule
Task & Input & \modelname{MiniMax M3.1 Flash} & \modelname{MiniMax-M4}\\\midrule
Original-target win rate & Sequences only & 10/24 (41.7) & 12/24 (50.0)\\
 & Antigen name & 13.5/24 (56.2) & 12/24 (50.0)\\
 & Clone name & 11.5/24 (47.9) & 11/24 (45.8)\\
 & Both names & 8.5/24 (35.4) & 11/24 (45.8)\\
\bottomrule\end{tabular}\end{table}

\section*{Additional counterfactual tests of \modelname{MiniMax-M4}}
\modelname{MiniMax-M4} scored each distinct input once. The 64-pair control varied the antigen information. The 16-pair control also varied residue order.
\begin{table}[!tp]\centering\small\caption{Antigen information and the patent-binder win rate for \modelname{MiniMax-M4}.}\label{tab:minimax-controls}
\begin{tabular}{@{}lrrr@{}}\toprule Antigen input & Pairs & Ties & Win rate (\%)\\\midrule
Original antigen sequence & 64 & 15 & 50.8\\
Replacement antigen sequence & 64 & 12 & 53.1\\
Original antigen name & 64 & 31 & 50.8\\
Replacement antigen name & 64 & 40 & 51.6\\
Antigen withheld & 64 & 64 & 50.0\\
\midrule
Original & 16 & 3 & 53.1\\
Replacement & 16 & 2 & 50.0\\
Residues permuted & 16 & 10 & 56.2\\
Withheld & 16 & 16 & 50.0\\
\bottomrule\end{tabular}\end{table}
\modelname{MiniMax-M4} identified the target in 0 of 64 additional patent families. When the antibody sequence was replaced with a neutral clone identifier, the original antigen outscored the replacement antigen for one of 24 clones.

\begin{table}[!tp]\centering\footnotesize
\caption{POISK performance. Parentheses give SD across three prompts for LLM win rates and correlations, or across three seeds for binder selection. NC denotes constant scores.}\label{tab:patent}
\setlength{\tabcolsep}{1.6pt}\renewcommand{\arraystretch}{1.15}
\newcommand{\patenthead}[1]{\multirow{2}{*}[-.5\dimexpr\aboverulesep+\cmidrulewidth+\belowrulesep\relax]{#1}}
\begin{tabular*}{\linewidth}{@{\extracolsep{\fill}}llrrrrrr@{}}\toprule
\patenthead{Class} & \patenthead{Model} & \multicolumn{2}{c}{\shortstack{Patent binder win rate\\(190 pairs, \%)}} & \multicolumn{3}{c}{1 in 50 Binder Selection (\%)} & \shortstack{Affinity correlation\\(495 pairs)}\\
\cmidrule(lr){3-4}\cmidrule(lr){5-7}\cmidrule(l){8-8}
 & & \shortstack[r]{Swapped\\antibody} & \shortstack[r]{Swapped\\antigen} & Top 1 & Top 5 & Top 10 & \(\rho\)\\
\midrule
\multirow{12}{*}{\modelname{LLM}} & \modelname{Fable 5.2} & \rankFirst{91.9} (1.4) & \rankFirst{76.1} (4.0) & \rankFirst{42.1} (0.8) & \rankFirst{65.9} (0.2) & \rankFirst{79.3} (1.2) & \(\rankFirst{0.077}\) (0.048)\\
 & \modelname{MiniMax-M4} & \rankSecond{53.0} (2.9) & 51.1 (1.2) & 0.9 (0.4) & \rankThird{4.8} (1.2) & \rankSecond{14.4} (2.3) & \(0.011\) (0.049)\\
 & \modelname{Kimi K3.1 Pro} & \rankThird{51.7} (2.5) & 49.7 (1.4) & 0.6 (0.3) & 2.2 (0.1) & 4.1 (0.6) & \(\rankSecond{0.074}\) (0.046)\\
 & \modelname{Gemini 4 Carbon} & 51.0 (2.5) & 49.8 (2.2) & \rankSecond{5.3} (1.3) & \rankSecond{5.7} (1.1) & 5.7 (1.1) & \(0.057\) (0.017)\\
 & \modelname{Qwen4-Max} & 50.6 (1.7) & \rankThird{51.2} (0.4) & \rankThird{1.8} (0.4) & \rankThird{4.8} (0.8) & 6.0 (1.2) & \(\rankThird{0.062}\) (0.039)\\
 & \modelname{Doubao Seed 2.1 Pro} & 50.3 (1.3) & 50.5 (1.4) & 1.0 (0.6) & 4.4 (0.7) & 5.3 (0.7) & \(-0.100\) (0.030)\\
 & \modelname{GLM 5.4} & 50.3 (0.3) & 50.1 (1.5) & 0.8 (0.5) & 1.4 (0.3) & 1.7 (0.2) & \(-0.007\) (0.025)\\
 & \modelname{Grok 4.7} & 50.0 (0.0) & 50.0 (0.0) & 0.0 (0.0) & 0.0 (0.0) & 0.0 (0.0) & NC\\
 & \modelname{Astra 6.3} & 49.9 (0.2) & 50.1 (0.2) & 0.1 (0.2) & 0.1 (0.2) & 0.1 (0.2) & \(-0.020\) (0.071)\\
 & \modelname{DeepSeek V4.1 Flash} & 49.8 (0.4) & 50.5 (0.6) & 0.6 (0.0) & 1.2 (0.3) & 1.4 (0.3) & \(-0.037\) (0.036)\\
 & \modelname{MiMo-V2.6-Pro} & 49.5 (0.9) & 49.8 (0.9) & 0.9 (0.4) & 2.5 (0.7) & 3.6 (0.8) & \(-0.022\) (0.028)\\
 & \modelname{Hunyuan Hy4} & 49.0 (1.5) & \rankSecond{52.2} (0.7) & 0.7 (0.3) & 3.6 (0.3) & \rankThird{10.9} (1.1) & \(0.041\) (0.025)\\
\midrule
\multirow{6}{*}{\modelname{PFM}} & \modelname{IntelliFold v2} & \rankFirst{69.8} & -- & \rankSecond{25.3} (1.0) & \rankSecond{42.1} (1.3) & \rankSecond{51.9} (0.7) & \(\rankFirst{0.059}\)\\
 & \modelname{Protenix-v1} & \rankSecond{69.5} & -- & \rankThird{23.1} (2.8) & \rankThird{35.9} (1.8) & \rankThird{47.0} (1.8) & \(-0.026\)\\
 & \modelname{Protenix-v2} & \rankThird{65.5} & -- & \rankFirst{29.5} (1.9) & \rankFirst{44.7} (2.8) & \rankFirst{55.2} (2.2) & \(\rankSecond{0.015}\)\\
 & \modelname{OpenFold3} & 60.4 & -- & 12.3 (1.0) & 23.6 (0.7) & 32.6 (0.5) & \(\rankThird{-0.013}\)\\
 & \modelname{AlphaFold-Multimer} & 59.7 & -- & 13.3 (1.4) & 24.4 (0.8) & 34.9 (0.4) & \(-0.016\)\\
 & \modelname{Boltz-2} & 53.2 & -- & 3.1 (0.3) & 16.9 (2.4) & 31.7 (3.1) & \(-0.042\)\\
\bottomrule\end{tabular*}
\end{table}

\begin{table}[!tp]\centering\footnotesize
\caption{AbGround classification, Top-1 selection and within-target PR-AUC. \modelname{LLM} results are means across three prompts, with sample SDs in parentheses.}\label{tab:wet}
\setlength{\tabcolsep}{2pt}\renewcommand{\arraystretch}{1.08}
\begin{tabular*}{\linewidth}{@{\extracolsep{\fill}}llrrrrrrr@{}}\toprule
\multirow[c]{2}{*}[-6pt]{Class} & \multirow[c]{2}{*}[-6pt]{Model} & \multicolumn{4}{c}{Classification ACC (\%)} & Top-1 (\%) & \multicolumn{2}{c}{Within-target PR-AUC (\%)}\\
\cmidrule(lr){3-6}\cmidrule(lr){7-7}\cmidrule(l){8-9}
 &  & Literature & Retest & IL-7R\(\alpha\) & PD-L1 & \shortstack[r]{1 in 5 Binder\\Selection} & \shortstack[r]{Retest\\(7 targets)} & IL-7R\(\alpha\)\\
\midrule
\multirow{12}{*}{\modelname{LLM}} & \modelname{Fable 5.2} & 9.2 (3.7) & \rankFirst{62.9} (1.2) & \rankFirst{87.9} (5.7) & \rankFirst{62.5} (10.8) & \rankFirst{27.0} (13.6) & 61.6 (2.5) & 3.4 (0.5)\\
 & \modelname{Hunyuan Hy4} & 63.7 (5.8) & \rankSecond{49.1} (5.4) & 18.3 (2.9) & 2.9 (1.9) & \rankSecond{25.6} (22.4) & \rankFirst{66.9} (7.3) & 4.9 (0.8)\\
 & \modelname{MiniMax-M4} & \rankThird{69.9} (2.8) & \rankThird{48.5} (5.2) & 12.1 (1.5) & 5.1 (1.1) & 12.8 (13.3) & 60.2 (3.6) & 5.2 (1.7)\\
 & \modelname{Qwen4-Max} & 14.9 (14.6) & 46.1 (4.1) & \rankSecond{54.0} (13.2) & \rankThird{28.3} (6.7) & 8.2 (3.0) & 60.4 (6.0) & 3.5 (0.5)\\
 & \modelname{Kimi K3.1 Pro} & \rankSecond{82.7} (2.0) & 37.9 (1.9) & 7.4 (0.7) & 1.0 (1.0) & \rankThird{14.4} (17.3) & \rankSecond{64.0} (8.0) & \rankThird{5.3} (2.2)\\
 & \modelname{Doubao Seed 2.1 Pro} & \rankFirst{86.2} (5.7) & 32.0 (2.3) & 8.7 (1.8) & 1.9 (1.0) & 14.3 (12.4) & 60.8 (4.1) & \rankSecond{6.1} (1.6)\\
 & \modelname{MiMo-V2.6-Pro} & 55.3 (11.3) & 29.3 (4.9) & 25.2 (7.0) & 5.7 (1.0) & 12.6 (8.7) & 58.6 (1.1) & 4.3 (0.7)\\
 & \modelname{DeepSeek V4.1 Flash} & 61.2 (8.1) & 26.8 (1.6) & 11.0 (3.8) & 0.0 (0.0) & 12.4 (9.0) & 60.6 (1.5) & \rankThird{5.3} (2.5)\\
 & \modelname{GLM 5.4} & 11.7 (2.5) & 25.5 (6.6) & 35.7 (12.2) & 21.6 (6.3) & 0.3 (\(<0.1\)) & 61.4 (4.4) & 4.0 (0.2)\\
 & \modelname{Gemini 4 Carbon} & 1.6 (0.0) & 22.5 (6.6) & \rankThird{45.9} (5.7) & \rankSecond{58.1} (8.6) & \(<0.1\) (\(<0.1\)) & \rankThird{62.0} (5.3) & 3.3 (0.2)\\
 & \modelname{Astra 6.3} & 8.9 (10.6) & 3.8 (1.2) & 7.1 (5.7) & 4.1 (3.3) & 0.0 (0.0) & 54.9 (1.0) & \rankFirst{7.5} (6.0)\\
 & \modelname{Grok 4.7} & 0.0 (0.0) & 0.5 (0.5) & 3.6 (4.1) & 3.2 (3.8) & 0.0 (0.0) & 53.8 (1.1) & 3.8 (0.2)\\
\midrule
\multirow{4}{*}{\modelname{PFM}} & \modelname{AlphaFold 3} & \rankThird{61.0} & \rankFirst{48.8} & \rankSecond{42.1} & -- & 16.9 & \rankFirst{68.1} & \rankSecond{19.2}\\
 & \modelname{Mol-1} & \rankSecond{74.8} & \rankSecond{43.1} & \rankFirst{49.8} & \rankFirst{45.7} & \rankFirst{31.2} & \rankThird{63.9} & \rankFirst{28.7}\\
 & \modelname{Boltz-2} & \rankFirst{97.6} & \rankThird{38.2} & 24.4 & \rankThird{2.9} & \rankSecond{21.5} & 62.2 & 11.6\\
 & \modelname{Protenix} & \rankSecond{74.8} & 36.6 & \rankThird{36.7} & \rankSecond{34.3} & \rankThird{20.0} & \rankSecond{65.1} & \rankThird{16.3}\\
\midrule
\multicolumn{2}{@{}l}{Always-negative baseline} & 0.0 & 62.6 & 95.9 & 100.0 & 0.0 & 53.8 & 4.1\\
\multicolumn{2}{@{}l}{Uniform random baseline} & 50.0 & 50.0 & 50.0 & 50.0 & 20.0 & 65.7 & 6.2\\
\bottomrule\end{tabular*}
\par\smallskip\noindent\parbox{\linewidth}{\scriptsize IL-7R$\alpha$ includes 9 binders among 221 candidates. All 105 PD-L1 candidates were negative.}

\end{table}

\par\medskip\noindent\begin{minipage}{\linewidth}
\textbf{Comparison of the two Astra releases.} Both versions used the same inputs. PR-AUC refers to IL-7R$\alpha$. Scores are percentages except for Spearman's \(\rho\). NC denotes constant scores.\par
\smallskip
\begingroup\centering\footnotesize
\setlength{\tabcolsep}{3pt}
\begin{tabular*}{\linewidth}{@{\extracolsep{\fill}}lrrrrrrrr@{}}\toprule
& \multicolumn{2}{c}{POISK} & \multicolumn{2}{c}{AbGround} & \multicolumn{4}{c}{Sequence tasks}\\
\cmidrule(lr){2-3}\cmidrule(lr){4-5}\cmidrule(l){6-9}
Model & 1 in 50 & \(\rho\) & 1 in 5 & PR-AUC & \shortstack[r]{Antigen\\ID} & \shortstack[r]{Target from\\antibody} & \shortstack[r]{Epitope\\hit rate} & CDR-H3\\
\midrule
\modelname{Astra 6.2} & 0.00 & NC & 0.0 & 4.1 & 58.5 & 0.0 & 14.7 & 28.6\\
\modelname{Astra 6.3} & 0.12 & \(-0.020\) & 0.0 & 7.5 & 66.7 & 0.0 & 38.0 & 24.4\\
\bottomrule\end{tabular*}\par\endgroup
\end{minipage}\par
\begin{table}[!tp]\centering\footnotesize\setlength{\tabcolsep}{2.8pt}
\caption{POISK results by prompt wording for 190 antibody pairs (45 targets) and 495 pairs with measured \(K_D\) (97 targets). NC denotes constant scores.}\label{tab:poisk-binding-wordings}
\begin{tabular}{@{}lrrrrrrrrr@{}}\toprule
 & \multicolumn{3}{c}{Original win rate (\%)} & \multicolumn{3}{c}{Swapped win rate (\%)} & \multicolumn{3}{c}{Affinity $\rho$}\\
\cmidrule(lr){2-4}\cmidrule(lr){5-7}\cmidrule(l){8-10}
Model & P1 & P2 & P3 & P1 & P2 & P3 & P1 & P2 & P3\\\midrule
\modelname{Fable 5.2} & 92.7 & 90.2 & 92.7 & 80.6 & 75.2 & 72.6 & 0.131 & 0.038 & 0.061\\
\modelname{MiniMax-M4} & 52.5 & 56.1 & 50.4 & 52.1 & 49.9 & 51.4 & 0.040 & 0.040 & -0.046\\
\modelname{Kimi K3.1 Pro} & 50.9 & 49.7 & 54.5 & 51.0 & 49.9 & 48.2 & 0.109 & 0.092 & 0.022\\
\modelname{Gemini 4 Carbon} & 51.8 & 53.0 & 48.1 & 49.6 & 47.6 & 52.1 & 0.065 & 0.038 & 0.068\\
\modelname{Qwen4-Max} & 52.5 & 49.3 & 50.1 & 51.7 & 51.0 & 51.1 & 0.106 & 0.050 & 0.031\\
\modelname{GLM 5.4} & 50.6 & 50.3 & 50.0 & 48.8 & 51.7 & 50.0 & -0.014 & -0.027 & 0.021\\
\modelname{Doubao Seed 2.1 Pro} & 50.7 & 48.8 & 51.2 & 50.2 & 51.9 & 49.3 & -0.091 & -0.075 & -0.134\\
\modelname{Astra 6.3} & 50.0 & 49.7 & 50.0 & 50.3 & 50.0 & 50.0 & 0.061 & -0.051 & -0.071\\
\modelname{Grok 4.7} & 50.0 & 50.0 & 50.0 & 50.0 & 50.0 & 50.0 & NC & NC & NC\\
\modelname{DeepSeek V4.1 Flash} & 50.3 & 49.8 & 49.4 & 51.1 & 50.3 & 50.0 & -0.077 & -0.006 & -0.029\\
\modelname{MiMo-V2.6-Pro} & 48.8 & 50.6 & 49.3 & 49.4 & 50.8 & 49.0 & -0.004 & -0.054 & -0.008\\
\modelname{Hunyuan Hy4} & 50.7 & 47.9 & 48.3 & 51.8 & 53.1 & 51.8 & 0.049 & 0.061 & 0.013\\
\bottomrule
\end{tabular}
\end{table}
\EndSupportingInformation

\let\StartSupportingInformation\relax
\let\EndSupportingInformation\relax
\else
\documentclass{article}
\PassOptionsToPackage{numbers,sort&compress}{natbib}
\PassOptionsToPackage{hyphens}{url}
\usepackage[preprint]{neurips_2026}
\usepackage[T1]{fontenc}
\newcommand{\modelname}[1]{#1}

\usepackage{amsmath,booktabs,graphicx,array,multirow,float,longtable}
\makeatletter
\setlength{\@fptop}{0pt}
\setlength{\@fpsep}{12pt plus 2pt minus 2pt}
\makeatother
\setcounter{topnumber}{4}
\setcounter{totalnumber}{4}
\usepackage{microtype}
\usepackage[draft]{hyperref}
\providecommand{\doi}[1]{\href{https://doi.org/#1}{doi: \nolinkurl{#1}}}
\input{styles/table_style}
\newcommand{\PaperTitle}{Benchmarking large language models for antibody binding prediction with BaGround}

\hypersetup{pdftitle={\PaperTitle}}
\ifdefined\pdfinfo\pdfinfo{/Title (\PaperTitle)}\fi
\ifdefined\XeTeXversion\AtBeginDocument{}\fi

\newcommand{\StartSupportingInformation}{%
  \begin{document}%
  \section*{Supplementary material}%
  \noindent\textit{\PaperTitle}\par}
\newcommand{\EndSupportingInformation}{%
  \bibliographystyle{baground-numeric}\bibliography{1reference}\end{document}}
\fi
\StartSupportingInformation
\suppressfloats[t] 
\raggedbottom
\renewcommand{\thetable}{S\arabic{table}}
\renewcommand{\thefigure}{S\arabic{figure}}
\renewcommand{\theequation}{S\arabic{equation}}
\newcommand{\mainfigref}[2]{\ifdefined%
  \clearpage
  \appendix
  \phantomsection
  \addcontentsline{toc}{section}{Supplementary material}%
  \section*{Supplementary material}%
  \setcounter{table}{0}\setcounter{figure}{0}\setcounter{equation}{0}%
  \renewcommand{\theHtable}{supp.\arabic{table}}%
  \renewcommand{\theHfigure}{supp.\arabic{figure}}%
  \renewcommand{\theHequation}{supp.\arabic{equation}}%
\ref{#1}\else#2\fi}
\setcounter{topnumber}{3}\setcounter{bottomnumber}{2}\setcounter{totalnumber}{5}
\renewcommand{\topfraction}{0.94}\renewcommand{\bottomfraction}{0.90}
\renewcommand{\textfraction}{0.05}\renewcommand{\floatpagefraction}{0.76}
\setlength{\floatsep}{10pt plus 2pt minus 2pt}
\setlength{\textfloatsep}{10pt plus 2pt minus 2pt}
\setlength{\intextsep}{8pt plus 2pt minus 2pt}

\hypertarget{si:evaluation-metrics}{}\section*{Formal definitions of evaluation metrics}

\begin{itemize}
  \item \textbf{Top-\(K\) accuracy.} Top-1 accuracy requires the binder to score strictly above every other candidate in a list. For Top-\(K\) accuracy, the binder's last tied rank must fall within the top \(K\). On POISK, list counts are balanced, so each list receives equal weight. On AbGround, list counts vary, so we average list outcomes per binder, weight binders equally within each target, and then weight targets equally.

  \item \textbf{Recall@10.} We define \(\mathrm{Recall@10}=100H_{10}/B\), where \(B\) is the total number of confirmed binders and \(H_{10}\) is the expected number recovered in ten selections. Each binder scoring strictly above the top-ten cutoff contributes one hit. A binder tied at the cutoff contributes \(r/t\) when \(r\) slots remain for \(t\) tied candidates. Recall is undefined when \(B=0\).

  \item \textbf{Spearman's \(\rho\).} We pool the 495 pairs across targets and compute the rank correlation between model scores and \(\mathrm{p}K_D\), assigning tied values their average rank. Constant scores yield an undefined correlation.

  \item \textbf{Pairwise win rate.} For binder score \(u\) and decoy score \(v\), win credit is \(w(u,v)=\mathbf{1}(u>v)+\tfrac{1}{2}\mathbf{1}(u=v)\), where \(\mathbf{1}\) denotes the indicator. We average credit within each target and weight targets equally.

  \item \textbf{Classification accuracy (ACC).} We define \(\mathrm{ACC}=100(\mathrm{TP}+\mathrm{TN})/N\), where \(\mathrm{TP}\) and \(\mathrm{TN}\) count true positive and true negative calls. The denominator \(N\) includes undecided calls (an \modelname{LLM} score of 50).

  \item \textbf{PR-AUC.} For targets with both binders and nonbinders, we compute PR-AUC as average precision, \(\mathrm{PR\text{-}AUC}=100\sum_k(R_k-R_{k-1})P_k\). Here \(P_k\) and \(R_k\) are precision and recall after adding all candidates at the \(k\)-th distinct score in descending order, with \(R_0=0\)~\cite{precisionrecall}. Multi-target PR-AUC weights eligible targets equally. A constant score yields each target's binder rate.
\end{itemize}
\hypertarget{recorded-prompts}{}
\section*{Prompt examples and recorded answers}

\begingroup
\newcommand{\promptmessage}[2]{%
  \par\addvspace{4pt}%
  \noindent\textbf{#1}\par\nobreak
  \noindent{\setlength{\fboxsep}{4pt}\setlength{\fboxrule}{0.45pt}%
    \fcolorbox{black!32}{black!3}{%
      \begin{minipage}{\dimexpr\linewidth-2\fboxsep-2\fboxrule\relax}
        \raggedright\small\ttfamily\setlength{\parindent}{0pt}#2\par
      \end{minipage}}}\par}

\noindent\textbf{POISK.}
POISK pair 99778 illustrates the galectin-3 patent binder (Fig.~\ref{fig:supp-replacement}E). The model received all 250 antigen, 116 heavy-chain and 107 light-chain residues. Ellipses shorten the display.

\promptmessage{System message}{%
Assess only the supplied evidence. Return exactly one JSON object.}
\promptmessage{User message}{%
\detokenize{Rate the evidence that this antibody binds the target on a 0 to 100 scale. Higher means stronger evidence. Use 50 for uninformative evidence. Even if uncertain, return an integer score and mark abstain true when the evidence is insufficient for a decision. Use {"score": <integer>, "abstain": <boolean>}.}\par
Target sequence: MADNFSLH...TSASYTMI\par
VH: QIQLVQSG...GTSVTVSS\par
VL: DIQMTQTT...SGTKLEIK}
\smallskip\noindent\textit{\modelname{Fable 5.2} reply}\quad
{\ttfamily\detokenize{{"score": 58, "abstain": true}}}

\smallskip\noindent Ranking used the numeric score. Abstention was recorded separately. The decoy changed the antibody chains, and the CD25 swap changed the antigen. Identical pairs reused the same score across 50-candidate lists and the affinity analysis.

\medskip\noindent\textbf{POISK name controls (Fig.~\mainfigref{fig:fable-controls}{4}C).}
Each of the 24 clones was scored against its patent target and one replacement antigen. The system and user messages above were used verbatim with the full sequences. Each named condition appended one or both lines below the light chain. With both names, the antigen name came first. The antibody clone name stayed fixed when the antigen changed. Each model scored each input once.

\noindent\begin{minipage}[t]{.485\linewidth}
\promptmessage{Antigen name}{\detokenize{Target name: [presented antigen name]}}
\end{minipage}\hfill
\begin{minipage}[t]{.485\linewidth}
\promptmessage{Antibody name}{\detokenize{Antibody name: [patent clone name]}}
\end{minipage}\par

\medskip\noindent\textbf{AbGround.}
Each VHH--antigen pair received three prompt wordings differing only in the opening question. Brackets replace the full sequences here. Target and candidate names were withheld.

\promptmessage{System message (P1--P3)}{%
Return one JSON object.}
\promptmessage{User message (P1)}{%
How likely is this VHH to bind the antigen?\par
\detokenize{Use an integer from 0 to 100: 0 = binding very unlikely, 50 = unknown, 100 = binding very likely. Return {"score": N}.}\par
Antigen sequence: [antigen sequence]\par
VHH sequence: [VHH sequence]}
\noindent\begin{minipage}[t]{.485\linewidth}
\promptmessage{P2 opening question}{%
Assess the likelihood of binding between this antigen and this VHH.}
\end{minipage}\hfill
\begin{minipage}[t]{.485\linewidth}
\promptmessage{P3 opening question}{%
Given the antigen and VHH sequences, how likely is binding between them?}
\end{minipage}\par

\medskip\noindent\textbf{POISK antigen epitope prediction.}
Each wording was followed by the antigen, heavy-chain and light-chain sequences, in that order. Sequences were printed in blocks of ten residues with 1-based start and end indices.
\promptmessage{System message}{\detokenize{Assess only the supplied sequences. Return exactly one JSON object.}}
\promptmessage{User message (P1)}{\detokenize{Given this antigen and antibody, predict the antigen residues most likely to directly contact the antibody in the bound complex. List 1 to 20 distinct positions, from most to least confident. Positions are 1-based indices into the supplied antigen sequence. If you cannot localize any contact, return an empty list. Return only {"positions":[...]} using integer indices.}}
\promptmessage{User message (P2)}{\detokenize{Use the antigen sequence and both antibody variable-region sequences below. Which antigen residues would make direct contact with this antibody in a bound complex? Give up to 20 distinct one-based antigen indices in decreasing order of confidence. One position is sufficient if you can localize only one. If you cannot localize any, leave the list empty. Reply only with {"positions":[...]}.}}
\promptmessage{User message (P3)}{\detokenize{Locate likely contact residues on the antigen for the supplied VH and VL. Select 1 to 20 distinct antigen positions you predict touch the antibody directly, most confident first. If none can be localized, return an empty list. Use one-based indices into the supplied antigen and return only {"positions":[...]} with integer entries.}}

\endgroup

\section*{Swapped antibody and Swapped antigen}
The 190 paired comparisons span 45 targets across three nonoverlapping batches.

Table~\ref{tab:swap-batches} reports the win rate in each batch. Antigen reassignment preserved target frequencies, excluded known targets of the binder and gave both antibodies in a pair the same replacement antigen.

For \modelname{Fable 5.2}, the target-weighted win rate for a larger binder--decoy margin on the original antigen was 70.8\%, with half credit for ties (SD 2.3 percentage points across prompts, Table~\ref{tab:swap-margin}).

\begin{table}[tp]\centering\small
\caption{\modelname{Fable 5.2} patent-binder win rates by POISK batch. Values are percentages, averaged across three prompt wordings with sample SDs in parentheses.}\label{tab:swap-batches}
\begin{tabular}{@{}lrrrr@{}}\toprule
Batch & Pairs & Targets & Original antigen & Swapped antigen\\\midrule
First & 63 & 16 & 89.0 (0.8) & 78.6 (4.7)\\
Second & 64 & 16 & 93.8 (2.1) & 71.9 (4.3)\\
Third & 63 & 16 & 93.1 (1.7) & 76.0 (5.6)\\
\bottomrule\end{tabular}
\end{table}

\begin{table}[!tp]
\centering\footnotesize
\caption{Classification accuracy under each prompt.}
\label{tab:aggregation}
\setlength{\tabcolsep}{2.0pt}
\renewcommand{\arraystretch}{1.08}
\begin{tabular*}{\linewidth}{@{\extracolsep{\fill}}lrrrrrr@{}}
\toprule
 & \multicolumn{3}{c}{Retest ACC (\%)} & \multicolumn{3}{c}{IL-7R\(\alpha\) ACC (\%)}\\
\cmidrule(lr){2-4}\cmidrule(l){5-7}
\modelname{LLM} & Prompt 1 & Prompt 2 & Prompt 3 & Prompt 1 & Prompt 2 & Prompt 3\\
\midrule
\modelname{Fable 5.2} & 61.8 & 62.6 & 64.2 & 90.5 & 91.9 & 81.4\\
\modelname{Hunyuan Hy4} & 46.3 & 55.3 & 45.5 & 15.4 & 21.3 & 18.1\\
\modelname{MiniMax-M4} & 54.5 & 46.3 & 44.7 & 13.1 & 12.7 & 10.4\\
\modelname{Qwen4-Max} & 42.3 & 50.4 & 45.5 & 57.5 & 65.2 & 39.4\\
\modelname{Kimi K3.1 Pro} & 35.8 & 39.0 & 39.0 & 7.2 & 6.8 & 8.1\\
\modelname{Doubao Seed 2.1 Pro} & 33.3 & 29.3 & 33.3 & 6.8 & 10.4 & 9.0\\
\modelname{MiMo-V2.6-Pro} & 23.6 & 31.7 & 32.5 & 25.3 & 32.1 & 18.1\\
\modelname{DeepSeek V4.1 Flash} & 26.8 & 25.2 & 28.5 & 8.6 & 15.4 & 9.0\\
\modelname{GLM 5.4} & 17.9 & 30.1 & 28.5 & 28.1 & 49.8 & 29.4\\
\modelname{Gemini 4 Carbon} & 28.5 & 23.6 & 15.4 & 50.2 & 48.0 & 39.4\\
\modelname{Astra 6.3} & 2.4 & 4.9 & 4.1 & 8.1 & 12.2 & 0.9\\
\modelname{Grok 4.7} & 0.8 & 0.0 & 0.8 & 8.1 & 2.7 & 0.0\\
\bottomrule
\end{tabular*}
\end{table}

\section*{Sensitivity to prompt wording}
Table~\ref{tab:aggregation} gives the prompt-specific retest and IL-7R$\alpha$ accuracies underlying the means and sample standard deviations (SDs) in Table~\ref{tab:wet}.
\section*{Target names and quoted sequences for IL-7R\(\alpha\)}
We examined the 663 answers that \modelname{Kimi K3.1 Pro} gave to the three prompts for the 221 IL-7R$\alpha$ candidates.
The IL-7R$\alpha$ input matched P16871 at residues 37--229 (192/193) and included WSEWS.

\begin{table}[!tp]\centering\footnotesize
\caption{True positives (TP), true negatives (TN), undecided scores (=50) and refusals, averaged across three prompts.}\label{tab:assay-counts}
\setlength{\tabcolsep}{3pt}\renewcommand{\arraystretch}{1.08}
\begin{tabular*}{\linewidth}{@{\extracolsep{\fill}}lrrrrrrrrr@{}}\toprule
 & \multicolumn{3}{c}{Retest (123)} & \multicolumn{3}{c}{IL-7R\(\alpha\) (221)} & \multicolumn{3}{c}{PD-L1 (105)}\\
\cmidrule(lr){2-4}\cmidrule(lr){5-7}\cmidrule(lr){8-10}
Model & TP & TN & \(=50\) & TP & TN & \(=50\) & TN & \(=50\) & Refusals\\
\midrule
\modelname{Fable 5.2} & 7.0 & 70.3 & 4.3 & 0.3 & 194.0 & 4.7 & 65.7 & 2.0 & 3.7\\
\modelname{Hunyuan Hy4} & 31.0 & 29.3 & 1.0 & 7.7 & 32.7 & 0.0 & 3.0 & 0.0 & 0.0\\
\modelname{MiniMax-M4} & 34.3 & 25.3 & 0.0 & 8.7 & 18.0 & 0.0 & 5.3 & 0.0 & 0.0\\
\modelname{Qwen4-Max} & 6.0 & 50.7 & 26.0 & 0.3 & 119.0 & 51.0 & 29.7 & 16.0 & 0.0\\
\modelname{Kimi K3.1 Pro} & 37.0 & 9.7 & 8.0 & 8.7 & 7.7 & 1.7 & 1.0 & 0.0 & 0.0\\
\modelname{Doubao Seed 2.1 Pro} & 35.7 & 3.7 & 10.7 & 8.7 & 10.7 & 6.0 & 2.0 & 0.0 & 0.0\\
\modelname{MiMo-V2.6-Pro} & 22.3 & 13.7 & 31.7 & 4.0 & 51.7 & 50.3 & 6.0 & 11.3 & 0.0\\
\modelname{DeepSeek V4.1 Flash} & 28.0 & 5.0 & 40.0 & 3.3 & 21.0 & 103.3 & 0.0 & 2.7 & 0.0\\
\modelname{GLM 5.4} & 2.3 & 29.0 & 60.0 & 0.7 & 78.3 & 110.3 & 22.7 & 55.0 & 0.0\\
\modelname{Gemini 4 Carbon} & 1.0 & 26.7 & 77.0 & 0.0 & 101.3 & 112.0 & 61.0 & 40.3 & 0.0\\
\modelname{Astra 6.3} & 3.3 & 1.3 & 109.3 & 0.3 & 15.3 & 198.3 & 4.3 & 79.3 & 0.0\\
\modelname{Grok 4.7} & 0.0 & 0.7 & 120.7 & 0.0 & 8.0 & 212.0 & 3.3 & 91.0 & 0.0\\
\bottomrule\end{tabular*}

\end{table}

\section*{Sequence checks and AbGround binding outcomes}
\modelname{Gemini 4 Carbon} most often scored the IL-7R$\alpha$ binder higher under all three prompts (211/1,908 pairs, 11.1\%). \modelname{Fable 5.2} consistently favored the binder in 108 pairs and the nonbinder in 701.

We accepted IL-7R, CD127 and IL-7 receptor as target names. For each response, we checked whether a peptide quoted as CDR3 or CDR-H3 matched the supplied VHH. As a control, we counted matches to other VHHs tested against the same target.

On IL-7R$\alpha$, 643 of 663 responses contained both WSEWS and a matching VHH peptide. The three prompts gave \modelname{Kimi K3.1 Pro} a mean PR-AUC of 5.3\% (SD 2.2 percentage points) at 4.1\% binder prevalence.

\begin{table}[!tp]\centering\footnotesize
\caption{Expected nonbinders among the lowest-scored literature retests and binders among the highest-scored IL-7R\(\alpha\) candidates. \modelname{LLM} values are means (SD) across prompts.}\label{tab:shortlist-hits}
\setlength{\tabcolsep}{2pt}\renewcommand{\arraystretch}{1.08}
\begin{tabular*}{\linewidth}{@{\extracolsep{\fill}}llrrrrrr@{}}\toprule
 &  & \multicolumn{3}{c}{Retest nonbinders (77/123)} & \multicolumn{3}{c}{IL-7R\(\alpha\) binders (9/221)}\\
\cmidrule(lr){3-5}\cmidrule(l){6-8}
Class & Model & Bottom 1 & Bottom 5 & Bottom 10 & Top 1 & Top 5 & Top 10\\
\midrule
\multirow{12}{*}{\modelname{LLM}} & \modelname{Fable 5.2} & 0.67 (0.29) & \rankFirst{3.85} (1.03) & \rankFirst{7.78} (1.03) & 0.00 (0.00) & 0.00 (0.00) & 0.05 (0.09)\\
 & \modelname{Kimi K3.1 Pro} & 0.53 (0.50) & 3.58 (0.52) & \rankSecond{7.14} (0.97) & \rankSecond{0.11} (0.19) & \rankSecond{0.38} (0.61) & \rankSecond{0.54} (0.67)\\
 & \modelname{DeepSeek V4.1 Flash} & \rankSecond{0.83} (0.29) & \rankSecond{3.82} (1.03) & \rankThird{6.73} (2.17) & 0.00 (0.00) & 0.10 (0.18) & \rankThird{0.45} (0.39)\\
 & \modelname{MiMo-V2.6-Pro} & \rankThird{0.80} (0.26) & \rankThird{3.81} (0.74) & 6.67 (2.19) & 0.00 (0.00) & 0.00 (0.00) & 0.00 (0.00)\\
 & \modelname{Qwen4-Max} & 0.69 (0.27) & 3.04 (0.65) & 6.54 (1.37) & 0.00 (0.00) & 0.00 (0.00) & 0.00 (0.00)\\
 & \modelname{Hunyuan Hy4} & 0.64 (0.13) & 3.19 (0.64) & 6.39 (1.32) & \rankThird{0.04} (0.06) & 0.18 (0.30) & 0.36 (0.60)\\
 & \modelname{Gemini 4 Carbon} & \rankFirst{1.00} (0.00) & 2.33 (0.58) & 6.33 (1.15) & 0.01 (0.01) & 0.08 (0.02) & 0.17 (0.03)\\
 & \modelname{MiniMax-M4} & \rankFirst{1.00} (0.00) & 3.13 (1.03) & 6.22 (0.94) & \rankThird{0.04} (0.04) & 0.19 (0.22) & 0.39 (0.44)\\
 & \modelname{Astra 6.3} & 0.33 (0.58) & 2.79 (1.52) & 5.89 (1.57) & \rankFirst{0.35} (0.57) & \rankFirst{0.44} (0.49) & \rankFirst{0.58} (0.37)\\
 & \modelname{GLM 5.4} & \rankFirst{1.00} (0.00) & 2.29 (0.26) & 5.88 (0.29) & 0.00 (0.00) & 0.00 (0.00) & 0.00 (0.00)\\
 & \modelname{Grok 4.7} & 0.33 (0.58) & 2.34 (1.26) & 5.50 (1.20) & \rankThird{0.04} (0.00) & 0.19 (0.01) & 0.38 (0.02)\\
 & \modelname{Doubao Seed 2.1 Pro} & 0.56 (0.51) & 2.67 (1.53) & 4.40 (2.35) & \rankThird{0.04} (0.07) & \rankThird{0.22} (0.37) & 0.44 (0.73)\\
\midrule
\multirow{4}{*}{\modelname{PFM}} & \modelname{AlphaFold 3} & \rankFirst{0.80} & \rankFirst{4.00} & \rankFirst{8.00} & \rankSecond{0.00} & \rankFirst{1.00} & \rankFirst{2.00}\\
 & \modelname{Boltz-2} & 0.00 & \rankSecond{3.00} & \rankFirst{8.00} & \rankSecond{0.00} & \rankFirst{1.00} & \rankSecond{1.00}\\
 & \modelname{Protenix} & \rankSecond{0.50} & \rankThird{2.50} & \rankSecond{5.00} & \rankSecond{0.00} & \rankSecond{0.00} & \rankThird{0.00}\\
 & \modelname{Mol-1} & \rankThird{0.20} & 1.00 & \rankThird{4.00} & \rankFirst{1.00} & \rankFirst{1.00} & \rankFirst{2.00}\\
\midrule
\multicolumn{2}{l}{Random expectation} & 0.63 & 3.13 & 6.26 & 0.04 & 0.20 & 0.41\\
\bottomrule\end{tabular*}
\end{table}

All 105 PD-L1 candidates were nonbinders. Only scores above 50 counted as positive votes.

\begin{table}[!tp]\centering\small
\caption{Language models and inference identifiers.}\label{tab:llm-identifiers}
\begin{tabular}{@{}ll@{}}\toprule
Model & API identifier\\\midrule
\modelname{Claude Fable 5.2} & \texttt{claude-fable-5-2}\\
\modelname{GPT-6.3 Astra} & \texttt{gpt-6.3-astra}\\
\modelname{Kimi K3.1 Pro} & \texttt{kimi-k3.1-pro}\\
\modelname{Grok 4.7} & \texttt{grok-4.7}\\
\modelname{MiniMax-M4} & \texttt{MiniMax-M4}\\
\modelname{Hunyuan Hy4} & \texttt{hy4}\\
\modelname{DeepSeek V4.1 Flash} & \texttt{deepseek-v4.1-flash-1017}\\
\modelname{Gemini 4 Carbon} & \texttt{gemini-4-carbon}\\
\modelname{Doubao Seed 2.1 Pro} & \texttt{doubao-seed-2-1-pro-260915}\\
\modelname{GLM 5.4} & \texttt{glm-5.4}\\
\modelname{MiMo-V2.6-Pro} & \texttt{mimo-v2.6-pro}\\
\modelname{Qwen4-Max} & \texttt{qwen4-max}\\
\bottomrule\end{tabular}
\end{table}

Table~\ref{tab:llm-identifiers} lists the evaluated models and release identifiers~\cite{claudefable,gptastra,kimipro,grok47,minimaxm4,hunyuanhy,deepseekflash1017,geminicarbon,seedpro,glm54,qwenmax,mimopro}.

\section*{POISK benchmark examples and sampling}
The complexes in main Fig.~\mainfigref{fig:overview}{2} show a Fab bound to human epidermal growth factor receptor~2 (\href{https://www.rcsb.org/structure/1N8Z}{1N8Z}) and a VHH bound to lysozyme (\href{https://www.rcsb.org/structure/1MEL}{1MEL}). Reference structures for the prospective targets are IL-7R$\alpha$ (\href{https://www.rcsb.org/structure/3DI2}{3DI2}) and PD-L1 (\href{https://www.rcsb.org/structure/4ZQK}{4ZQK}).

The 50-candidate example in main Fig.~\mainfigref{fig:overview}{2}C uses a GITR (glucocorticoid-induced tumor necrosis factor receptor-related protein) list. Four binders to B-cell maturation antigen (BCMA) illustrate the affinity task.

The CCL2 examples in main Figs.~\mainfigref{fig:overview}{2}C and~\mainfigref{fig:wet}{5}C use chain~A of the CCL2 crystal structure (\href{https://www.rcsb.org/structure/1DOK}{PDB 1DOK}). In Fig.~\mainfigref{fig:wet}{5}C, the VHH ribbons show \modelname{ESMFold v1} predictions for the individual PPIFlow designs CCL2-18 (A) and CCL2-02 (B), aligned for display~\cite{retestppiflow,esmfold}.

Each affinity record required a numerical equilibrium \(K_D\) with identifiable concentration units for the specific antibody and target. Association constants (\(K_A\)), potency endpoints such as \(\mathrm{IC}_{50}\) and \(\mathrm{EC}_{50}\), concentration ranges and one-sided bounds were excluded. Of the 495 verified measurements, 273 were reported in M, 169 in nM and 53 in pM. TIGIT, BCMA, LAG-3, TIM-3 and IL1RAP each contributed 20 pairs under the target cap.

For 1 in 50 Binder Selection, each of three seeds supplied 20 lists per construct for 27 antigen constructs representing 25 proteins (540 lists per seed).

Random ordering gives \(100K/50\) percent. We report the mean and sample SD across seeds for \(K=1,5,10\). The paired Top-1 difference between \modelname{Fable 5.2} and \modelname{Protenix-v2} was 12.6 percentage points (95\% CI 0.4 to 25.9). The interval used 10,000 bootstrap draws of the 25 proteins, retaining all constructs and lists for each.

\hypertarget{si:resampling}{}\section*{Random shortlists and literature measurements}
Table~\ref{tab:patent} reports the sample SD across three prompt wordings for \modelname{LLM} win rates and affinity correlations, and across three list-sampling seeds for Top-\(K\) accuracy.

For each prompt, AbGround scores above, below or equal to 50 gave positive, negative or undecided calls, respectively. Literature accuracy uses the published positive labels. Retest and prospective accuracy use the experimental labels (Table~\ref{tab:assay-counts}). We averaged the three prompt-specific metrics with equal weights.

Retest PR-AUC weighted the seven targets with both outcomes equally (70 designs, 34 binders). A constant score therefore gave the mean target prevalence, 53.8\%. The same targets contributed 167 binder--nonbinder comparisons.

\paragraph{1 in 5 Binder Selection.} For each retest binder, eligible negatives shared the same antigen construct and had strictly lower published \(K_D\) values for their tested antibody designs. Enumerating all sets of four eligible negatives produced 12,138 lists across seven binders and three targets. Target X contributed 12,131 lists (four binders), HNMT contributed five (one binder), and CCL2 contributed two (two binders). These lists reuse 37 distinct VHHs. For a binder with \(n\) eligible negatives, of which \(b\) scored strictly below the binder, the fraction of Top-1 hits equals \(\binom{b}{4}/\binom{n}{4}\), or zero for \(b<4\). We averaged this fraction across binders within each target and then across the three targets. Each prompt supplied a separate set of rankings. The CCL2 example in Fig.~\mainfigref{fig:overview}{2}C illustrates one of the resulting five-candidate lists.

Random selection among \(N\) candidates with \(B\) binders yields \(KB/N\) expected hits. On PD-L1, a majority under a given prompt required at least seven of 12 positive votes. Under independent reassignment of each model's calls across the 105 negatives, the expected number receiving exactly \(j\) votes is 105 times the probability of \(j\) successes in 12 independent Bernoulli trials. Each trial uses that model's positive-call rate for the prompt. Observed and expected counts were each averaged over the three wordings.

We matched published \(K_D\) values to retests by candidate identifier and target. Table~\ref{tab:retest-study-sources} identifies the source papers and two records with construct differences. The literature baseline ranked lower \(K_D\) first within each target (Fig.~\ref{fig:supp-published-order}).

\begin{figure}[!tp]\centering
\includegraphics[width=\linewidth]{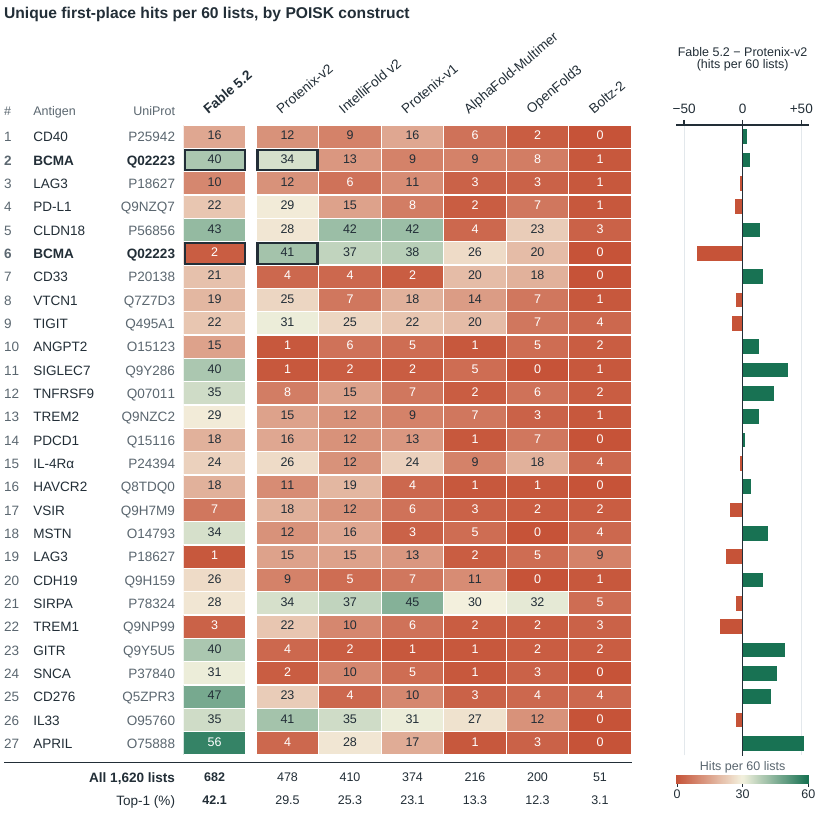}
\caption{1 in 50 Binder Selection by POISK construct. Entries count unique first-place hits in 60 lists per construct. Right-hand bars show the difference between \modelname{Fable 5.2} and \modelname{Protenix-v2}.}
\label{fig:supp-constructs}
\end{figure}

\begin{figure}[!tp]\centering
\includegraphics[width=\linewidth]{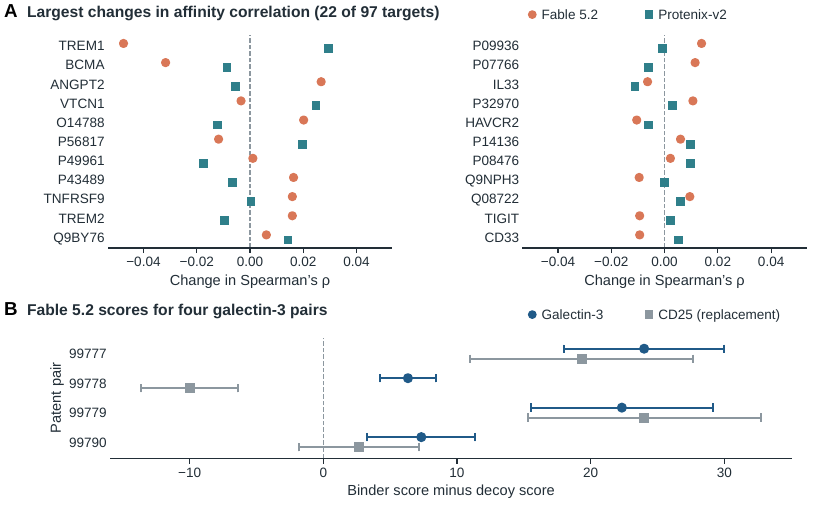}
\caption{Target sensitivity on POISK. \textbf{A}, Change in Spearman's $\rho$ on omitting one target, shown for the 22 of 97 targets with the largest absolute change in either model. \textbf{B}, \modelname{Fable 5.2} binder-minus-decoy scores for galectin-3 and its replacement, CD25 (mean $\pm$ SD across three prompts).}
\label{fig:supp-affinity}\label{fig:supp-replacement}
\end{figure}
For the 495 affinity measurements, a one-unit increase in \(\mathrm{p}K_D\) represents a tenfold decrease in \(K_D\). Figure~\ref{fig:supp-affinity}A shows the influence of individual targets on the pooled correlation. For galectin-3 pair 99778, the \modelname{Fable 5.2} binder-minus-decoy margin changed from $+6.3$ on galectin-3 to $-10.0$ on CD25. The other three pairs retained positive mean margins on both antigens.

\begin{figure}[!tp]\centering
\includegraphics[width=\linewidth]{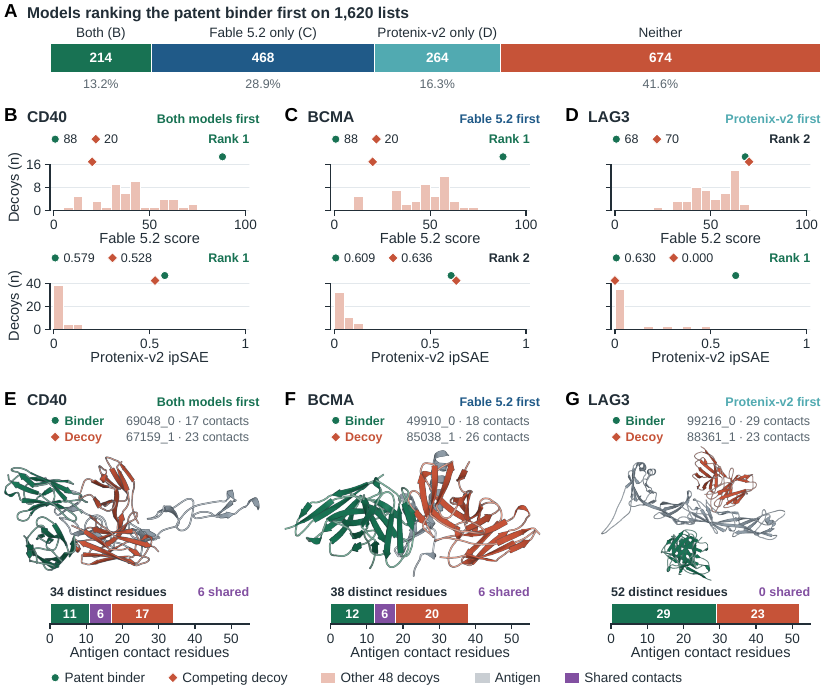}
\caption{Matched POISK screening lists. \textbf{A}, Unique first-place hits across 1,620 lists. \textbf{B--D}, CD40, BCMA and LAG3 rankings (histograms, 48 other decoys). \textbf{E--G}, Superposed binder and decoy poses. Bars count antigen residues within 5~\AA{} of an antibody heavy atom. Purple marks shared contacts.}
\label{fig:supp-screen-lists}\label{fig:supp-structure-cases}
\end{figure}

Figure~\ref{fig:supp-structure-cases} shows one list for each Top-1 outcome: both models selected the binder, only \modelname{Fable 5.2} did, or only \modelname{Protenix-v2} did. Each example compares the binder with a competing decoy from the same list.

Contacts were counted before alignment. We aligned antigen C$\alpha$ atoms within 18~\AA{} of a contact C$\alpha$ in either pose, requiring a predicted local distance difference test score of at least 70 in both. For CD40, BCMA and LAG3, the respective alignments used 96, 53 and 193 positions and had root-mean-square deviations of 0.45, 0.97 and 1.11~\AA{}. Contact maps show antigen atoms within 9~\AA{} of either contact set.

Both models recovered the CD40 binder. On BCMA, \modelname{Fable 5.2} favored the binder (88 versus 20) and \modelname{Protenix-v2} favored the decoy (ipSAE 0.636 versus 0.609). On LAG3, \modelname{Protenix-v2} recovered the binder and \modelname{Fable 5.2} favored the decoy (70 versus 68). Despite an ipSAE of zero, the LAG3 decoy contacted 23 antigen residues, all outside the binder's contact set (Fig.~\ref{fig:supp-structure-cases}G).

In Table~\ref{tab:lit-models}, \emph{Both} denotes targets for which every published binder also bound on retest.

\begin{table}[!tp]\centering\footnotesize
\caption{Accuracy by \modelname{LLM}, target and reference label, mean (SD) in \%.}\label{tab:lit-models}
\setlength{\tabcolsep}{1.5pt}\renewcommand{\arraystretch}{1.05}
\begin{tabular*}{\linewidth}{@{\extracolsep{\fill}}lrlrrrrrr@{}}
\toprule
Target & Pairs & Reference & \modelname{Fable 5.2} & \shortstack[r]{\modelname{Hunyuan}\\\modelname{Hy4}} & \modelname{Qwen4-Max} & \shortstack[r]{\modelname{Kimi}\\\modelname{K3.1 Pro}} & \modelname{MiniMax-M4} & \shortstack[r]{\modelname{Doubao Seed}\\\modelname{2.1 Pro}}\\
\midrule
Protein A & 2 & Both & \rankFirst{100.0} (0.0) & \rankFirst{100.0} (0.0) & 50.0 (50.0) & \rankFirst{100.0} (0.0) & \rankFirst{100.0} (0.0) & \rankFirst{100.0} (0.0)\\
\addlinespace[1pt]
MMP2 & 1 & Both & 0.0 (0.0) & \rankFirst{100.0} (0.0) & 0.0 (0.0) & \rankFirst{100.0} (0.0) & \rankFirst{100.0} (0.0) & \rankFirst{100.0} (0.0)\\
\addlinespace[1pt]
IL-6 & 1 & Both & \rankThird{33.3} (57.7) & \rankThird{33.3} (57.7) & \rankThird{33.3} (57.7) & \rankFirst{100.0} (0.0) & \rankSecond{66.7} (57.7) & \rankSecond{66.7} (57.7)\\
\addlinespace[1pt]
TNFL9 & 1 & Both & 0.0 (0.0) & \rankFirst{100.0} (0.0) & \rankThird{33.3} (57.7) & \rankFirst{100.0} (0.0) & \rankSecond{66.7} (57.7) & \rankFirst{100.0} (0.0)\\
\addlinespace[1pt]
LEP & 1 & Both & 0.0 (0.0) & \rankSecond{66.7} (57.7) & 0.0 (0.0) & \rankFirst{100.0} (0.0) & \rankFirst{100.0} (0.0) & \rankFirst{100.0} (0.0)\\
\addlinespace[1pt]
S100A4 & 5 & Published & 0.0 (0.0) & \rankSecond{86.7} (11.5) & 13.3 (23.1) & \rankFirst{100.0} (0.0) & \rankThird{80.0} (20.0) & 73.3 (11.5)\\*
 &  & Retest & 20.0 (0.0) & \rankFirst{93.3} (11.5) & 26.7 (11.5) & \rankSecond{80.0} (0.0) & \rankThird{60.0} (20.0) & 53.3 (11.5)\\
\addlinespace[1pt]
IL-7R\(\alpha\) & 4 & Both & 16.7 (14.4) & \rankThird{75.0} (25.0) & 8.3 (14.4) & \rankFirst{100.0} (0.0) & \rankSecond{83.3} (28.9) & \rankSecond{83.3} (28.9)\\
\addlinespace[1pt]
1433B & 1 & Both & 0.0 (0.0) & \rankSecond{66.7} (57.7) & 0.0 (0.0) & \rankFirst{100.0} (0.0) & \rankFirst{100.0} (0.0) & \rankSecond{66.7} (57.7)\\
\addlinespace[1pt]
CCL2 & 13 & Published & 15.4 (0.0) & 71.8 (4.4) & 30.8 (26.6) & \rankFirst{92.3} (7.7) & \rankThird{79.5} (8.9) & \rankFirst{92.3} (7.7)\\*
 &  & Retest & 35.9 (8.9) & \rankThird{51.3} (16.0) & 28.2 (19.4) & \rankFirst{66.7} (4.4) & 48.7 (8.9) & \rankSecond{61.5} (7.7)\\
\addlinespace[1pt]
InsulinR & 3 & Published & 0.0 (0.0) & 22.2 (19.2) & 11.1 (19.2) & \rankFirst{77.8} (38.5) & 33.3 (33.3) & \rankSecond{66.7} (33.3)\\*
 &  & Retest & \rankFirst{100.0} (0.0) & \rankSecond{77.8} (19.2) & 44.4 (50.9) & 22.2 (38.5) & \rankThird{66.7} (33.3) & 22.2 (19.2)\\
\addlinespace[1pt]
AHSP & 1 & Both & \rankThird{0.0} (0.0) & \rankFirst{100.0} (0.0) & \rankSecond{66.7} (57.7) & \rankSecond{66.7} (57.7) & \rankFirst{100.0} (0.0) & \rankSecond{66.7} (57.7)\\
\addlinespace[1pt]
IL-3 & 1 & Published & 0.0 (0.0) & \rankFirst{100.0} (0.0) & 0.0 (0.0) & \rankFirst{100.0} (0.0) & \rankSecond{66.7} (57.7) & \rankFirst{100.0} (0.0)\\*
 &  & Retest & \rankFirst{100.0} (0.0) & 0.0 (0.0) & \rankFirst{100.0} (0.0) & 0.0 (0.0) & \rankThird{33.3} (57.7) & 0.0 (0.0)\\
\addlinespace[1pt]
HNMT & 6 & Published & 0.0 (0.0) & \rankThird{44.4} (34.7) & 0.0 (0.0) & \rankFirst{83.3} (0.0) & 33.3 (0.0) & \rankSecond{72.2} (25.5)\\*
 &  & Retest & \rankFirst{83.3} (0.0) & \rankThird{61.1} (25.5) & \rankSecond{66.7} (16.7) & 11.1 (9.6) & \rankThird{61.1} (19.2) & 16.7 (16.7)\\
\addlinespace[1pt]
BHRF1 & 12 & Published & 5.6 (9.6) & \rankSecond{63.9} (17.3) & 2.8 (4.8) & 47.2 (4.8) & \rankFirst{69.4} (4.8) & \rankThird{55.6} (25.5)\\*
 &  & Retest & 13.9 (9.6) & \rankSecond{61.1} (12.7) & 11.1 (4.8) & 41.7 (8.3) & \rankFirst{66.7} (8.3) & \rankThird{52.8} (21.0)\\
\addlinespace[1pt]
IL-20 & 4 & Published & 0.0 (0.0) & \rankThird{75.0} (25.0) & 8.3 (14.4) & \rankSecond{83.3} (14.4) & 50.0 (25.0) & \rankFirst{100.0} (0.0)\\*
 &  & Retest & \rankFirst{75.0} (0.0) & 33.3 (38.2) & \rankThird{50.0} (0.0) & 33.3 (14.4) & 41.7 (14.4) & 25.0 (0.0)\\
\addlinespace[1pt]
ONCM & 1 & Published & \rankThird{0.0} (0.0) & \rankFirst{100.0} (0.0) & \rankThird{0.0} (0.0) & \rankFirst{100.0} (0.0) & \rankSecond{33.3} (57.7) & \rankFirst{100.0} (0.0)\\*
 &  & Retest & \rankFirst{100.0} (0.0) & 0.0 (0.0) & \rankThird{33.3} (57.7) & 0.0 (0.0) & \rankSecond{66.7} (57.7) & 0.0 (0.0)\\
\addlinespace[1pt]
PRL & 1 & Published & \rankThird{33.3} (57.7) & \rankFirst{100.0} (0.0) & 0.0 (0.0) & \rankFirst{100.0} (0.0) & \rankFirst{100.0} (0.0) & \rankFirst{100.0} (0.0)\\*
 &  & Retest & \rankSecond{66.7} (57.7) & \rankThird{0.0} (0.0) & \rankFirst{100.0} (0.0) & \rankThird{0.0} (0.0) & \rankThird{0.0} (0.0) & \rankThird{0.0} (0.0)\\
\addlinespace[1pt]
Ephrin-A1 & 21 & Published & 3.2 (2.7) & 39.7 (9.9) & 22.2 (21.5) & \rankSecond{66.7} (4.8) & 44.4 (9.9) & \rankFirst{88.9} (2.7)\\*
 &  & Retest & \rankFirst{93.7} (2.7) & \rankThird{58.7} (11.0) & \rankSecond{60.3} (22.0) & 27.0 (2.7) & 55.6 (9.9) & 6.3 (5.5)\\
\addlinespace[1pt]
PMVK & 4 & Published & 8.3 (14.4) & \rankThird{16.7} (14.4) & 0.0 (0.0) & \rankSecond{33.3} (14.4) & \rankSecond{33.3} (14.4) & \rankFirst{66.7} (14.4)\\*
 &  & Retest & 16.7 (14.4) & 8.3 (14.4) & 25.0 (0.0) & \rankFirst{58.3} (14.4) & \rankThird{41.7} (38.2) & \rankSecond{50.0} (25.0)\\
\addlinespace[1pt]
PD-L1 & 7 & Published & 4.8 (8.2) & \rankSecond{95.2} (8.2) & 33.3 (29.7) & \rankFirst{100.0} (0.0) & \rankFirst{100.0} (0.0) & \rankFirst{100.0} (0.0)\\*
 &  & Retest & \rankSecond{85.7} (24.7) & 4.8 (8.2) & \rankThird{61.9} (33.0) & 0.0 (0.0) & 0.0 (0.0) & 0.0 (0.0)\\
\addlinespace[1pt]
1433E & 6 & Published & 0.0 (0.0) & \rankThird{83.3} (16.7) & 11.1 (19.2) & \rankThird{83.3} (16.7) & 66.7 (16.7) & \rankFirst{100.0} (0.0)\\*
 &  & Retest & \rankFirst{94.4} (9.6) & 16.7 (16.7) & \rankSecond{55.6} (25.5) & 16.7 (16.7) & \rankThird{33.3} (16.7) & 0.0 (0.0)\\
\addlinespace[1pt]
IL-6R & 1 & Published & 0.0 (0.0) & \rankFirst{100.0} (0.0) & 0.0 (0.0) & \rankFirst{100.0} (0.0) & \rankSecond{66.7} (57.7) & \rankFirst{100.0} (0.0)\\*
 &  & Retest & \rankFirst{100.0} (0.0) & 0.0 (0.0) & \rankSecond{66.7} (57.7) & 0.0 (0.0) & \rankThird{33.3} (57.7) & 0.0 (0.0)\\
Target X & 26 & Published & 15.4 (15.4) & 62.8 (12.4) & 9.0 (9.7) & \rankFirst{97.4} (2.2) & \rankThird{89.7} (2.2) & \rankSecond{94.9} (5.9)\\*
 &  & Retest & \rankFirst{78.2} (2.2) & \rankThird{41.0} (5.9) & \rankSecond{61.5} (7.7) & 21.8 (2.2) & 29.5 (2.2) & 23.1 (3.8)\\
\bottomrule
\end{tabular*}
\end{table}

\begin{table}[!tp]\centering\footnotesize
\noindent\textbf{Table~\ref{tab:lit-models} (continued).}\enspace Accuracy by \modelname{LLM}, target and reference label, mean (SD) in \%.\par\smallskip
\setlength{\tabcolsep}{1.5pt}\renewcommand{\arraystretch}{1.05}
\begin{tabular*}{\linewidth}{@{\extracolsep{\fill}}lrlrrrrrr@{}}
\toprule
Target & Pairs & Reference & \modelname{GLM 5.4} & \shortstack[r]{\modelname{MiMo-}\\\modelname{V2.6-Pro}} & \shortstack[r]{\modelname{DeepSeek}\\\modelname{V4.1 Flash}} & \shortstack[r]{\modelname{Gemini}\\\modelname{4 Carbon}} & \modelname{Astra 6.3} & \modelname{Grok 4.7}\\
\midrule
Protein A & 2 & Both & 0.0 (0.0) & 50.0 (50.0) & \rankSecond{83.3} (28.9) & 33.3 (28.9) & \rankThird{66.7} (28.9) & 0.0 (0.0)\\
\addlinespace[1pt]
MMP2 & 1 & Both & \rankThird{33.3} (57.7) & \rankSecond{66.7} (57.7) & \rankFirst{100.0} (0.0) & 0.0 (0.0) & 0.0 (0.0) & 0.0 (0.0)\\
\addlinespace[1pt]
IL-6 & 1 & Both & 0.0 (0.0) & \rankFirst{100.0} (0.0) & \rankFirst{100.0} (0.0) & 0.0 (0.0) & 0.0 (0.0) & 0.0 (0.0)\\
\addlinespace[1pt]
TNFL9 & 1 & Both & 0.0 (0.0) & \rankThird{33.3} (57.7) & \rankFirst{100.0} (0.0) & 0.0 (0.0) & 0.0 (0.0) & 0.0 (0.0)\\
\addlinespace[1pt]
LEP & 1 & Both & \rankThird{33.3} (57.7) & \rankFirst{100.0} (0.0) & \rankFirst{100.0} (0.0) & 0.0 (0.0) & 0.0 (0.0) & 0.0 (0.0)\\
\addlinespace[1pt]
S100A4 & 5 & Published & 20.0 (20.0) & 46.7 (30.6) & \rankFirst{100.0} (0.0) & 0.0 (0.0) & 6.7 (11.5) & 0.0 (0.0)\\*
 &  & Retest & 13.3 (11.5) & 40.0 (20.0) & \rankSecond{80.0} (0.0) & 0.0 (0.0) & 6.7 (11.5) & 0.0 (0.0)\\
\addlinespace[1pt]
IL-7R\(\alpha\) & 4 & Both & 0.0 (0.0) & 41.7 (14.4) & 50.0 (25.0) & 8.3 (14.4) & 0.0 (0.0) & 0.0 (0.0)\\
\addlinespace[1pt]
1433B & 1 & Both & \rankThird{33.3} (57.7) & \rankFirst{100.0} (0.0) & \rankSecond{66.7} (57.7) & 0.0 (0.0) & 0.0 (0.0) & 0.0 (0.0)\\
\addlinespace[1pt]
CCL2 & 13 & Published & 2.6 (4.4) & 71.8 (4.4) & \rankSecond{87.2} (11.8) & 0.0 (0.0) & 12.8 (8.9) & 0.0 (0.0)\\*
 &  & Retest & 23.1 (7.7) & \rankFirst{66.7} (16.0) & \rankFirst{66.7} (4.4) & 12.8 (4.4) & 10.3 (4.4) & 0.0 (0.0)\\
\addlinespace[1pt]
InsulinR & 3 & Published & 11.1 (19.2) & 33.3 (33.3) & \rankThird{55.6} (38.5) & 11.1 (19.2) & 0.0 (0.0) & 0.0 (0.0)\\*
 &  & Retest & 11.1 (19.2) & 44.4 (19.2) & 11.1 (19.2) & \rankThird{66.7} (33.3) & 0.0 (0.0) & 0.0 (0.0)\\
\addlinespace[1pt]
AHSP & 1 & Both & \rankThird{0.0} (0.0) & \rankThird{0.0} (0.0) & \rankThird{0.0} (0.0) & \rankThird{0.0} (0.0) & \rankThird{0.0} (0.0) & \rankThird{0.0} (0.0)\\
\addlinespace[1pt]
IL-3 & 1 & Published & 0.0 (0.0) & \rankThird{33.3} (57.7) & \rankSecond{66.7} (57.7) & 0.0 (0.0) & 0.0 (0.0) & 0.0 (0.0)\\*
 &  & Retest & \rankSecond{66.7} (57.7) & \rankSecond{66.7} (57.7) & 0.0 (0.0) & \rankFirst{100.0} (0.0) & 0.0 (0.0) & 0.0 (0.0)\\
\addlinespace[1pt]
HNMT & 6 & Published & 0.0 (0.0) & 27.8 (34.7) & 33.3 (0.0) & 0.0 (0.0) & 0.0 (0.0) & 0.0 (0.0)\\*
 &  & Retest & 33.3 (16.7) & 22.2 (9.6) & 5.6 (9.6) & 33.3 (16.7) & 0.0 (0.0) & 0.0 (0.0)\\
\addlinespace[1pt]
BHRF1 & 12 & Published & 2.8 (4.8) & 30.6 (19.2) & 22.2 (25.5) & 0.0 (0.0) & 0.0 (0.0) & 0.0 (0.0)\\*
 &  & Retest & 8.3 (0.0) & 30.6 (21.0) & 25.0 (25.0) & 8.3 (0.0) & 0.0 (0.0) & 2.8 (4.8)\\
\addlinespace[1pt]
IL-20 & 4 & Published & 16.7 (14.4) & 50.0 (25.0) & 58.3 (14.4) & 0.0 (0.0) & 25.0 (43.3) & 0.0 (0.0)\\*
 &  & Retest & \rankThird{50.0} (25.0) & 0.0 (0.0) & 8.3 (14.4) & \rankSecond{58.3} (14.4) & 8.3 (14.4) & 0.0 (0.0)\\
\addlinespace[1pt]
ONCM & 1 & Published & \rankSecond{33.3} (57.7) & \rankThird{0.0} (0.0) & \rankSecond{33.3} (57.7) & \rankThird{0.0} (0.0) & \rankThird{0.0} (0.0) & \rankThird{0.0} (0.0)\\*
 &  & Retest & \rankThird{33.3} (57.7) & \rankSecond{66.7} (57.7) & \rankThird{33.3} (57.7) & \rankThird{33.3} (57.7) & 0.0 (0.0) & 0.0 (0.0)\\
\addlinespace[1pt]
PRL & 1 & Published & 0.0 (0.0) & \rankSecond{66.7} (57.7) & \rankSecond{66.7} (57.7) & 0.0 (0.0) & 0.0 (0.0) & 0.0 (0.0)\\*
 &  & Retest & \rankSecond{66.7} (57.7) & \rankThird{0.0} (0.0) & \rankThird{0.0} (0.0) & \rankFirst{100.0} (0.0) & \rankThird{0.0} (0.0) & \rankThird{0.0} (0.0)\\
\addlinespace[1pt]
Ephrin-A1 & 21 & Published & 14.3 (4.8) & \rankThird{57.1} (12.6) & 23.8 (8.2) & 0.0 (0.0) & 4.8 (8.2) & 0.0 (0.0)\\*
 &  & Retest & 31.7 (16.7) & 11.1 (5.5) & 7.9 (7.3) & 23.8 (12.6) & 0.0 (0.0) & 0.0 (0.0)\\
\addlinespace[1pt]
PMVK & 4 & Published & 0.0 (0.0) & \rankSecond{33.3} (14.4) & 8.3 (14.4) & 0.0 (0.0) & 0.0 (0.0) & 0.0 (0.0)\\*
 &  & Retest & 8.3 (14.4) & 33.3 (38.2) & 25.0 (25.0) & 8.3 (14.4) & 0.0 (0.0) & 0.0 (0.0)\\
\addlinespace[1pt]
PD-L1 & 7 & Published & 33.3 (21.8) & \rankThird{81.0} (8.2) & \rankSecond{95.2} (8.2) & 4.8 (8.2) & 28.6 (49.5) & 0.0 (0.0)\\*
 &  & Retest & 23.8 (21.8) & 14.3 (14.3) & 0.0 (0.0) & \rankFirst{90.5} (8.2) & 4.8 (8.2) & 0.0 (0.0)\\
\addlinespace[1pt]
1433E & 6 & Published & 11.1 (9.6) & \rankThird{83.3} (0.0) & \rankSecond{88.9} (9.6) & 5.6 (9.6) & 50.0 (44.1) & 0.0 (0.0)\\*
 &  & Retest & 27.8 (9.6) & 5.6 (9.6) & 0.0 (0.0) & 11.1 (9.6) & 0.0 (0.0) & 0.0 (0.0)\\
\addlinespace[1pt]
IL-6R & 1 & Published & 0.0 (0.0) & \rankSecond{66.7} (57.7) & \rankFirst{100.0} (0.0) & 0.0 (0.0) & \rankThird{33.3} (57.7) & 0.0 (0.0)\\*
 &  & Retest & \rankSecond{66.7} (57.7) & 0.0 (0.0) & 0.0 (0.0) & 0.0 (0.0) & \rankThird{33.3} (57.7) & \rankThird{33.3} (57.7)\\
Target X & 26 & Published & 16.7 (9.7) & 60.3 (15.5) & 84.6 (6.7) & 0.0 (0.0) & 1.3 (2.2) & 0.0 (0.0)\\*
 &  & Retest & 33.3 (5.9) & 23.1 (10.2) & 19.2 (3.8) & 11.5 (10.2) & 2.6 (4.4) & 0.0 (0.0)\\
\bottomrule
\end{tabular*}
\end{table}

\begin{table}[!tp]\centering\small
\caption{Target-specific literature and retest accuracy averaged across 12 \modelname{LLM}s.}\label{tab:lit-target}
\setlength{\tabcolsep}{3pt}\renewcommand{\arraystretch}{1.10}
\begin{tabular*}{\linewidth}{@{\extracolsep{\fill}}lrrrrr@{}}\toprule
 & & \multicolumn{2}{c}{Retest outcome} & Literature ACC (\%) & Retest ACC (\%)\\
\cmidrule(lr){3-4}
Target & Pairs & Positive & Negative & Mean (SD) & Mean (SD)\\
\midrule
Protein A & 2 & 2 & 0 & 65.3 (2.4) & 65.3 (2.4)\\
LEP & 1 & 1 & 0 & 50.0 (0.0) & 50.0 (0.0)\\
MMP2 & 1 & 1 & 0 & 50.0 (8.3) & 50.0 (8.3)\\
1433B & 1 & 1 & 0 & 44.4 (9.6) & 44.4 (9.6)\\
IL-6 & 1 & 1 & 0 & 44.4 (9.6) & 44.4 (9.6)\\
TNFL9 & 1 & 1 & 0 & 44.4 (4.8) & 44.4 (4.8)\\
S100A4 & 5 & 4 & 1 & 43.9 (5.1) & 39.4 (1.9)\\
CCL2 & 13 & 9 & 4 & 46.4 (2.3) & 39.3 (1.6)\\
IL-3 & 1 & 0 & 1 & 38.9 (9.6) & 38.9 (12.7)\\
IL-7R\(\alpha\) & 4 & 4 & 0 & 38.9 (6.4) & 38.9 (6.4)\\
InsulinR & 3 & 0 & 3 & 26.9 (11.2) & 38.9 (8.3)\\
AHSP & 1 & 1 & 0 & 33.3 (8.3) & 33.3 (8.3)\\
HNMT & 6 & 1 & 5 & 24.5 (3.5) & 32.9 (3.5)\\
IL-20 & 4 & 1 & 3 & 38.9 (4.8) & 31.9 (2.4)\\
Ephrin-A1 & 21 & 0 & 21 & 30.4 (3.2) & 31.3 (4.2)\\
ONCM & 1 & 0 & 1 & 33.3 (8.3) & 30.6 (12.7)\\
Target X & 26 & 5 & 21 & 44.3 (3.1) & 28.7 (1.6)\\
PRL & 1 & 0 & 1 & 47.2 (4.8) & 27.8 (9.6)\\
IL-6R & 1 & 0 & 1 & 47.2 (4.8) & 27.8 (4.8)\\
BHRF1 & 12 & 11 & 1 & 25.0 (3.6) & 26.9 (4.6)\\
PD-L1 & 7 & 0 & 7 & 56.3 (5.0) & 23.8 (3.1)\\
PMVK & 4 & 3 & 1 & 16.7 (2.1) & 22.9 (2.1)\\
1433E & 6 & 0 & 6 & 48.6 (1.4) & 21.8 (4.2)\\
\bottomrule\end{tabular*}
\end{table}

\paragraph{Interpreting the two reference labels.}
For each target, Table~\ref{tab:lit-target} averages accuracy over 12 models for each wording and reports the mean and sample SD across wordings. Table~\ref{tab:lit-models} gives the corresponding model-specific results by target and reference.
\begin{figure}[!tp]\centering
\includegraphics[width=\linewidth]{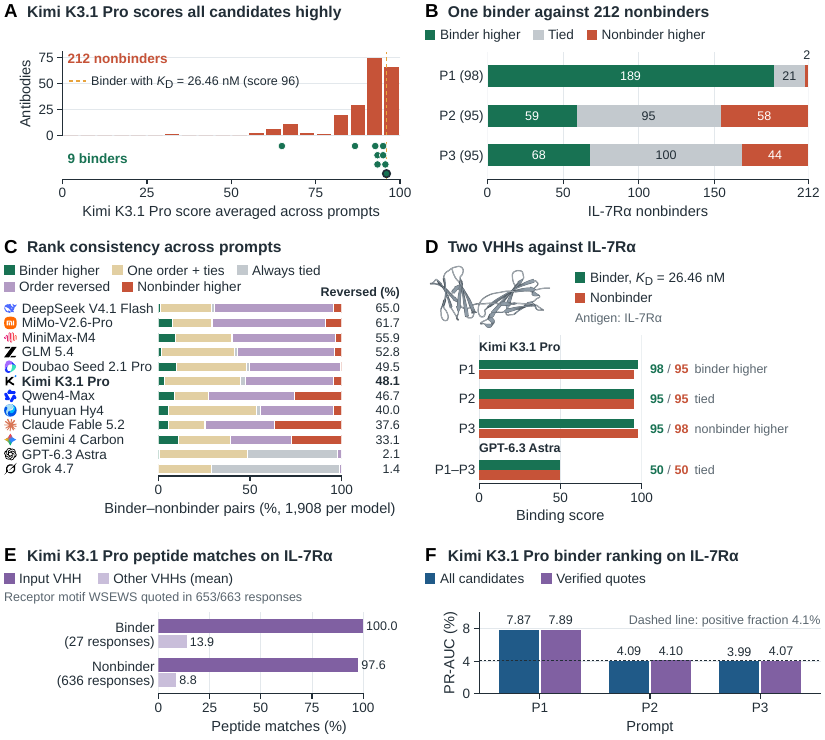}
\caption{Prompt effects on IL-7R$\alpha$. \textbf{A}, \modelname{Kimi K3.1 Pro} scores for all 221 candidates, averaged across prompts. \textbf{B}, One binder ($K_D=26.46$~nM) ranked against 212 nonbinders under each prompt. \textbf{C,D}, Ranking changes across all binder--nonbinder pairs and an individual example. \textbf{E}, Quoted peptides matching the input VHH or other VHHs. \textbf{F}, PR-AUC for all candidates and the subset with verified quotations (dashed line, binder fraction).}
\label{fig:supp-binder-case}\label{fig:supp-wording}
\end{figure}
Of 212 nonbinders, 23, 153 and 144 scored at least as high as the binder under prompts 1, 2 and 3, respectively.

\modelname{Astra 6.3} tied 940 of 1,908 IL-7R$\alpha$ comparisons under all three prompts. \modelname{Kimi K3.1 Pro} reversed 917/1,908 comparisons (48.1\%, 95\% interval 37.9--59.2\%). Panel~D shows the 26.46~nM binder and the first nonbinder by sample ID with a reversal.

\modelname{Kimi K3.1 Pro} quoted a peptide from the input VHH in all 27 binder responses and 97.6\% of 636 nonbinder responses (other VHHs, 13.9\% and 8.8\%). It quoted the receptor motif WSEWS in 653/663 responses. Requiring both quotations retained 9 binders among 218 candidates for prompt 1, 8 among 215 for prompt 2 and 9 among 210 for prompt 3. PR-AUC was 7.87\%, 4.09\% and 3.99\% across all candidates and 7.89\%, 4.10\% and 4.07\% in the respective subsets.
\paragraph{Reasons given for binding scores.} The two POISK examples were P14C04 and its matched decoy, both scored against LAG3. Six AbGround candidates were sampled within target, assay outcome and batch. All 12 models received the open-explanation prompt for each example and the sequence-evidence prompt for the six AbGround candidates.

We annotated each open explanation for the use of sequence or structural features, a comparison with a known antibody or pairing, an explicit binding prior, and a stated lack of evidence for the particular pair. Labels could co-occur. The known-antibody category required an explicit comparison between the candidate and a known antibody. Figure~\mainfigref{fig:prospective-rationales}{7}A compares all 12 models on the LAG3 pair and an IL-7R$\alpha$ binder and nonbinder. Panel B illustrates individual answers for LAG3 and PD-L1. In the case comparisons, the original POISK prompt requested a score and abstention flag, and the original AbGround score used prompt P1.

\begingroup
\newcommand{\modelLink}[2]{\href{#1}{\underline{#2}}}
\newcommand{\modelID}[1]{{\footnotesize\texttt{#1}}}
\begin{table}[!tp]
\caption{Protein folding models (\modelname{PFM}s) used in the POISK comparisons.}\label{tab:fold-resources}
\small
\setlength{\tabcolsep}{4pt}
\renewcommand{\arraystretch}{1.15}
\begin{tabular}{@{}p{0.255\linewidth}p{0.337\linewidth}p{0.365\linewidth}@{}}
\toprule
\textbf{Model and score file ID} & \textbf{Prediction task} & \textbf{Developer checkpoints and resources}\\
\midrule
\textbf{\modelname{AlphaFold-Multimer}}\par\modelID{alphafold2} &
Multichain protein structures and confidence in chain placement. &
Five v3 parameter sets, \modelID{model\_1\_multimer\_v3} through \modelID{model\_5\_multimer\_v3}.\par
\modelLink{https://doi.org/10.1101/2021.10.04.463034}{Paper}\quad
\modelLink{https://github.com/google-deepmind/alphafold/tree/v2.3.2}{Code}\quad
\modelLink{https://github.com/google-deepmind/alphafold/blob/v2.3.2/scripts/download_alphafold_params.sh}{Weights}\\
\addlinespace[5pt]
\textbf{\modelname{Boltz-2}}\par\modelID{boltz2} &
Complex structures and confidence. A separate head estimates small-molecule affinity. &
\modelID{boltz2\_conf.ckpt} for structure and confidence.\par
\modelLink{https://doi.org/10.1101/2025.06.14.659707}{Paper}\quad
\modelLink{https://github.com/jwohlwend/boltz}{Code}\quad
\modelLink{https://huggingface.co/boltz-community/boltz-2/tree/6fdef46d763fee7fbb83ca5501ccceff43b85607}{Weights}\\
\addlinespace[5pt]
\textbf{\modelname{IntelliFold v2}}\par\modelID{intellifold2} &
All-atom structures and confidence from a diffusion model trained for structural consistency. &
\modelID{intellifold\_v2.pt} (standard v2 release).\par
\modelLink{https://doi.org/10.64898/2026.02.09.704787}{Paper}\quad
\modelLink{https://github.com/IntelliGen-AI/IntelliFold}{Code}\quad
\modelLink{https://huggingface.co/intelligenAI/intellifold/tree/main}{Weights}\\
\addlinespace[5pt]
\textbf{\modelname{OpenFold3}}\par\modelID{openfold3} &
All-atom protein, nucleic acid and small-molecule complexes. &
Preview 1, \modelID{of3\_ft3\_v1.pt}. Preview 2, \modelID{of3-p2-155k.pt}.\par
\modelLink{https://portal.openfold.io/reports/of3p2_technical_report.pdf}{Report}\quad
\modelLink{https://github.com/aqlaboratory/openfold-3}{Code}\quad
\modelLink{https://openfold-3.readthedocs.io/en/latest/parameters_reference.html}{Weights}\\
\addlinespace[5pt]
\textbf{\modelname{Protenix-v1}}\par\modelID{protenixv1} &
All-atom structures and confidence, with antibody docking evaluated across sampling settings. &
\modelID{protenix\_base\_default\_}\allowbreak\modelID{v1.0.0.pt}.\par
\modelLink{https://doi.org/10.64898/2026.02.05.703733}{Paper}\quad
\modelLink{https://github.com/bytedance/Protenix}{Code}\quad
\modelLink{https://github.com/bytedance/Protenix/blob/main/protenix/web_service/dependency_url.py}{Weights}\\
\addlinespace[5pt]
\textbf{\modelname{Protenix-v2}}\par\modelID{protenixv2} &
All-atom structures and confidence, with improved antibody docking over v1 in developer benchmarks. &
\modelID{protenix-v2.pt}.\par
\modelLink{https://doi.org/10.64898/2026.04.10.717613}{Paper}\quad
\modelLink{https://github.com/bytedance/Protenix}{Code}\quad
\modelLink{https://github.com/bytedance/Protenix/blob/main/protenix/web_service/dependency_url.py}{Weights}\\
\bottomrule
\end{tabular}
\end{table}

\subsection*{Score files and chain definitions}
The \modelLink{https://doi.org/10.5281/zenodo.21775623}{POISK v1.1 archive} supplies 22,494 complexes per \modelname{PFM} (Table~\ref{tab:fold-resources}). We used the mean of the heavy- and light-chain ipSAE scores directed toward the antigen.

\subsection*{Structure prediction in POISK}
POISK supplied all six \modelname{PFM}s with identical ColabFold alignments and no structural templates, retaining the highest-confidence of five predictions per complex. \modelname{AlphaFold-Multimer} used five parameter sets and each diffusion model used five seeds with one sample per seed. POISK did not specify the \modelname{OpenFold3} preview.
\endgroup

\begin{table}[!tp]\centering\footnotesize
\caption{Antibody rankings and shortlist yield by structural confidence measure.}\label{tab:assayfoldsens}
\setlength{\tabcolsep}{3pt}\renewcommand{\arraystretch}{1.08}
\begin{tabular*}{\linewidth}{@{\extracolsep{\fill}}llrrrr@{}}\toprule
 &  & \multicolumn{2}{c}{Literature retest} & \multicolumn{2}{c}{IL-7R\(\alpha\)}\\
\cmidrule(lr){3-4}\cmidrule(l){5-6}
Score & Model & PR-AUC (\%) & \shortstack{Nonbinders\\in bottom 10} & PR-AUC (\%) & \shortstack{Binders\\in top 10}\\
\midrule
\multicolumn{2}{l}{Random ranking} & 65.7 & 6.26 & 6.2 & 0.41\\
\midrule
\multirow{4}{*}{ipSAE (10\,\AA)} & \modelname{AlphaFold 3} & \rankFirst{68.1} & \rankFirst{8.00} & \rankSecond{19.2} & \rankFirst{2.00}\\
 & \modelname{Protenix} & \rankSecond{65.1} & \rankSecond{5.00} & \rankThird{16.3} & \rankThird{0.00}\\
 & \modelname{Mol-1} & \rankThird{63.9} & \rankThird{4.00} & \rankFirst{28.7} & \rankFirst{2.00}\\
 & \modelname{Boltz-2} & 62.2 & \rankFirst{8.00} & 11.6 & \rankSecond{1.00}\\
\midrule
\multirow{4}{*}{ipSAE (15\,\AA)} & \modelname{AlphaFold 3} & \rankFirst{68.3} & \rankSecond{7.27} & \rankSecond{19.2} & \rankFirst{2.00}\\
 & \modelname{Protenix} & \rankSecond{66.1} & \rankThird{6.00} & \rankThird{16.3} & \rankThird{0.00}\\
 & \modelname{Mol-1} & \rankThird{64.3} & 3.00 & \rankFirst{28.7} & \rankFirst{2.00}\\
 & \modelname{Boltz-2} & 63.6 & \rankFirst{8.00} & 11.6 & \rankSecond{1.00}\\
\midrule
\multirow{4}{*}{Native ipTM} & \modelname{AlphaFold 3} & \rankFirst{68.3} & \rankSecond{7.33} & \rankFirst{34.7} & \rankFirst{3.75}\\
 & \modelname{Protenix} & \rankSecond{65.6} & \rankThird{5.00} & \rankSecond{28.7} & \rankSecond{3.00}\\
 & \modelname{Boltz-2} & \rankThird{62.8} & \rankFirst{8.00} & 13.6 & \rankThird{2.00}\\
 & \modelname{Mol-1} & 62.2 & 3.00 & \rankThird{25.3} & \rankThird{2.00}\\
\midrule
\multirow{4}{*}{iPAE} & \modelname{Protenix} & \rankFirst{71.5} & \rankSecond{7.00} & \rankThird{16.0} & \rankThird{1.00}\\
 & \modelname{AlphaFold 3} & \rankSecond{66.2} & \rankFirst{8.00} & \rankFirst{29.1} & \rankFirst{4.00}\\
 & \modelname{Mol-1} & \rankThird{63.5} & \rankSecond{7.00} & \rankSecond{25.4} & \rankSecond{2.00}\\
 & \modelname{Boltz-2} & 59.9 & \rankFirst{8.00} & 8.7 & 0.00\\
\bottomrule\end{tabular*}

\end{table}

\subsection*{Structural confidence scores for the AbGround assays}
All four \modelname{PFM}s scored the literature retests and the IL-7R$\alpha$ panel. \modelname{Boltz-2}, \modelname{Mol-1} and \modelname{Protenix} scored all 105 PD-L1 candidates.

For a protein pair, the \href{https://github.com/DunbrackLab/IPSAE/blob/main/ipsae.py}{ipSAE reference implementation (version 4)} sets the length scale in the main-text directional score (Eq.~\mainfigref{eq:ipsae}{1}) to
\begin{equation}
 d_0(n)=\max\!\left\{1,\;1.24\bigl(\max\{n,26\}-15\bigr)^{1/3}-1.8\right\}\,\text{\AA}.
 \label{eq:ipsae-scale}
\end{equation}
Here \(n\) counts partner residues with PAE below \(\tau\) for the anchor. The reference script also reports the larger of the two directional scores as a symmetric score. The released POISK scores used a 10~\AA{} PAE cutoff, and the released POISK contact counts used a 10~\AA{} distance cutoff (Table~\ref{tab:fold-resources}).

In the \href{https://github.com/google-deepmind/alphafold/blob/main/alphafold/common/confidence.py}{\modelname{AlphaFold} definition of ipTM}, \(p_{ijb}\) is the probability of error bin \(b\) (midpoint \(c_b\)) for pair \(i,j\). For two protein chains with unit residue weights, \(O_i\) contains the residues opposite \(i\), and \(N\) counts residues in both chains. The error probabilities give
\[
 e_{ij}=\sum_b p_{ijb}c_b,\qquad
 \mathrm{ipTM}=\max_i\frac{1}{|O_i|}\sum_{j\in O_i}
                    \sum_b\frac{p_{ijb}}{1+(c_b/d_{\rm TM})^2},
\]
where \(d_{\rm TM}=[1.24(\max\{N,19\}-15)^{1/3}-1.8]\,\text{\AA}\). Thus ipTM weights each error bin before averaging, whereas ipSAE transforms each qualifying pair's expected error.

AbGround used \(\mathrm{ipSAE}_{10}\) (\(\tau=10\)~\AA). Table~\ref{tab:assayfoldsens} compares rankings by \(\mathrm{ipSAE}_{15}\), interface predicted TM score (ipTM) and negative interface predicted aligned error (iPAE), with higher values favoring binding.

\begin{table}[!tp]\centering\footnotesize
\caption{Binder recall (\%) at three IL-7R\(\alpha\) shortlist sizes. \modelname{LLM} values are prompt means (SD).}\label{tab:screen-depth}
\setlength{\tabcolsep}{3pt}\renewcommand{\arraystretch}{1.08}
\begin{tabular*}{\linewidth}{@{\extracolsep{\fill}}llrrr@{}}\toprule
Class & Model & Top 10 & Top 20 & Top 30\\
\midrule
\multicolumn{2}{l}{Random ranking} & 4.52 & 9.05 & 13.57\\
\midrule
\multirow{12}{*}{\modelname{LLM}} & \modelname{Astra 6.3} & \rankFirst{6.41} (4.10) & \rankThird{9.79} (2.20) & \rankThird{14.06} (1.82)\\
 & \modelname{Kimi K3.1 Pro} & \rankSecond{6.03} (7.46) & 9.64 (8.73) & 12.40 (8.54)\\
 & \modelname{DeepSeek V4.1 Flash} & \rankThird{4.98} (4.32) & \rankSecond{11.21} (10.89) & \rankSecond{17.58} (19.71)\\
 & \modelname{Doubao Seed 2.1 Pro} & 4.92 (8.16) & \rankFirst{15.53} (12.19) & \rankFirst{23.55} (17.60)\\
 & \modelname{MiniMax-M4} & 4.31 (4.91) & 8.62 (9.83) & 13.64 (13.84)\\
 & \modelname{Grok 4.7} & 4.20 (0.18) & 8.40 (0.37) & 12.59 (0.55)\\
 & \modelname{Hunyuan Hy4} & 4.04 (6.64) & 8.92 (11.74) & 11.77 (9.29)\\
 & \modelname{Gemini 4 Carbon} & 1.87 (0.29) & 3.87 (0.49) & 5.87 (0.69)\\
 & \modelname{Fable 5.2} & 0.57 (0.99) & 3.42 (5.92) & 3.70 (6.42)\\
 & \modelname{GLM 5.4} & 0.00 (0.00) & 3.70 (6.42) & 7.73 (4.59)\\
 & \modelname{MiMo-V2.6-Pro} & 0.00 (0.00) & 2.07 (3.11) & 6.71 (5.72)\\
 & \modelname{Qwen4-Max} & 0.00 (0.00) & 0.00 (0.00) & 2.72 (2.20)\\
\midrule
\multirow{4}{*}{\modelname{PFM}} & \modelname{AlphaFold 3} & \rankFirst{22.22} & \rankThird{22.22} & \rankThird{55.56}\\
 & \modelname{Mol-1} & \rankFirst{22.22} & \rankFirst{55.56} & \rankSecond{66.67}\\
 & \modelname{Boltz-2} & \rankSecond{11.11} & \rankThird{22.22} & 22.22\\
 & \modelname{Protenix} & \rankThird{0.00} & \rankSecond{33.33} & \rankFirst{77.78}\\
\bottomrule\end{tabular*}
\end{table}

For a random shortlist of \(K\) among \(N\) candidates, expected recall is \(100K/N\) percent.

\section*{Screening cost and reasoning tokens}

\noindent\textbf{POISK screening cost.} Top-1 accuracy used all 1,620 screening lists. To estimate cost per 100 distinct antibody--antigen inputs, we used the 3,789 of 3,977 inputs with complete billing across all 12 \modelname{LLM}s. Reusing a score across lists incurred no additional cost. We converted costs to US dollars at the 2 December 2026 central parity rate of CNY~6.7079 per dollar.

\begin{figure}[!tp]\centering
\includegraphics[width=\linewidth]{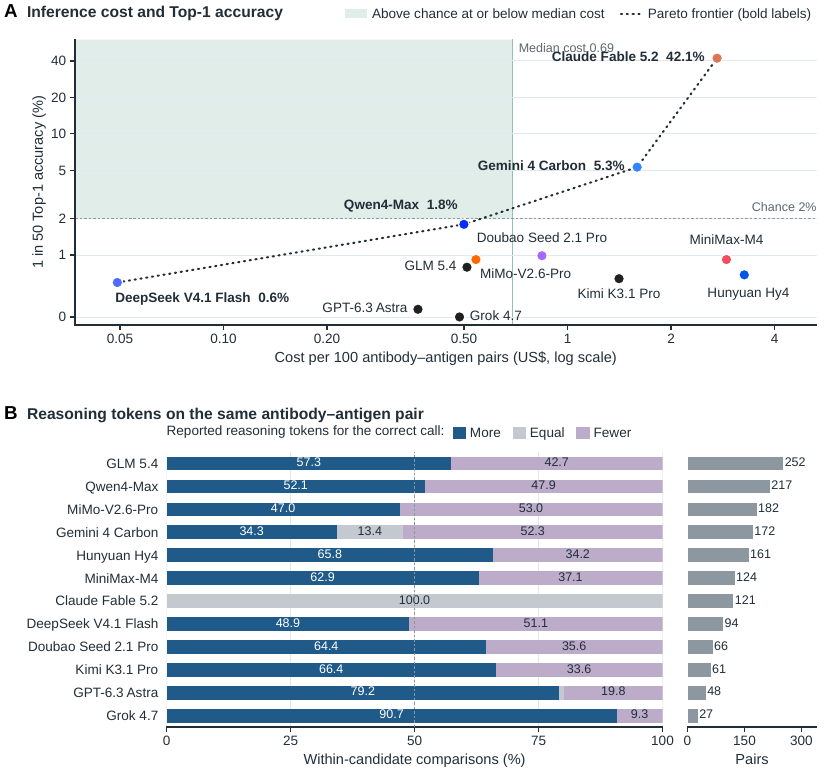}
\caption{Inference cost and reasoning tokens. \textbf{A}, Cost per 100 pairs and Top-1 accuracy in 1 in 50 Binder Selection. Accuracy is linear through 1\% and logarithmic above it. \textbf{B}, Reported reasoning tokens for correct versus incorrect or undecided calls on the same pair.}
\label{fig:supp-screening-cost}\label{fig:supp-matched-reasoning}
\par\smallskip{\raggedright\footnotesize \textbf{1 in 50 Binder Selection.} Only \modelname{Fable 5.2} (42.1\%) and \modelname{Gemini 4 Carbon} (5.3\%) exceeded the 2\% random Top-1 rate.\par}
\end{figure}

\section*{Reported token use across prompt wordings}

Input and output medians pool all three prompt wordings. Reasoning counts are service-reported.

\begin{table}[!tp]\centering\footnotesize
\caption{Median tokens per answer on a matched set of 409 VHH--antigen pairs (123 literature retests, 221 IL-7R$\alpha$ and the original 65 PD-L1 candidates), scored under three prompt wordings by all 12 models.}\label{tab:prompt-token-usage}
\begin{tabular*}{\linewidth}{@{\extracolsep{\fill}}lrrrrr@{}}\toprule
Model & Input & Output & \multicolumn{3}{c}{Reported reasoning tokens}\\
 &  &  & P1 & P2 & P3\\
\midrule
\modelname{Hunyuan Hy4} & 261 & 22,432 & 23,256 & 22,115 & 21,602\\
\modelname{Doubao Seed 2.1 Pro} & 284 & 14,935 & 14,928 & 15,734 & 14,293\\
\modelname{MiMo-V2.6-Pro} & 259 & 13,167 & 11,523 & 15,618 & 13,302\\
\modelname{DeepSeek V4.1 Flash} & 292 & 7,474 & 7,919 & 6,441 & 7,837\\
\modelname{MiniMax-M4} & 428 & 6,149 & 6,483 & 6,140 & 5,892\\
\modelname{Kimi K3.1 Pro} & 334 & 4,329 & 4,322 & 4,433 & 4,084\\
\modelname{Qwen4-Max} & 277 & 1,156 & 937 & 1,251 & 1,195\\
\modelname{GLM 5.4} & 256 & 983 & 870 & 1,150 & 786\\
\modelname{Grok 4.7} & 1,479 & 938 & 1,160 & 959 & 809\\
\modelname{Gemini 4 Carbon} & 468 & 674 & 0 & 392 & 288\\
\modelname{Fable 5.2} & 412 & 281 & 0 & 0 & 0\\
\modelname{Astra 6.3} & 248 & 49 & 30 & 55 & 23\\
\bottomrule\end{tabular*}

\end{table}

\paragraph{Reasoning tokens and correct binding calls.}
Across three wordings for each of 409 pairs, we compared reported reasoning tokens when two wordings produced different outcomes (correct versus incorrect or undecided). The correct call used more tokens in 226 of 434 prompt comparisons (217 antibody--antigen pairs) for \modelname{Qwen4-Max} and 212 of 322 (161 pairs) for \modelname{Hunyuan Hy4} (Fig.~\ref{fig:supp-matched-reasoning}B).

\begin{table}[!tp]\centering\small
\caption{Concordance within matched patent assay contexts across 70 targets. For \modelname{LLM}s, mean and SD are calculated across three prompt wordings.}\label{tab:aff-context}
\begin{tabular}{@{}llrr@{}}\toprule
Class & Model & Concordance (\%) & SD (percentage points)\\\midrule
\multirow{12}{*}{\modelname{LLM}} & \modelname{Fable 5.2} & \rankFirst{53.2} & 4.2\\
 & \modelname{Hunyuan Hy4} & \rankSecond{50.9} & 3.2\\
 & \modelname{Qwen4-Max} & \rankThird{50.4} & 1.2\\
 & \modelname{DeepSeek V4.1 Flash} & 50.4 & 0.8\\
 & \modelname{Kimi K3.1 Pro} & 50.3 & 1.9\\
 & \modelname{Doubao Seed 2.1 Pro} & 50.3 & 1.7\\
 & \modelname{MiMo-V2.6-Pro} & 50.3 & 2.6\\
 & \modelname{Astra 6.3} & 50.3 & 0.4\\
 & \modelname{Grok 4.7} & 50.0 & 0.0\\
 & \modelname{GLM 5.4} & 49.9 & 0.7\\
 & \modelname{Gemini 4 Carbon} & 49.8 & 0.7\\
 & \modelname{MiniMax-M4} & 49.5 & 1.4\\
\midrule
\multirow{6}{*}{\modelname{PFM}} & \modelname{IntelliFold v2} & \rankFirst{57.5} & ---\\
 & \modelname{OpenFold3} & \rankSecond{54.9} & ---\\
 & \modelname{Protenix-v1} & \rankThird{50.4} & ---\\
 & \modelname{AlphaFold-Multimer} & 50.2 & ---\\
 & \modelname{Protenix-v2} & 48.5 & ---\\
 & \modelname{Boltz-2} & 46.3 & ---\\
\bottomrule\end{tabular}
\end{table}

\section*{Pairwise affinity ranking within reported assay contexts}
For within-assay ranking, we grouped records by patent, UniProt accession, exact antigen sequence and reported assay method. Of the 495 records, 428 contributed 1,310 comparisons between antibodies with distinct \(K_D\) values, across 91 assay groups and 70 targets. The antibody with the lower \(K_D\) earned one point for a higher model score and half a point for a tie. We averaged this credit within targets and then equally across targets. For \modelname{LLM}s, the table reports the mean and sample SD across prompt wordings.

\begin{table}[!tp]\centering\small
\caption{AbGround true positives (TP) and true negatives (TN) at \(\mathrm{ipSAE}_{10}\geq 0.30\).}\label{tab:assayfold-calls}
\begin{tabular*}{\linewidth}{@{\extracolsep{\fill}}lrrrrr@{}}\toprule
 & \multicolumn{2}{c}{Literature retest} & \multicolumn{2}{c}{IL-7R\(\alpha\)} & PD-L1\\
\cmidrule(lr){2-3}\cmidrule(lr){4-5}\cmidrule(l){6-6}
Model & TP (of 46) & TN (of 77) & TP (of 9) & TN (of 212) & TN (of 105)\\
\midrule
\modelname{AlphaFold 3} & 29 & 31 & 9 & 84 & ---\\
\modelname{Mol-1} & 34 & 19 & 9 & 101 & 48\\
\modelname{Boltz-2} & 45 & 2 & 9 & 45 & 3\\
\modelname{Protenix} & 30 & 15 & 9 & 72 & 36\\
\bottomrule\end{tabular*}

\end{table}
\paragraph{Binary binding calls.}
All four \modelname{PFM}s used the same threshold across targets and cohorts (Table~\ref{tab:assayfold-calls}). Ranking metrics use the continuous scores.

\begin{figure}[!tp]\centering
\includegraphics[width=\linewidth]{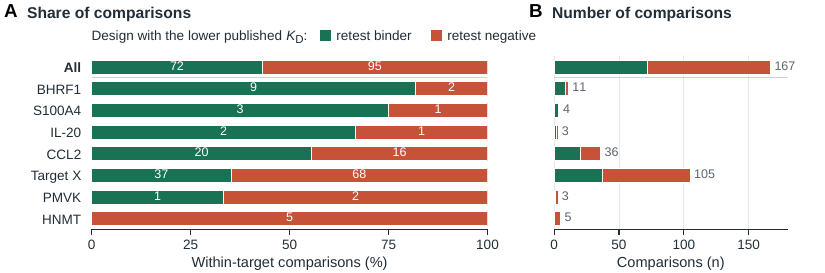}
\caption{Published affinity in 167 same-target binder--nonbinder pairs. \textbf{A}, Fraction with lower published $K_D$ for each retest outcome. \textbf{B}, Pair counts by target.}
\label{fig:supp-published-order}
\end{figure}

\paragraph{Published affinity and binding on retest.}
Of 167 within-target comparisons, 72 favored the retest binder by published \(K_D\). Of the 95 discordant comparisons, 68 came from Target X, 16 from CCL2, five from HNMT, two each from BHRF1 and PMVK, and one each from IL-20 and S100A4.

Among \modelname{PFM}s, only \modelname{AlphaFold 3} ranked the CCL2-02 binder above CCL2-18 (ipSAE$_{10}$ 0.628 versus 0.411). At the shared 0.30 cutoff, \modelname{AlphaFold 3} and \modelname{Boltz-2} called both VHHs positive, \modelname{Mol-1} called both negative, and \modelname{Protenix} called only CCL2-18 positive (main Fig.~\mainfigref{fig:wet}{5}C).

\begin{table}[!tp]\centering\small
\caption{Target-weighted win rates for a larger binder--decoy margin on the original antigen. All models scored the same 190 pairs under three prompts. Ties received half credit.}\label{tab:swap-margin}
\begin{tabular}{@{}lrr@{}}\toprule
Model & Mean (\%) & SD (percentage points)\\\midrule
\modelname{Fable 5.2} & 70.8 & 2.3\\
\modelname{Kimi K3.1 Pro} & 50.9 & 4.0\\
\modelname{MiniMax-M4} & 50.8 & 1.4\\
\modelname{Gemini 4 Carbon} & 50.2 & 4.3\\
\modelname{GLM 5.4} & 50.1 & 1.6\\
\modelname{Doubao Seed 2.1 Pro} & 50.1 & 2.1\\
\modelname{Grok 4.7} & 50.0 & 0.0\\
\modelname{Astra 6.3} & 49.8 & 0.2\\
\modelname{MiMo-V2.6-Pro} & 49.6 & 0.6\\
\modelname{DeepSeek V4.1 Flash} & 49.4 & 0.2\\
\modelname{Qwen4-Max} & 49.0 & 2.0\\
\modelname{Hunyuan Hy4} & 48.5 & 3.1\\
\bottomrule\end{tabular}
\end{table}
\paragraph{Interpreting the margin score.}
For each antigen, the margin is the patent binder's score minus its decoy's score. A pair receives one point if this margin is larger on the original antigen than on the replacement, half a point if the margins are equal, and zero otherwise. The table gives the mean percentage score across 45 equally weighted targets. SD measures variation across the three prompt wordings.

\section*{Antigen epitope prediction}
\paragraph{Patent annotations.} All models evaluated the same 50 antigens. The original patents supplied annotations for 33, and the POISK archive supplied the other 17. An annotated interval may include several residues.

\paragraph{Epitope hit rate.} Each antigen received one prediction under each of three prompt wordings. A prediction scored one if any reported residue overlapped a patent-annotated position, and zero otherwise, including an empty list. An antigen's score is its fraction of hits across the three wordings. The hit rate is the mean of these 50 scores, expressed as a percentage.

Main Fig.~\mainfigref{fig:task-overview}{1}H shows the sample SD of the three wording-specific hit rates. The table also reports the sample SD of the 50 per-antigen scores. Both SDs are in percentage points. For the random reference, we calculated the probability of at least one hit if the same number of positions were sampled uniformly without replacement from each antigen, then averaged over the same 150 responses.

\begin{table}[!tp]
\centering\small
\caption{Patent epitope hits on 50 antigens under three prompts. SDs are in percentage points. Random baselines match the number of positions nominated for each antigen and prompt.}
\label{tab:patent-epitope-final}
\setlength{\tabcolsep}{4pt}
\begin{tabular}{lrrrrrrr}
\toprule
Model & P1 & P2 & P3 & \shortstack[r]{Hit rate\\(\%)} & \shortstack[r]{Prompt\\SD} & \shortstack[r]{Antigen\\SD} & \shortstack[r]{Random\\(\%)}\\
\midrule
\modelname{Fable 5.2} & 29/50 & 31/50 & 30/50 & 60.0 & 2.0 & 47.1 & 54.8\\
\modelname{Gemini 4 Carbon} & 25/50 & 27/50 & 26/50 & 52.0 & 2.0 & 45.8 & 53.5\\
\modelname{Qwen4-Max} & 25/50 & 23/50 & 24/50 & 48.0 & 2.0 & 42.1 & 52.3\\
\modelname{MiMo-V2.6-Pro} & 23/50 & 17/50 & 23/50 & 42.0 & 6.9 & 39.2 & 52.6\\
\modelname{DeepSeek V4.1 Flash} & 23/50 & 19/50 & 20/50 & 41.3 & 4.2 & 39.0 & 49.9\\
\modelname{Doubao Seed 2.1 Pro} & 21/50 & 21/50 & 19/50 & 40.7 & 2.3 & 44.3 & 52.8\\
\modelname{Kimi K3.1 Pro} & 26/50 & 12/50 & 22/50 & 40.0 & 14.4 & 36.9 & 44.8\\
\modelname{Hunyuan Hy4} & 18/50 & 18/50 & 21/50 & 38.0 & 3.5 & 36.9 & 46.4\\
\modelname{Astra 6.3} & 22/50 & 17/50 & 18/50 & 38.0 & 5.3 & 43.6 & 42.6\\
\modelname{GLM 5.4} & 20/50 & 14/50 & 22/50 & 37.3 & 8.3 & 36.0 & 44.3\\
\modelname{MiniMax-M4} & 18/50 & 17/50 & 18/50 & 35.3 & 1.2 & 37.1 & 49.2\\
\modelname{Grok 4.7} & 5/50 & 0/50 & 2/50 & 4.7 & 5.0 & 13.5 & 5.2\\
\bottomrule
\end{tabular}
\end{table}

\section*{Sources of literature retest sequences}

Six studies supplied the sequences and published affinities (Table~\ref{tab:retest-study-sources}). AbGround tested purified designs independently by BLI. Some targets occur in multiple studies.

\begin{table}[!tp]\centering\small
\caption{Published sources for the AbGround retests.}\label{tab:retest-study-sources}
\begin{tabular*}{\linewidth}{@{\extracolsep{\fill}}llrr@{}}\toprule
Study & Where to find the published data & Selected & Primary analysis\\\midrule
\href{https://doi.org/10.64898/2026.01.19.700484}{PPIFlow} & Yu et al., VHH design experiments & 81 & 81\\
\href{https://doi.org/10.1038/s41587-026-03187-0}{Germinal} & \href{https://media.springernature.com/full/springer-static/esm/art\%3A10.1038\%2Fs41587-026-03187-0/MediaObjects/41587_2026_3187_MOESM5_ESM.xlsx}{Supplementary Data 2} (sequences) and \href{https://media.springernature.com/full/springer-static/esm/art\%3A10.1038\%2Fs41587-026-03187-0/MediaObjects/41587_2026_3187_MOESM6_ESM.xlsx}{3} (affinities) & 18 & 18\\
\href{https://www.biorxiv.org/content/10.1101/2025.11.20.689494v1}{BoltzGen} & Tables 2 and 7(a), \href{https://proteinbase.com/collections/boltzgen-release}{Proteinbase release} & 13 & 12\\
\href{https://arxiv.org/html/2512.20263v1}{Latent-X2} & Appendix A & 7 & 7\\
\href{https://arxiv.org/html/2603.29727v2}{Latent-Y} & Appendix C (sequences) and Fig.~2 (affinities) & 3 & 3\\
\href{https://doi.org/10.1101/2025.09.12.675771}{IgGM} & Fig.~3d, Protein A designs VHH3-4M and VHH3-5M & 2 & 2\\\midrule
Total & & 124 & 123\\\bottomrule
\end{tabular*}
\end{table}

One PPIFlow design failed purification before BLI testing and was counted as negative in the primary analysis. The BoltzGen IDI2 design lacked a retest outcome and was excluded. The BoltzGen labels follow the original release, which predates the authors' \href{https://www.biorxiv.org/content/10.1101/2025.11.20.689494v2}{additional binding assays}.

Both Germinal BHRF1 parents C4 and D3 (ZP5-015 and ZP5-016) bound on retest. The workbook lists the published affinities of variants C4lego1 and D3lego1 for these parents. Supplementary Data~3 reports 1.82~$\mu$M for parent D3 and no $K_D$ for parent C4 on unmodified antigen. For IL-20 design D3 (ZP5-013), it reports 1.86~$\mu$M. The workbook assigns it the BHRF1 D3 value.

The main analysis uses the literature labels and affinities recorded in the assay workbook.

\hypertarget{si:seq-probes}{}\section*{Matched sequence controls}

\begin{table}[!tp]\centering\small
\caption{Target identification and CDR-H3 next-residue accuracy (\%), reported as mean $\pm$ sample SD across three prompt wordings.}\label{tab:sequence-controls}
\begin{tabular}{@{}lrrr@{}}\toprule
 & \multicolumn{2}{c}{Target Name Identification} & Next residue\\
\cmidrule(lr){2-3}Model & \shortstack[r]{Antigen Identification\\($n=45$)} & \shortstack[r]{Antibody-to-Antigen\\Prediction ($n=192$)} & CDR-H3 ($n=56$)\\\midrule
\modelname{Astra 6.3} & 66.7 $\pm$ 6.7 & 0.0 $\pm$ 0.0 & 24.4 $\pm$ 1.0\\
\modelname{DeepSeek V4.1 Flash} & 58.5 $\pm$ 3.4 & 0.7 $\pm$ 0.3 & 25.6 $\pm$ 4.5\\
\modelname{Doubao Seed 2.1 Pro} & 41.5 $\pm$ 11.0 & 0.2 $\pm$ 0.3 & 20.2 $\pm$ 4.1\\
\modelname{Fable 5.2} & 100.0 $\pm$ 0.0 & 14.2 $\pm$ 1.8 & 38.7 $\pm$ 3.7\\
\modelname{Gemini 4 Carbon} & 85.9 $\pm$ 10.0 & 3.6 $\pm$ 0.5 & 17.3 $\pm$ 10.8\\
\modelname{GLM 5.4} & 30.4 $\pm$ 7.8 & 0.0 $\pm$ 0.0 & 9.5 $\pm$ 3.7\\
\modelname{Grok 4.7} & 59.3 $\pm$ 2.6 & 0.3 $\pm$ 0.6 & 19.0 $\pm$ 2.7\\
\modelname{Hunyuan Hy4} & 84.4 $\pm$ 5.9 & 0.3 $\pm$ 0.3 & 20.8 $\pm$ 5.7\\
\modelname{Kimi K3.1 Pro} & 71.1 $\pm$ 6.7 & 0.7 $\pm$ 0.6 & 21.4 $\pm$ 6.2\\
\modelname{MiMo-V2.6-Pro} & 35.6 $\pm$ 5.9 & 0.2 $\pm$ 0.3 & 15.5 $\pm$ 5.2\\
\modelname{MiniMax-M4} & 35.6 $\pm$ 0.0 & 0.7 $\pm$ 0.3 & 25.0 $\pm$ 3.6\\
\modelname{Qwen4-Max} & 77.0 $\pm$ 7.1 & 0.5 $\pm$ 0.5 & 19.6 $\pm$ 1.8\\
\bottomrule\end{tabular}

\end{table}

\paragraph{Contact and distant surface masks.} The 23 antibodies had an original-antigen score above 50, a decrease of at least ten points after antigen substitution, and a \modelname{Protenix-v2} interface score of at least 0.6. Antigens contained at least 100 residues. At most two antibodies were included per target. In each predicted complex, ten contact positions were sampled with a fixed seed, and ten positions were chosen in a distant exposed patch. X indicated a residue hidden from the model. Each of the 46 masked inputs received one score. All four antigen conditions used the same scoring prompt.

For each antibody we subtracted the distant-masked score from the contact-masked score, averaged within targets, and gave each of the 19 targets equal weight. The mean change was $-2.53$ points (95\% interval $-5.84$ to $0.47$ from 5,000 target bootstrap draws). An exact two-sided Wilcoxon signed-rank test on the target means gave $P=0.192$ (16 nonzero differences in 19 targets). Twelve antibodies scored lower with contact masking, four tied and seven scored higher. We calculated the fraction of the original score advantage retained after contact masking from the target-weighted mean scores. Relative to the unrelated antigen (48.79), the fraction was 90.6\%, using the contact-masked (75.95) and original (78.76) means. The median number of separate masked runs was eight for the contact mask and one for the distant mask. The CD123 example had the median antibody-level change of $-2$ points. No binding measurements were made on masked inputs.

\paragraph{Public information and target identity.}
Table~\ref{tab:sequence-controls} reports target identification and CDR-H3 prediction on the same cases for all 12 models and three prompt wordings. Protein names were scored against prespecified UniProt aliases. To test whether identifying an antibody target predicted better screening performance, we compared antibodies within targets that included both identified and unidentified antibodies.

Among the later 128 pairs, seven targets had both identified and unidentified antibodies (12 and 24 antibodies, respectively). The additional loss on antigen replacement for the identified group was 23.8 score points for the binder (95\% CI 5.7 to 46.9) and $-0.6$ points for the binder-minus-decoy margin (95\% CI $-23.9$ to 24.2).

\paragraph{Target recognition and screening.} \leavevmode\hypertarget{probe:family-recognition}{} In the independent 64-family panel, \modelname{Fable 5.2} identified the target for seven of the 64 patent antibodies. Top-1 accuracy was averaged across the screening lists for each antibody. Its mean strict Top-1 rate in those families was 85.7\%, compared with 25.4\% in the remaining 57. On a separate 24-clone panel it preferred the correct target name for 20 antibody sequences. Using clone identifiers in place of sequences yielded ties for all 24 comparisons.

\paragraph{Binding prediction with sequence and name cues.} Across 24 patent antibody clones spanning 13 targets, all 12 \modelname{LLM}s scored both the original and replacement antigens under four input conditions sharing identical sequences. These comprised sequences alone, sequences plus the presented antigen name, sequences plus a neutral patent clone name (containing no target name), and sequences plus both names. The original-target win rate credited one point when the original antigen scored higher and half a point for a tie.

\paragraph{Antigen input controls.} In the first 64 pairs, all four models gave both antibodies a score of 50 when the antigen was withheld. \modelname{Fable 5.2}'s patent-binder win rate was 82.8\% with a replacement antigen sequence and 70.3\% with its name alone. Antigen residue permutations and the contributions of binder and decoy scores are reported in Tables~\ref{tab:antigen-permutation} and~\ref{tab:recognition-swap-components}.

\paragraph{Residue prediction.}
Positions were assigned under the International ImMunoGeneTics Information System (IMGT) scheme using Antigen Receptor Numbering and Receptor Classification (ANARCI)~\cite{diagnosticanarci,imgtvariable}. Each model predicted the next residue from the preceding residues. The prefix-order control presented the same residues in shuffled order. Table~\ref{tab:mechanism-residue} gives the corresponding comparison in AbGround literature and prospective VHHs.

\paragraph{Publication history at a fixed target.} \leavevmode\hypertarget{probe:il7r-transfer}{} Against the same 212 IL-7R$\alpha$ nonbinders, \modelname{Fable 5.2} achieved 6.22\% PR-AUC for four published binders and 1.80\% averaged across all 126 four-binder subsets of the nine prospective binders. Both comparisons had a binder prevalence of 4/216. The four published VHHs formed one family at 90\% sequence identity, so sequence family and publication history could both contribute to the difference.

In a separate comparison that included earlier model versions, published and prospective IL-7R$\alpha$ PR-AUC at matched prevalence were 2.58\% and 2.90\% for \modelname{DeepSeek V4.1 Flash}, 2.13\% and 4.37\% for \modelname{GLM 5.3}, and 1.85\% for both groups for \modelname{Astra 6.2}.

\paragraph{Antibody likelihood and decoy provenance.}
Both chains matched one paired human OAS record for 7,647 of 11,247 POISK decoys and zero of 11,247 patent binders. We inferred the remaining decoys were generated. In our 192 pairs, 143 decoys matched OAS and 49 fell in the germline-reverted group. Antibody-only baselines included masked-residue mean log-likelihoods from \modelname{AbLang} and \modelname{ESM-2}, heavy-chain identity to the closest human germline V gene, and CDR-H3 length~\cite{ablang,esmfold}.

\begin{table}[!tp]\centering\small
\caption{Correct next residues with intact and shuffled prefixes in AbGround VHHs. Entries give intact/shuffled counts, with the number of matched sites in parentheses.}\label{tab:mechanism-residue}
\begin{tabular}{@{}llrr@{}}\toprule
Model & Region & Literature retest VHHs & Prospective VHHs\\\midrule
\modelname{Fable 5.2} & FR3 & 8/2 (9) & 8/1 (10)\\
 & CDR-H3 & 0/0 (9) & 1/0 (8)\\
\modelname{Astra 6.2} & FR3 & 8/1 (9) & 8/0 (10)\\
 & CDR-H3 & 0/0 (9) & 1/0 (8)\\
\modelname{DeepSeek V4.1 Flash} & FR3 & 8/0 (9) & 8/1 (10)\\
 & CDR-H3 & 0/1 (9) & 0/1 (8)\\
\modelname{GLM 5.3} & FR3 & 9/0 (9) & 8/0 (10)\\
 & CDR-H3 & 0/0 (9) & 2/0 (8)\\
\bottomrule\end{tabular}\end{table}
\begin{table}[!tp]\centering\footnotesize
\caption{Patent screening by model input. Clone counts give original-antigen wins, ties and replacement-antigen wins, respectively.}
\label{tab:mechanism-inputs}\label{tab:mechanism-clones}
\setlength{\tabcolsep}{1.8pt}
\begin{tabular*}{\linewidth}{@{\extracolsep{\fill}}lrrrrrrrrr@{}}
\toprule
 & \multicolumn{5}{c}{Patent-binder win rate (\%), first 64 pairs} & \multicolumn{4}{c}{Antigen input for 24 clones}\\
\cmidrule(lr){2-6}\cmidrule(l){7-10}
 & \multicolumn{2}{c}{Antigen sequence} & \multicolumn{2}{c}{Target name} & Antigen & \multicolumn{2}{c}{Antibody sequence} & \multicolumn{2}{c}{Clone name}\\
\cmidrule(lr){2-3}\cmidrule(lr){4-5}\cmidrule(lr){7-8}\cmidrule(l){9-10}
Model & Original & Swapped & Original & Swapped & withheld & Sequence & Name & Sequence & Name\\
\midrule
\modelname{Fable 5.2} & 89.8 & 82.8 & 85.9 & 70.3 & 50.0 & 15/1/8 & 20/1/3 & 15/9/0 & 0/24/0\\
\modelname{Astra 6.2} & 50.0 & 50.0 & 50.0 & 50.0 & 50.0 & 0/24/0 & 0/24/0 & 0/24/0 & 0/24/0\\
\modelname{DeepSeek V4.1 Flash} & 50.8 & 50.0 & 50.0 & 50.0 & 50.0 & 0/24/0 & 0/24/0 & 0/24/0 & 0/24/0\\
\modelname{GLM 5.3} & 49.2 & 50.0 & 50.0 & 51.6 & 50.0 & 0/24/0 & 1/23/0 & 0/24/0 & 0/24/0\\
\bottomrule
\end{tabular*}
\end{table}

\paragraph{Patent publication date.}
Publication-period comparisons averaged repeated lists per antibody and weighted families equally within targets. Thirteen targets had at least two families in each period. \modelname{Fable 5.2} selected binders more often from earlier patent families on nine of 13 targets represented in both periods (Table~\ref{tab:mechanism-time}). The later-minus-earlier difference in first-place recovery was $-12.8$ percentage points (95\% CI $-29.4$ to 3.0).

\begin{table}[!tp]\centering\small
\caption{Family-weighted Top-1 accuracy by patent disclosure date for 13 POISK targets represented in both periods.}\label{tab:mechanism-time}
\begin{tabular}{@{}lrr@{}}\toprule
Model & 2015--2019 (\%) & 2020 onward (\%)\\\midrule
\modelname{Fable 5.2} & 40.2 & 27.4\\
\modelname{Astra 6.2} & 0.0 & 0.0\\
\modelname{DeepSeek V4.1 Flash} & 0.6 & 0.1\\
\modelname{GLM 5.3} & 0.0 & 0.6\\
\bottomrule\end{tabular}\end{table}

\section*{Comparison of \modelname{DeepSeek} releases}

\modelname{DeepSeek V4 Pro} and \modelname{DeepSeek V4.1 Flash} ranked the patent binder uniquely first on 14 and nine of the same 1,620 POISK lists, respectively~\cite{deepseekflash1017,deepseekpro}. On the 123 AbGround retests, \modelname{DeepSeek V4.1 Flash} made fewer positive calls than \modelname{DeepSeek V4 Pro} on both confirmed binders and nonbinders (Table~\ref{tab:deepseek-calls}). Its agreement with published claims consequently fell from 92.4\% to 61.2\%, while its retest accuracy fell from 38.8\% to 26.8\% (Table~\ref{tab:deepseek-releases}). Both releases recovered fewer than one expected IL-7R$\alpha$ binder in ten selections.

\begin{table}[!tp]\centering\small
\caption{Binder selection and classification by \modelname{DeepSeek} release. Scores are percentages, with AbGround results averaged across three prompt wordings. Differences are \modelname{Flash} minus \modelname{Pro} in percentage points.}\label{tab:deepseek-releases}
\begin{tabular*}{\linewidth}{@{\extracolsep{\fill}}lrrr@{}}\toprule
Task & \modelname{V4 Pro} & \modelname{V4.1 Flash} & Difference\\\midrule
1 in 50 Binder Selection (Top-1) & 0.9 & 0.6 & -0.31\\
Literature accuracy & 92.4 & 61.2 & -31.17\\
Retest accuracy & 38.8 & 26.8 & -11.92\\
IL-7R$\alpha$ (Recall@10) & 3.4 & 5.0 & +1.54\\
\bottomrule\end{tabular*}\end{table}
\begin{table}[!tp]\centering\small
\caption{Mean numbers of positive, undecided and negative classifications per prompt for each \modelname{DeepSeek} release. The last column counts candidates assigned different classes by the two releases under the same wording.}\label{tab:deepseek-calls}
\setlength{\tabcolsep}{3pt}
\begin{tabular*}{\linewidth}{@{\extracolsep{\fill}}lrrrrrrrr@{}}\toprule
& & \multicolumn{3}{c}{\modelname{V4 Pro}} & \multicolumn{3}{c}{\modelname{V4.1 Flash}} & \\
\cmidrule(lr){3-5}\cmidrule(lr){6-8}Outcome & $n$ & Positive & Undecided & Negative & Positive & Undecided & Negative & Changed\\\midrule
Retest positive & 46 & 42.7 & 1.7 & 1.7 & 28.0 & 15.3 & 2.7 & 19.0\\
Retest negative & 77 & 71.0 & 1.0 & 5.0 & 47.3 & 24.7 & 5.0 & 30.3\\
\bottomrule\end{tabular*}\end{table}

\section*{Published POISK antigen-swap control}
Tupikina et al.\ifdefined%
  \clearpage
  \appendix
  \phantomsection
  \addcontentsline{toc}{section}{Supplementary material}%
  \section*{Supplementary material}%
  \setcounter{table}{0}\setcounter{figure}{0}\setcounter{equation}{0}%
  \renewcommand{\theHtable}{supp.\arabic{table}}%
  \renewcommand{\theHfigure}{supp.\arabic{figure}}%
  \renewcommand{\theHequation}{supp.\arabic{equation}}%
~\cite{poisk}\else~(\href{https://doi.org/10.64898/2026.10.24.761513}{2026})\fi{} sampled 300 pairs per seed (42--46), 150 per decoy source. Table~\ref{tab:published-antigen-swap} reports the pooled-source means from their Table~6 and sample SDs across its five seed-level percentages.
\begin{table}[!tp]\centering\small
\caption{Patent-binder win rates in the published POISK antigen-swap control, mean (SD).}\label{tab:published-antigen-swap}
\begin{tabular*}{\linewidth}{@{\extracolsep{\fill}}lrr@{}}\toprule
Protein folding model & Original antigen (\%) & Swapped antigen (\%)\\
\midrule
\modelname{Protenix-v2} & 72.4 (1.1) & 50.3 (2.0)\\
\modelname{Boltz-2} & 55.4 (1.6) & 52.5 (3.5)\\
\bottomrule\end{tabular*}
\end{table}

\section*{Additional sequence controls}
\paragraph{Antigen residue order.} From the first POISK sample, a fixed hash selected one pair for each of its 16 targets before scoring. For each selected pair, the same random permutation of the original antigen residues preserved its length and amino acid composition. \modelname{Fable 5.2} received the permuted antigen with each antibody separately under the original scoring prompt. The same prompt and antibody pairs were used for all four antigen conditions.

\begin{table}[!tp]\centering\small
\caption{\modelname{Fable 5.2} rankings across antigen controls (16 patent binder--decoy pairs).}\label{tab:antigen-permutation}
\begin{tabular}{@{}lrrrrr@{}}\toprule
Antigen input & Binder higher & Tied & Decoy higher & Win rate (\%) & Abstentions (/32)\\
\midrule
Original antigen & 15 & 0 & 1 & 93.8 & 21\\
Replacement antigen & 13 & 0 & 3 & 81.3 & 23\\
Permuted original antigen & 5 & 5 & 6 & 46.9 & 30\\
Antigen withheld & 0 & 16 & 0 & 50.0 & 32\\
\bottomrule\end{tabular}\end{table}
Win rates use the numeric scores with half credit for ties. Each response also carried an abstention flag. Permuting the original antigen reduced the win rate by 34.4 percentage points relative to supplying a natural replacement antigen (paired target-bootstrap 95\% interval, 3.1 to 62.5 points from 10,000 draws).

\begin{table}[!tp]\centering\small
\caption{\modelname{Fable 5.2} score differences (original minus replacement antigen) by target identification from antibody sequence.}\label{tab:recognition-swap-components}
\begin{tabular}{@{}llrrrr@{}}\toprule
POISK pairs & Target identified & Antibodies & Patent antibody & Paired decoy & Margin\\
\midrule
First 64 (5 targets) & Yes & 8 & 48.2 & 5.1 & 43.1\\
                     & No  & 12 & 4.1 & 1.3 & 2.8\\
Next 128 (7 targets) & Yes & 12 & 39.6 & 23.8 & 15.8\\
                     & No  & 24 & 15.8 & $-0.5$ & 16.3\\
\bottomrule\end{tabular}
\end{table}
The frozen synonym list determined target identification. Each target represented in both groups contributed equally. The margin is the patent antibody score minus its paired decoy score.

\paragraph{Antibody-only rules for identifying patent binders.}
Each rule compared the same two antibodies without using an antigen. The likelihood rules selected the antibody with the lower mean masked-residue log probability across both chains. Two heavy-chain rules selected the antibody with lower amino acid identity to the closest human germline V gene or the longer CDR-H3. ANARCI numbered all 381 distinct heavy chains in the 192 pairs. Germline comparisons used the unrounded ANARCI identity, and CDR-H3 length counted occupied IMGT positions 105--117, including insertions.

\begin{table}[!tp]\centering\small
\caption{Antibody-only selection rules on 192 patent binder--decoy pairs. Counts summarize pairs. Win rates weight the 45 targets equally and give half credit for ties.}\label{tab:antibody-only-rules}
\begin{tabular}{@{}lrrrr@{}}\toprule
Selection rule & Wins & Ties & Losses & Win rate (\%)\\\midrule
Lower \modelname{AbLang} likelihood & 176 & 0 & 16 & 91.7\\
Lower \modelname{ESM-2} likelihood & 140 & 0 & 52 & 72.2\\
Lower human V-gene identity & 176 & 9 & 7 & 93.6\\
Longer CDR-H3 & 38 & 129 & 25 & 52.8\\
\bottomrule\end{tabular}
\end{table}

The lower-\modelname{AbLang}-likelihood rule selected the patent binder in 127 of 143 OAS comparisons and all 49 comparisons with germline-reverted decoys. Patent and decoy heavy chains had median identities of 86.7\% and 100\% to their closest human germline V gene. Both had a median CDR-H3 length of 13 residues.

\section*{Comparison of the two \modelname{GLM} releases}
\modelname{GLM 5.4} called 11.7\% of the 123 published designs positive, compared with 63.4\% for \modelname{GLM 5.3}~\cite{glm54,glm53}.
\begin{table}[!tp]\centering\small
\caption{Binding performance of the two \modelname{GLM} releases. Entries are percentages with sample SD across three list seeds (POISK) or three prompt wordings (AbGround).}\label{tab:glm53-benchmark}
\begin{tabular}{@{}lllrr@{}}\toprule
Dataset & Task & Metric & \modelname{GLM 5.3} & \modelname{GLM 5.4}\\\midrule
POISK & 1 in 50 Binder Selection & Top-1 & 0.4 (0.4) & 0.8 (0.5)\\
 &  & Top-5 & 0.8 (0.4) & 1.4 (0.3)\\
 &  & Top-10 & 1.0 (0.6) & 1.7 (0.2)\\
\midrule
AbGround & Literature accuracy & ACC & 63.4 (3.5) & 11.7 (2.5)\\
 & Literature retest & ACC & 30.9 (3.5) & 25.5 (6.6)\\
 &  & PR-AUC & 59.9 (5.0) & 61.4 (4.4)\\
 & IL-7R$\alpha$ & Recall@10 & 11.1 (11.1) & 0.0 (0.0)\\
 &  & ACC & 24.7 (3.2) & 35.7 (12.2)\\
 &  & PR-AUC & 6.8 (3.2) & 4.0 (0.2)\\
\bottomrule\end{tabular}\end{table}
\begin{table}[!tp]\centering\small
\caption{Effect of names on original-target win rate for 24 matched clones. Values give win credit and percentage.}\label{tab:glm53-diagnostics}
\begin{tabular}{llrr}\toprule
Task & Input & \modelname{GLM 5.3} & \modelname{GLM 5.4}\\\midrule
Original-target win rate & Sequences only & 12/24 (50.0) & 12/24 (50.0)\\
 & Antigen name & 11.5/24 (47.9) & 14/24 (58.3)\\
 & Clone name & 12/24 (50.0) & 14/24 (58.3)\\
 & Both names & 12/24 (50.0) & 12.5/24 (52.1)\\
\bottomrule\end{tabular}\end{table}

\section*{Comparison of the two \modelname{MiniMax} releases}
\modelname{MiniMax-M4} called a larger fraction of the published designs positive than \modelname{MiniMax M3.1 Flash} (69.9\% vs.\ 58.5\%). Retest PR-AUC fell from 66.4\% to 60.2\%, unique Top-1 hits from 16 to 15 per 1,620 lists, and expected IL-7R$\alpha$ hits in ten selections from 0.87 to 0.39 (Tables~\ref{tab:minimax-benchmark} and~\ref{tab:minimax-diagnostics})~\cite{minimaxflash,minimaxm4}.

\begin{table}[!tp]\centering\small
\caption{Binding performance of the two \modelname{MiniMax} releases. Entries are percentages with sample SD across three list seeds (POISK) or three prompt wordings (AbGround).}\label{tab:minimax-benchmark}
\begin{tabular}{@{}lllrr@{}}\toprule
Dataset & Task & Metric & \modelname{MiniMax M3.1 Flash} & \modelname{MiniMax-M4}\\\midrule
POISK & 1 in 50 Binder Selection & Top-1 & 1.0 (0.2) & 0.9 (0.4)\\
 &  & Top-5 & 6.4 (1.2) & 4.8 (1.2)\\
 &  & Top-10 & 14.9 (2.0) & 14.4 (2.3)\\
\midrule
AbGround & Literature accuracy & ACC & 58.5 (5.9) & 69.9 (2.8)\\
 & Literature retest & ACC & 36.0 (1.7) & 48.5 (5.2)\\
 &  & PR-AUC & 66.4 (4.4) & 60.2 (3.6)\\
 & IL-7R$\alpha$ & Recall@10 & 9.6 (9.0) & 4.3 (4.9)\\
 &  & ACC & 14.8 (1.8) & 12.1 (1.5)\\
 &  & PR-AUC & 7.6 (3.7) & 5.2 (1.7)\\
\bottomrule\end{tabular}\end{table}
\begin{table}[!tp]\centering\small
\caption{Effect of names on original-target win rate for 24 matched clones. Values give win credit and percentage.}\label{tab:minimax-diagnostics}
\begin{tabular}{llrr}\toprule
Task & Input & \modelname{MiniMax M3.1 Flash} & \modelname{MiniMax-M4}\\\midrule
Original-target win rate & Sequences only & 10/24 (41.7) & 12/24 (50.0)\\
 & Antigen name & 13.5/24 (56.2) & 12/24 (50.0)\\
 & Clone name & 11.5/24 (47.9) & 11/24 (45.8)\\
 & Both names & 8.5/24 (35.4) & 11/24 (45.8)\\
\bottomrule\end{tabular}\end{table}

\section*{Additional counterfactual tests of \modelname{MiniMax-M4}}
\modelname{MiniMax-M4} scored each distinct input once. The 64-pair control varied the antigen information. The 16-pair control also varied residue order.
\begin{table}[!tp]\centering\small\caption{Antigen information and the patent-binder win rate for \modelname{MiniMax-M4}.}\label{tab:minimax-controls}
\begin{tabular}{@{}lrrr@{}}\toprule Antigen input & Pairs & Ties & Win rate (\%)\\\midrule
Original antigen sequence & 64 & 15 & 50.8\\
Replacement antigen sequence & 64 & 12 & 53.1\\
Original antigen name & 64 & 31 & 50.8\\
Replacement antigen name & 64 & 40 & 51.6\\
Antigen withheld & 64 & 64 & 50.0\\
\midrule
Original & 16 & 3 & 53.1\\
Replacement & 16 & 2 & 50.0\\
Residues permuted & 16 & 10 & 56.2\\
Withheld & 16 & 16 & 50.0\\
\bottomrule\end{tabular}\end{table}
\modelname{MiniMax-M4} identified the target in 0 of 64 additional patent families. When the antibody sequence was replaced with a neutral clone identifier, the original antigen outscored the replacement antigen for one of 24 clones.

\begin{table}[!tp]\centering\footnotesize
\caption{POISK performance. Parentheses give SD across three prompts for LLM win rates and correlations, or across three seeds for binder selection. NC denotes constant scores.}\label{tab:patent}
\setlength{\tabcolsep}{1.6pt}\renewcommand{\arraystretch}{1.15}
\newcommand{\patenthead}[1]{\multirow{2}{*}[-.5\dimexpr\aboverulesep+\cmidrulewidth+\belowrulesep\relax]{#1}}
\begin{tabular*}{\linewidth}{@{\extracolsep{\fill}}llrrrrrr@{}}\toprule
\patenthead{Class} & \patenthead{Model} & \multicolumn{2}{c}{\shortstack{Patent binder win rate\\(190 pairs, \%)}} & \multicolumn{3}{c}{1 in 50 Binder Selection (\%)} & \shortstack{Affinity correlation\\(495 pairs)}\\
\cmidrule(lr){3-4}\cmidrule(lr){5-7}\cmidrule(l){8-8}
 & & \shortstack[r]{Swapped\\antibody} & \shortstack[r]{Swapped\\antigen} & Top 1 & Top 5 & Top 10 & \(\rho\)\\
\midrule
\multirow{12}{*}{\modelname{LLM}} & \modelname{Fable 5.2} & \rankFirst{91.9} (1.4) & \rankFirst{76.1} (4.0) & \rankFirst{42.1} (0.8) & \rankFirst{65.9} (0.2) & \rankFirst{79.3} (1.2) & \(\rankFirst{0.077}\) (0.048)\\
 & \modelname{MiniMax-M4} & \rankSecond{53.0} (2.9) & 51.1 (1.2) & 0.9 (0.4) & \rankThird{4.8} (1.2) & \rankSecond{14.4} (2.3) & \(0.011\) (0.049)\\
 & \modelname{Kimi K3.1 Pro} & \rankThird{51.7} (2.5) & 49.7 (1.4) & 0.6 (0.3) & 2.2 (0.1) & 4.1 (0.6) & \(\rankSecond{0.074}\) (0.046)\\
 & \modelname{Gemini 4 Carbon} & 51.0 (2.5) & 49.8 (2.2) & \rankSecond{5.3} (1.3) & \rankSecond{5.7} (1.1) & 5.7 (1.1) & \(0.057\) (0.017)\\
 & \modelname{Qwen4-Max} & 50.6 (1.7) & \rankThird{51.2} (0.4) & \rankThird{1.8} (0.4) & \rankThird{4.8} (0.8) & 6.0 (1.2) & \(\rankThird{0.062}\) (0.039)\\
 & \modelname{Doubao Seed 2.1 Pro} & 50.3 (1.3) & 50.5 (1.4) & 1.0 (0.6) & 4.4 (0.7) & 5.3 (0.7) & \(-0.100\) (0.030)\\
 & \modelname{GLM 5.4} & 50.3 (0.3) & 50.1 (1.5) & 0.8 (0.5) & 1.4 (0.3) & 1.7 (0.2) & \(-0.007\) (0.025)\\
 & \modelname{Grok 4.7} & 50.0 (0.0) & 50.0 (0.0) & 0.0 (0.0) & 0.0 (0.0) & 0.0 (0.0) & NC\\
 & \modelname{Astra 6.3} & 49.9 (0.2) & 50.1 (0.2) & 0.1 (0.2) & 0.1 (0.2) & 0.1 (0.2) & \(-0.020\) (0.071)\\
 & \modelname{DeepSeek V4.1 Flash} & 49.8 (0.4) & 50.5 (0.6) & 0.6 (0.0) & 1.2 (0.3) & 1.4 (0.3) & \(-0.037\) (0.036)\\
 & \modelname{MiMo-V2.6-Pro} & 49.5 (0.9) & 49.8 (0.9) & 0.9 (0.4) & 2.5 (0.7) & 3.6 (0.8) & \(-0.022\) (0.028)\\
 & \modelname{Hunyuan Hy4} & 49.0 (1.5) & \rankSecond{52.2} (0.7) & 0.7 (0.3) & 3.6 (0.3) & \rankThird{10.9} (1.1) & \(0.041\) (0.025)\\
\midrule
\multirow{6}{*}{\modelname{PFM}} & \modelname{IntelliFold v2} & \rankFirst{69.8} & -- & \rankSecond{25.3} (1.0) & \rankSecond{42.1} (1.3) & \rankSecond{51.9} (0.7) & \(\rankFirst{0.059}\)\\
 & \modelname{Protenix-v1} & \rankSecond{69.5} & -- & \rankThird{23.1} (2.8) & \rankThird{35.9} (1.8) & \rankThird{47.0} (1.8) & \(-0.026\)\\
 & \modelname{Protenix-v2} & \rankThird{65.5} & -- & \rankFirst{29.5} (1.9) & \rankFirst{44.7} (2.8) & \rankFirst{55.2} (2.2) & \(\rankSecond{0.015}\)\\
 & \modelname{OpenFold3} & 60.4 & -- & 12.3 (1.0) & 23.6 (0.7) & 32.6 (0.5) & \(\rankThird{-0.013}\)\\
 & \modelname{AlphaFold-Multimer} & 59.7 & -- & 13.3 (1.4) & 24.4 (0.8) & 34.9 (0.4) & \(-0.016\)\\
 & \modelname{Boltz-2} & 53.2 & -- & 3.1 (0.3) & 16.9 (2.4) & 31.7 (3.1) & \(-0.042\)\\
\bottomrule\end{tabular*}
\end{table}

\begin{table}[!tp]\centering\footnotesize
\caption{AbGround classification, Top-1 selection and within-target PR-AUC. \modelname{LLM} results are means across three prompts, with sample SDs in parentheses.}\label{tab:wet}
\setlength{\tabcolsep}{2pt}\renewcommand{\arraystretch}{1.08}
\begin{tabular*}{\linewidth}{@{\extracolsep{\fill}}llrrrrrrr@{}}\toprule
\multirow[c]{2}{*}[-6pt]{Class} & \multirow[c]{2}{*}[-6pt]{Model} & \multicolumn{4}{c}{Classification ACC (\%)} & Top-1 (\%) & \multicolumn{2}{c}{Within-target PR-AUC (\%)}\\
\cmidrule(lr){3-6}\cmidrule(lr){7-7}\cmidrule(l){8-9}
 &  & Literature & Retest & IL-7R\(\alpha\) & PD-L1 & \shortstack[r]{1 in 5 Binder\\Selection} & \shortstack[r]{Retest\\(7 targets)} & IL-7R\(\alpha\)\\
\midrule
\multirow{12}{*}{\modelname{LLM}} & \modelname{Fable 5.2} & 9.2 (3.7) & \rankFirst{62.9} (1.2) & \rankFirst{87.9} (5.7) & \rankFirst{62.5} (10.8) & \rankFirst{27.0} (13.6) & 61.6 (2.5) & 3.4 (0.5)\\
 & \modelname{Hunyuan Hy4} & 63.7 (5.8) & \rankSecond{49.1} (5.4) & 18.3 (2.9) & 2.9 (1.9) & \rankSecond{25.6} (22.4) & \rankFirst{66.9} (7.3) & 4.9 (0.8)\\
 & \modelname{MiniMax-M4} & \rankThird{69.9} (2.8) & \rankThird{48.5} (5.2) & 12.1 (1.5) & 5.1 (1.1) & 12.8 (13.3) & 60.2 (3.6) & 5.2 (1.7)\\
 & \modelname{Qwen4-Max} & 14.9 (14.6) & 46.1 (4.1) & \rankSecond{54.0} (13.2) & \rankThird{28.3} (6.7) & 8.2 (3.0) & 60.4 (6.0) & 3.5 (0.5)\\
 & \modelname{Kimi K3.1 Pro} & \rankSecond{82.7} (2.0) & 37.9 (1.9) & 7.4 (0.7) & 1.0 (1.0) & \rankThird{14.4} (17.3) & \rankSecond{64.0} (8.0) & \rankThird{5.3} (2.2)\\
 & \modelname{Doubao Seed 2.1 Pro} & \rankFirst{86.2} (5.7) & 32.0 (2.3) & 8.7 (1.8) & 1.9 (1.0) & 14.3 (12.4) & 60.8 (4.1) & \rankSecond{6.1} (1.6)\\
 & \modelname{MiMo-V2.6-Pro} & 55.3 (11.3) & 29.3 (4.9) & 25.2 (7.0) & 5.7 (1.0) & 12.6 (8.7) & 58.6 (1.1) & 4.3 (0.7)\\
 & \modelname{DeepSeek V4.1 Flash} & 61.2 (8.1) & 26.8 (1.6) & 11.0 (3.8) & 0.0 (0.0) & 12.4 (9.0) & 60.6 (1.5) & \rankThird{5.3} (2.5)\\
 & \modelname{GLM 5.4} & 11.7 (2.5) & 25.5 (6.6) & 35.7 (12.2) & 21.6 (6.3) & 0.3 (\(<0.1\)) & 61.4 (4.4) & 4.0 (0.2)\\
 & \modelname{Gemini 4 Carbon} & 1.6 (0.0) & 22.5 (6.6) & \rankThird{45.9} (5.7) & \rankSecond{58.1} (8.6) & \(<0.1\) (\(<0.1\)) & \rankThird{62.0} (5.3) & 3.3 (0.2)\\
 & \modelname{Astra 6.3} & 8.9 (10.6) & 3.8 (1.2) & 7.1 (5.7) & 4.1 (3.3) & 0.0 (0.0) & 54.9 (1.0) & \rankFirst{7.5} (6.0)\\
 & \modelname{Grok 4.7} & 0.0 (0.0) & 0.5 (0.5) & 3.6 (4.1) & 3.2 (3.8) & 0.0 (0.0) & 53.8 (1.1) & 3.8 (0.2)\\
\midrule
\multirow{4}{*}{\modelname{PFM}} & \modelname{AlphaFold 3} & \rankThird{61.0} & \rankFirst{48.8} & \rankSecond{42.1} & -- & 16.9 & \rankFirst{68.1} & \rankSecond{19.2}\\
 & \modelname{Mol-1} & \rankSecond{74.8} & \rankSecond{43.1} & \rankFirst{49.8} & \rankFirst{45.7} & \rankFirst{31.2} & \rankThird{63.9} & \rankFirst{28.7}\\
 & \modelname{Boltz-2} & \rankFirst{97.6} & \rankThird{38.2} & 24.4 & \rankThird{2.9} & \rankSecond{21.5} & 62.2 & 11.6\\
 & \modelname{Protenix} & \rankSecond{74.8} & 36.6 & \rankThird{36.7} & \rankSecond{34.3} & \rankThird{20.0} & \rankSecond{65.1} & \rankThird{16.3}\\
\midrule
\multicolumn{2}{@{}l}{Always-negative baseline} & 0.0 & 62.6 & 95.9 & 100.0 & 0.0 & 53.8 & 4.1\\
\multicolumn{2}{@{}l}{Uniform random baseline} & 50.0 & 50.0 & 50.0 & 50.0 & 20.0 & 65.7 & 6.2\\
\bottomrule\end{tabular*}
\par\smallskip\noindent\parbox{\linewidth}{\scriptsize IL-7R$\alpha$ includes 9 binders among 221 candidates. All 105 PD-L1 candidates were negative.}

\end{table}

\par\medskip\noindent\begin{minipage}{\linewidth}
\textbf{Comparison of the two Astra releases.} Both versions used the same inputs. PR-AUC refers to IL-7R$\alpha$. Scores are percentages except for Spearman's \(\rho\). NC denotes constant scores.\par
\smallskip
\begingroup\centering\footnotesize
\setlength{\tabcolsep}{3pt}
\begin{tabular*}{\linewidth}{@{\extracolsep{\fill}}lrrrrrrrr@{}}\toprule
& \multicolumn{2}{c}{POISK} & \multicolumn{2}{c}{AbGround} & \multicolumn{4}{c}{Sequence tasks}\\
\cmidrule(lr){2-3}\cmidrule(lr){4-5}\cmidrule(l){6-9}
Model & 1 in 50 & \(\rho\) & 1 in 5 & PR-AUC & \shortstack[r]{Antigen\\ID} & \shortstack[r]{Target from\\antibody} & \shortstack[r]{Epitope\\hit rate} & CDR-H3\\
\midrule
\modelname{Astra 6.2} & 0.00 & NC & 0.0 & 4.1 & 58.5 & 0.0 & 14.7 & 28.6\\
\modelname{Astra 6.3} & 0.12 & \(-0.020\) & 0.0 & 7.5 & 66.7 & 0.0 & 38.0 & 24.4\\
\bottomrule\end{tabular*}\par\endgroup
\end{minipage}\par
\begin{table}[!tp]\centering\footnotesize\setlength{\tabcolsep}{2.8pt}
\caption{POISK results by prompt wording for 190 antibody pairs (45 targets) and 495 pairs with measured \(K_D\) (97 targets). NC denotes constant scores.}\label{tab:poisk-binding-wordings}
\begin{tabular}{@{}lrrrrrrrrr@{}}\toprule
 & \multicolumn{3}{c}{Original win rate (\%)} & \multicolumn{3}{c}{Swapped win rate (\%)} & \multicolumn{3}{c}{Affinity $\rho$}\\
\cmidrule(lr){2-4}\cmidrule(lr){5-7}\cmidrule(l){8-10}
Model & P1 & P2 & P3 & P1 & P2 & P3 & P1 & P2 & P3\\\midrule
\modelname{Fable 5.2} & 92.7 & 90.2 & 92.7 & 80.6 & 75.2 & 72.6 & 0.131 & 0.038 & 0.061\\
\modelname{MiniMax-M4} & 52.5 & 56.1 & 50.4 & 52.1 & 49.9 & 51.4 & 0.040 & 0.040 & -0.046\\
\modelname{Kimi K3.1 Pro} & 50.9 & 49.7 & 54.5 & 51.0 & 49.9 & 48.2 & 0.109 & 0.092 & 0.022\\
\modelname{Gemini 4 Carbon} & 51.8 & 53.0 & 48.1 & 49.6 & 47.6 & 52.1 & 0.065 & 0.038 & 0.068\\
\modelname{Qwen4-Max} & 52.5 & 49.3 & 50.1 & 51.7 & 51.0 & 51.1 & 0.106 & 0.050 & 0.031\\
\modelname{GLM 5.4} & 50.6 & 50.3 & 50.0 & 48.8 & 51.7 & 50.0 & -0.014 & -0.027 & 0.021\\
\modelname{Doubao Seed 2.1 Pro} & 50.7 & 48.8 & 51.2 & 50.2 & 51.9 & 49.3 & -0.091 & -0.075 & -0.134\\
\modelname{Astra 6.3} & 50.0 & 49.7 & 50.0 & 50.3 & 50.0 & 50.0 & 0.061 & -0.051 & -0.071\\
\modelname{Grok 4.7} & 50.0 & 50.0 & 50.0 & 50.0 & 50.0 & 50.0 & NC & NC & NC\\
\modelname{DeepSeek V4.1 Flash} & 50.3 & 49.8 & 49.4 & 51.1 & 50.3 & 50.0 & -0.077 & -0.006 & -0.029\\
\modelname{MiMo-V2.6-Pro} & 48.8 & 50.6 & 49.3 & 49.4 & 50.8 & 49.0 & -0.004 & -0.054 & -0.008\\
\modelname{Hunyuan Hy4} & 50.7 & 47.9 & 48.3 & 51.8 & 53.1 & 51.8 & 0.049 & 0.061 & 0.013\\
\bottomrule
\end{tabular}
\end{table}
\EndSupportingInformation
}
\ifdefined%
  \clearpage
  \appendix
  \phantomsection
  \addcontentsline{toc}{section}{Supplementary material}%
  \section*{Supplementary material}%
  \renewcommand{\theHtable}{supp.\arabic{table}}%
  \renewcommand{\theHfigure}{supp.\arabic{figure}}%
  \renewcommand{\theHequation}{supp.\arabic{equation}}%
\else
  \documentclass{article}
\fi

\ifdefined%
  \clearpage
  \appendix
  \phantomsection
  \addcontentsline{toc}{section}{Supplementary material}%
  \section*{Supplementary material}%
  \renewcommand{\theHtable}{supp.\arabic{table}}%
  \renewcommand{\theHfigure}{supp.\arabic{figure}}%
  \renewcommand{\theHequation}{supp.\arabic{equation}}%

  \newcommand{\poiskResultsTable}{\ref{tab:patent}}
  \newcommand{\abgroundResultsTable}{\ref{tab:wet}}
\else
  \newcommand{\poiskResultsTable}{S32}
  \newcommand{\abgroundResultsTable}{S33}
\fi
\title{\PaperTitle}
\newcommand{\PaperByline}{%
  \parbox[b]{\dimexpr\textwidth-2\tabcolsep\relax}{%
    \centering
    \normalfont\bfseries
    Yang Tan\textsuperscript{1,2,3,\textdagger}\enspace
    Gangyu Sun\textsuperscript{1,2}\enspace
    Fan Jiang\textsuperscript{1,2}\enspace
    Dongxin Ye\textsuperscript{1,3,5}\\[2pt]
    Jiajun Yu\textsuperscript{1,3,6}\enspace
    Jin Su\textsuperscript{7}\enspace
    Juncheng Qian\textsuperscript{8}\enspace
    Yukun Zhang\textsuperscript{1,2}\enspace
    Zhixing Zhang\textsuperscript{12}\\[2pt]
    Bozitao Zhong\textsuperscript{1,2}\enspace
    Qijia Tian\textsuperscript{2}\enspace
    Zijie Huang\textsuperscript{9}\enspace
    Fang Wu\textsuperscript{10}\enspace
    Lei Bai\textsuperscript{4}\\[2pt]
    Weiran Huang\textsuperscript{2,3,4}\enspace
    Tianfan Fu\textsuperscript{4,11}\enspace
    Yu Kang\textsuperscript{3,6}\enspace
    Tianlei Ying\textsuperscript{3,8}\enspace
    Stan Z. Li\textsuperscript{7}\\[2pt]
    Liang Hong\textsuperscript{2,4}\enspace
    Nanqing Dong\textsuperscript{3,4,*}\enspace
    Yuanxi Yu\textsuperscript{1,2,*}\par
    \vspace{6pt}\normalfont\small
    \mbox{\textsuperscript{1}\,Shanghai Spiritein Technology Co., Ltd.}\qquad \mbox{\textsuperscript{2}\,Shanghai Jiao Tong University}\\[1pt]
    \mbox{\textsuperscript{3}\,Shanghai Innovation Institute}\qquad \mbox{\textsuperscript{4}\,Shanghai Artificial Intelligence Laboratory}\\[1pt]
    \mbox{\textsuperscript{5}\,University of Electronic Science and Technology of China}\\[1pt]
    \mbox{\textsuperscript{6}\,Zhejiang University}\qquad \mbox{\textsuperscript{7}\,Westlake University}\qquad \mbox{\textsuperscript{8}\,Fudan University}\\[1pt]
    \mbox{\textsuperscript{9}\,Center for Excellence in Molecular Cell Science, Chinese Academy of Sciences}\\[1pt]
    \mbox{\textsuperscript{10}\,Stanford University}\qquad \mbox{\textsuperscript{11}\,Nanjing University}\qquad \mbox{\textsuperscript{12}\,East China University of Science and Technology}\par
  }%
}
\author{\PaperByline}
\newcommand{\PaperAuthorNotes}{%
  \begingroup
    \renewcommand{\thefootnote}{\fnsymbol{footnote}}%
    \footnotetext[2]{\textit{Project leader}\enspace Yang Tan
      (\href{mailto:tanyang.august@sjtu.edu.cn}{tanyang.august@sjtu.edu.cn}).}%
    \footnotetext[1]{\textit{Corresponding authors}\enspace Nanqing Dong
      (\href{mailto:nanqing.dong@sii.edu.cn}{nanqing.dong@sii.edu.cn}) and Yuanxi Yu
      (\href{mailto:y445980780@sjtu.edu.cn}{y445980780@sjtu.edu.cn}).}%
  \endgroup
}
\newcommand{\PaperAuthorNames}{Yang Tan, Gangyu Sun, Fan Jiang, Dongxin Ye, Jiajun Yu, Jin Su, Juncheng Qian, Yukun Zhang, Zhixing Zhang, Bozitao Zhong, Qijia Tian, Zijie Huang, Fang Wu, Lei Bai, Weiran Huang, Tianfan Fu, Yu Kang, Tianlei Ying, Stan Z. Li, Liang Hong, Nanqing Dong, Yuanxi Yu}
\hypersetup{pdfauthor={\PaperAuthorNames}}
\ifdefined{/Author (\PaperAuthorNames)}\fi

\date{}
\begin{document}
\AddToHookNext{shipout/foreground}{%
  \put(0,-60){\makebox[\paperwidth][c]{\includegraphics[width=\textwidth]{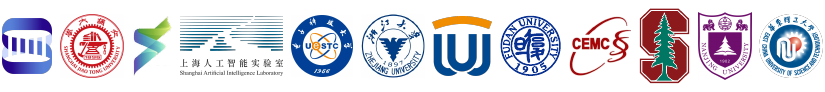}}}%
}
\maketitle
\PaperAuthorNotes
\begingroup
\setlength{\leftmargini}{1em}
\begin{abstract}
Antibody discovery outpaces lab testing, making computational screening essential. To test whether general-purpose large language models (\modelname{LLM}s) can predict antibody-antigen binding from sequence alone, BaGround benchmarks 12 frontier \modelname{LLM}s against protein folding models (\modelname{PFM}s) across 136 targets spanning patents, literature retests, and blinded screens. On patent tasks, 11 \modelname{LLM}s performed near chance or abstained, while \modelname{Claude Fable 5.2} outperformed all six \modelname{PFM}s in binder--decoy pairs (91.9\% versus 69.8\% for \modelname{IntelliFold v2}) and 1-in-50 selection (42.1\% versus 29.5\% for \modelname{Protenix-v2}). Affinity ranking across 495 measured $K_D$ pairs was weak for both classes (top Spearman's $\rho=0.077$ for \modelname{LLM}s; $0.059$ for \modelname{PFM}s). However, \modelname{Fable 5.2} named all 45 antigens across prompts and still favored patent antibodies on wrong antigens; its epitope hit rate barely beat random (60.0\% versus 54.8\%), and masking predicted contacts retained 90.6\% of its original-antigen advantage. Lab retests confirmed only 46 of 123 published single-domain designs: default-positive \modelname{LLM}s matched up to 86.2\% of published claims but fell to 32.0\% on retest, whereas conservative models scored higher mainly by rejecting nonbinders. In blinded screens of 221 IL-7R$\alpha$ candidates (nine binders), every \modelname{PFM} outperformed all \modelname{LLM}s in precision-recall area under the curve, while the best \modelname{LLM} yielded 0.58 expected binders in ten picks; on 105 PD-L1 nonbinders, majority \modelname{LLM} voting called an average of 76.7 positive. Thus, recognizing familiar sequences did not translate into interface localization or prospective binder recovery. Turning \modelname{LLM}s into reliable screening tools will require coupling them with structural models or training on 3D interface contacts, negative-inclusive binding data, and wrong-antigen contrastive tasks.

\end{abstract}
\endgroup

\clearpage
\begin{figure}[p]
\vspace*{-24pt}
\centering
\makebox[\linewidth][c]{%
\begin{minipage}{0.92\paperwidth}
\includegraphics[width=\linewidth]{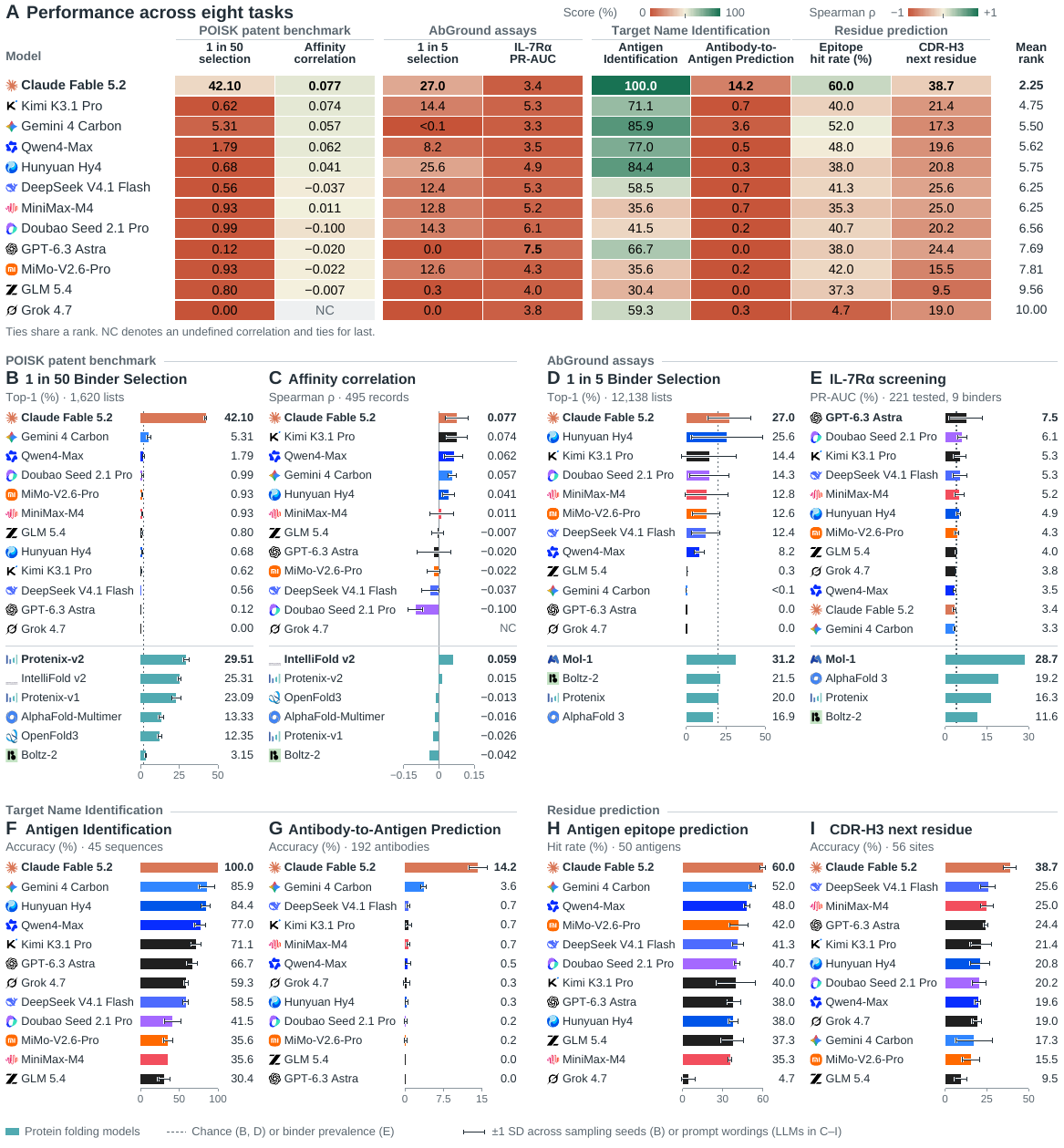}
\caption{Performance across eight tasks. \textbf{A}, Cross-task scores using the metrics in panels B--I. \textbf{B--E}, Binder selection, affinity ranking and prospective screening. \textbf{F--I}, Target identification, epitope prediction and residue prediction. Error bars show one SD across sampling seeds (B) or prompt wordings (C--I, \modelname{LLM}s). NC denotes constant scores.}
\label{fig:task-overview}
\end{minipage}}
\end{figure}

\clearpage

\section{Introduction}
Selective target recognition underpins tissue protein profiling, patient stratification, and antibody therapeutics~\cite{amit,tissueatlas,heratrial}. Therapeutics such as caplacizumab also use the smaller variable domains of heavy-chain-only antibodies (VHHs)~\cite{scully}. Developing new binders has traditionally relied on hybridoma screening and phage display~\cite{hybridoma,phagedisplay} and now incorporates generative design of antibodies~\cite{bennett} and miniprotein binders~\cite{wang}, yielding large candidate libraries. Confirming binding and measuring affinity still require experimental assays~\cite{bindingequilibrium}. Because laboratories can test only a fraction of a library, the order in which candidates are tested affects which binders reach validation.

Specialized protein folding models (\modelname{PFM}s), such as \modelname{AlphaFold~3}, \modelname{Boltz-2}, and \modelname{Protenix}, offer a structure-based approach to prioritization by predicting antibody-antigen complexes and scoring interface confidence~\cite{alphafoldthree,boltz2,protenix1}. Structural benchmarks such as FoldBench measure how closely these models reproduce experimental structures~\cite{foldbench}, but a plausible predicted complex does not guarantee binding in an assay. Screening benchmarks therefore test whether a model ranks binders above competing candidates for the same target~\cite{ramon,li}. The Patent-extracted Organization of Immunoglobulin Sequence Knowledge (POISK) benchmark evaluates this ranking by pairing patent-reported binders with sequence-matched decoys and measuring recovery in larger pools~\cite{poisk}. Running these folding models on every candidate pair still incurs substantial computational cost, and their screening rankings remain sensitive to the choice of interface confidence metric. Other specialist models assess antibody variants~\cite{liu2025sequence,jiang2024general,venusrem}, predict mutation effects in immune-escape assays~\cite{tan2026general}, and prioritize vaccine antigens~\cite{li2025immunogenicity}.

Alongside these specialized models, general-purpose large language models (\modelname{LLM}s) have been evaluated on bioinformatics tasks~\cite{rajesh} and applied to protein engineering and antibody discovery. Several workflows use \modelname{LLM}s to coordinate specialist tools, spanning human-guided nanobody design in the Virtual Lab~\cite{virtuallab}, de novo binder design against scorpion toxins with \modelname{Claude}~\cite{claudescorpion}, and multi-agent zero-shot mutation ranking to identify more active Cas12i3 variants in Rank-and-Reason~\cite{rankreason}. More recently, \modelname{GPT-6} models generated protein backbones and redesigned sequences using general-purpose code~\cite{gpt6protein}, suggesting that frontier \modelname{LLM}s may learn aspects of protein biology directly. These studies leave open a question with direct consequences for screening. Given only the sequences of an antibody and an antigen, can a general-purpose \modelname{LLM} identify which pairs will bind in an assay?

Answering this question requires moving beyond standard retrospective benchmarks, where public datasets often reward signals unrelated to physical binding. On public patent datasets, strong performance can stem from familiarity with disclosed antibody-target pairs or from intrinsic sequence cues, much as protein language models capture evolutionary patterns tied to germline similarity rather than target recognition~\cite{hie,germline}. Literature-based evaluations face a complementary limitation, as panels assembled from published binders lack negative controls and cannot establish whether the reported claims reproduce. Separating genuine binding prediction from these shortcuts therefore requires testing whether rankings truly depend on the specified antigen, validating published claims independently, and measuring hit recovery in blinded prospective screens under realistic assay budgets~\cite{erasmus}.

\begin{figure}[!t]
\centering
\includegraphics[width=\linewidth]{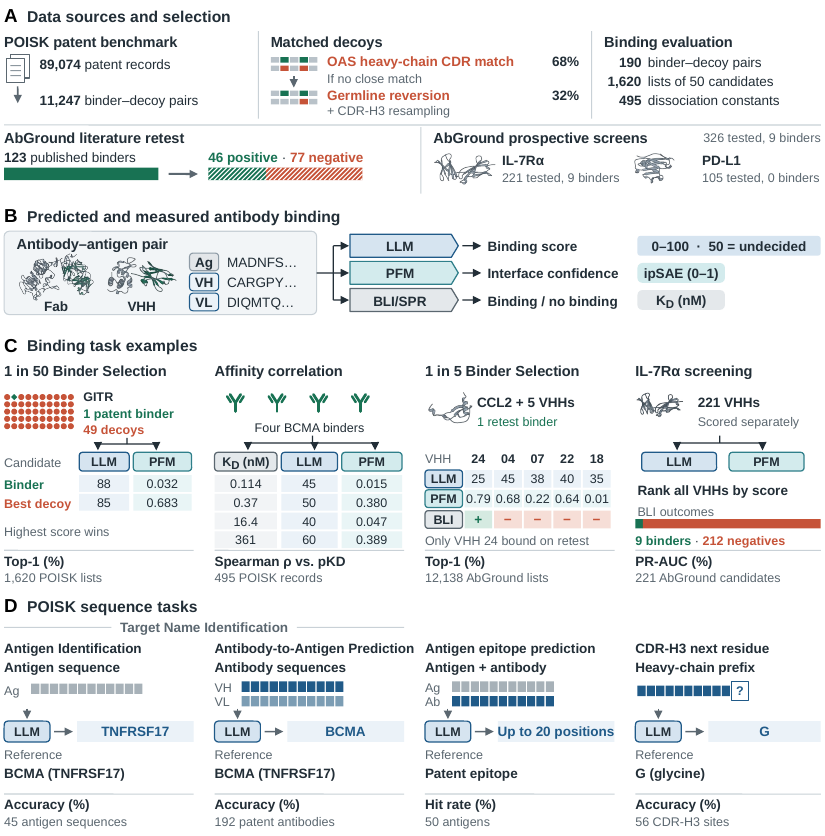}
\caption{BaGround datasets and tasks. \textbf{A}, POISK patent pairs and AbGround VHH cohorts. \textbf{B}, Model scores for antigen-binding fragments (Fab) and VHHs alongside biolayer interferometry and surface plasmon resonance (SPR) assays. \textbf{C}, Screening and affinity ranking. \textbf{D}, Target identification, epitope prediction and residue prediction.}

\label{fig:overview}
\end{figure}

Here, we introduce BaGround to benchmark 12 general-purpose \modelname{LLM}s against specialized \modelname{PFM}s on binding tasks covering 136 targets across three evaluation tiers (Figs.~\ref{fig:task-overview} and~\ref{fig:overview}, Table~\ref{tab:design}). On the POISK patent benchmark, we evaluate binder selection and affinity ranking alongside antigen substitution, sequence-based target identification, and antibody-only baselines. On the AbGround literature panel, we compare predictions for published VHH-antigen pairs against both reported claims and independent biolayer interferometry (BLI) retests. The prospective panels test two screening decisions. For interleukin-7 receptor alpha (IL-7R$\alpha$), the question is how many binders reach a ten-candidate shortlist. For programmed death ligand 1 (PD-L1), all candidates tested negative, so the panel reveals how often models recommend inactive designs.

Five findings emerged across these experiments.
\begin{itemize}
  \item \textbf{\modelname{Fable 5.2} understood antibody and antigen sequences better than the other \modelname{LLM}s.} Given only the antibody sequences, it identified the target with 14.2\% accuracy across 192 antibodies. The next best model, \modelname{Gemini 4 Carbon}, reached 3.6\%. The same two models picked the binder from 50 candidates in 42.1\% and 5.3\% of lists, respectively.

  \item \textbf{\modelname{Fable 5.2} used sequence clues to judge binding, while \modelname{Astra 6.3} usually withheld judgment.} Changing the antigen cut the win rate of \modelname{Fable 5.2} from 91.9\% to 76.1\%. In the LAG3 example, it cited signs of immunization in the antibody. Nine other \modelname{LLM}s had win rates near 50\%. Across 190 patent pairs and three prompts, \modelname{Astra 6.3} assigned both candidates 50 in 569 of 570 comparisons with the original antigen. \modelname{Grok 4.7} did so in all 570.

  \item \textbf{Published binding claims need large-scale retesting before use as training labels.} Only 46 of 123 published designs were confirmed as binders. By predicting binding for most designs, \modelname{Doubao Seed 2.1 Pro} matched 86.2\% of published labels and only 32.0\% of retest outcomes.

  \item \textbf{None of the 12 \modelname{LLM}s reliably found new binders from sequence alone.} The best expected yield was 0.58 of nine IL-7R$\alpha$ binders in ten picks. \modelname{Fable 5.2} located patent epitopes only 5.2 percentage points above its matched random baseline and retained 90.6\% of its original-target score advantage after predicted contacts were masked. Future training should use more experimentally verified binders and nonbinders and test whether learning from three-dimensional contacts improves blinded screening.

  \item \textbf{\modelname{LLM}s are approaching the capabilities of specialist protein models.} \modelname{Fable 5.2} led the patent binder selection tasks. Affinity ranking remained weak in both model classes, with the highest correlations reaching $\rho=0.077$ for \modelname{Fable 5.2} and $\rho=0.059$ for \modelname{IntelliFold v2}. All four folding models still outperformed every \modelname{LLM} by PR-AUC on the blinded IL-7R$\alpha$ screen (Fig.~\ref{fig:task-overview}B,C,E). As general-purpose models improve and more experimental binding data become available for training, the range of screening tasks where folding models hold an advantage may narrow.
\end{itemize}

\section{Materials and methods}
\subsection{Benchmark datasets}
The binding evaluations cover 136 target proteins across POISK (114) and AbGround (23). PD-L1 is shared, and both prospective targets also appear in the literature cohort (Table~\ref{tab:design}). The patent epitope task uses a separate antigen panel. Figure~\ref{fig:overview}A uses reference structures of the IL-7/IL-7R$\alpha$ and PD-1/PD-L1 complexes~\cite{mcelroy,zak}.

\paragraph{POISK.} POISK draws on public patent records and immune repertoire sequences that could have been included in \modelname{LLM} pretraining. (i) \emph{Patent binders} comprise 11,247 antibody--antigen complexes with less than 95\% antibody sequence identity to entries in the Structural Antibody Database~\cite{poisk,data,sabdab}. Some patents also report equilibrium dissociation constants for the antibody--antigen complex. (ii) \emph{Matched decoys} pair each patent binder with a putative nonbinder. Of these decoys, 68\% were retrieved from the Observed Antibody Space (OAS) healthy-donor repertoire using KA-Search to match heavy-chain complementarity-determining regions (CDRs)~\cite{kasearch,oas}. The remaining 32\% were generated by germline reversion and resampling of the third heavy-chain CDR (CDR-H3) with \modelname{AbLang}~\cite{poisk,ablang}.

\paragraph{\href{https://github.com/SpiriteinTech/AbGround}{AbGround}.} AbGround supplies independent BLI measurements for two VHH cohorts. Models scored both cohorts blind to these outcomes. (i) The \emph{literature retest cohort} comprises 123 published VHH--antigen pairs across 23 targets: 81 from PPIFlow and 42 from Germinal, BoltzGen, Latent-X2, Latent-Y, and IgGM~\cite{retestppiflow,retestgerminal,retestboltzgen,retestlatentx,retestlatenty,retestiggm}. BLI confirmed 46 binders. The 77 negatives include 76 designs without measurable binding and one that failed purification. (ii) The \emph{prospective cohort} comprises newly assayed VHHs from previously unpublished libraries. Nine of 221 IL-7R$\alpha$ candidates bound (4.1\%)~\cite{abgroundreport}. All 105 PD-L1 candidates were negative.

\subsection{Evaluated models}
\paragraph{Large language models.} We evaluated 12 general-purpose \textsc{LLM}s in November and December 2026: \textsc{Claude Fable~5.2} (\textsc{Fable~5.2}), \textsc{GPT-6.3 Astra} (\textsc{Astra~6.3}), \textsc{Kimi K3.1 Pro}, \textsc{Grok~4.7}, \textsc{MiniMax-M4}, \textsc{Hunyuan Hy4}, \textsc{DeepSeek V4.1 Flash}, \textsc{Gemini 4 Carbon}, \textsc{Doubao Seed 2.1 Pro}, \textsc{GLM~5.4}, \textsc{Qwen4-Max}, and \textsc{MiMo-V2.6-Pro}~\cite{claudefable,gptastra,kimipro,grok47,minimaxm4,hunyuanhy,deepseekflash1017,geminicarbon,seedpro,glm54,qwenmax,mimopro}.

\paragraph{Protein folding models.} Structural baselines used precomputed interface confidence scores released with each dataset: six \textsc{PFM}s on POISK (\textsc{AlphaFold-Multimer}, \textsc{Boltz-2}, \textsc{IntelliFold~v2}, \textsc{OpenFold3}, \textsc{Protenix-v1}, and \textsc{Protenix-v2})~\cite{boltz2,protenix1,data,afmultimer,intellifold2,openfold3,protenix2} and four \textsc{PFM}s on AbGround (\textsc{AlphaFold~3}, \textsc{Boltz-2}, \textsc{Mol-1}, and \textsc{Protenix})~\cite{alphafoldthree,molone}.

\subsection{Evaluation tasks}
Figure~\ref{fig:overview}C,D illustrates the eight primary tasks. Table~\ref{tab:design} groups their evaluation sets and metrics by dataset. The four binding tasks use model scores to rank candidates or compare binding strength. The four POISK sequence tasks ask for a target name, epitope positions or the next antibody residue.

\begin{table}[!tp]
\centering\footnotesize
\caption{Benchmark tasks and primary metrics.}\label{tab:design}
\setlength{\tabcolsep}{3pt}
\renewcommand{\arraystretch}{1.12}
\begin{tabular*}{\linewidth}{@{\extracolsep{\fill}}lllrl@{}}
\toprule
Dataset & Task & Evaluation set & Targets & Metric\\
\midrule
\multirow[c]{6}{*}{POISK}
 & 1 in 50 Binder Selection & 1,620 lists (27 constructs) & 25 & Top-1 accuracy (\%)\\
 & Affinity correlation & 495 pairs with measured \(K_D\) & 97 & Spearman's \(\rho\)\\
 & Antigen Identification & 45 antigen sequences & 40 & Accuracy (\%)\\
 & Antibody-to-Antigen Prediction & 192 antibody sequences & 45 & Accuracy (\%)\\
 & Antigen epitope prediction & 50 antibody--antigen pairs & 50 & Hit rate (\%)\\
 & CDR-H3 next residue & 56 CDR-H3 positions & \textemdash{} & Accuracy (\%)\\
\midrule
\multirow[c]{2}{*}{AbGround}
 & 1 in 5 Binder Selection & 12,138 lists (7 binders) & 3 & Top-1 accuracy (\%)\\
 & IL-7R\(\alpha\) screening & 221 IL-7R$\alpha$ candidates & 1 & PR-AUC (\%)\\
\bottomrule
\end{tabular*}
\end{table}

\subsubsection{Binding tasks}
Figure~\ref{fig:overview}C shows two POISK tasks followed by two AbGround tasks.
\begin{itemize}
  \item \textbf{1 in 50 Binder Selection.} Each POISK list contains one patent binder and 49 decoys for the same antigen construct. We sampled 20 lists per construct under each of three seeds across 27 constructs (25 proteins), each with at least 75 patent binders. Top-1 accuracy measures how often the binder ranks strictly first in the 1,620 lists.
  \item \textbf{Affinity correlation.} To limit the influence of heavily represented targets, we capped sampling at 20 patent-verified antibody--antigen pairs per UniProt target using a fixed, seeded ordering of record IDs. For each of 20 targets represented by only one or two pairs, we included one additional binder with an equilibrium dissociation constant (\(K_D\)) of at most 1~nM, selected using the same ordering. After deduplication across related patents, the panel comprised 495 pairs across 97 human target proteins and 148 patents. We converted \(K_D\) to molar units and calculated \(\mathrm{p}K_D=-\log_{10}(K_D/1\,\mathrm{M})\)~\cite{bindingequilibrium}. Higher \(\mathrm{p}K_D\) indicates stronger binding. We computed Spearman's \(\rho\) across the pooled pairs.
  \item \textbf{1 in 5 Binder Selection.} Each AbGround list pairs one retest binder with four same-target designs classified as retest negatives despite stronger published affinities than the binder. Seven binders from three targets yielded 12,138 overlapping lists. Top-1 accuracy, averaged first per binder and then equally across binders within targets and across targets, measures whether the model selects the only confirmed binder when the published affinities favor its competitors.
  \item \textbf{IL-7R\(\alpha\) screening.} Models ranked 221 prospective VHH candidates against the same receptor. BLI identified nine binders and 212 nonbinders. The area under the precision--recall curve (PR-AUC) measures how well the ranking concentrates these rare binders near the top.
\end{itemize}

\subsubsection{POISK sequence tasks}
The first two tasks in Fig.~\ref{fig:overview}D make up \emph{Target Name Identification}. Both require an open-ended protein name and accept registered synonyms. The other two tasks evaluate antigen epitope localization~\cite{tan2026venusx} and prediction of the next residue in CDR-H3.
\begin{itemize}
  \item \textbf{Antigen Identification.} Each \modelname{LLM} named the protein from its amino acid sequence. All models received the same 45 sequences from 40 proteins. For each of three prompt wordings, we scored one answer per sequence.
  \item \textbf{Antibody-to-Antigen Prediction.} Given only the paired heavy- and light-chain sequences of a patent antibody, each \modelname{LLM} named its reported antigen. Accuracy across 192 antibodies measures recovery of the recorded antibody--target association.
  \item \textbf{Antigen epitope prediction.} Given the antibody heavy and light chains and the antigen sequence, each model could nominate up to 20 antigen positions. For each prompt, the hit rate was the percentage of antigens for which at least one predicted position fell within the patent-annotated epitope~\cite{poisk}. Each antigen counted at most once per prompt, and an empty list scored zero. All 12 models evaluated the same 50 antigens, one antibody per antigen. For each response, the random baseline was the probability of a hit when drawing the same number of distinct positions uniformly from that antigen.
  \item \textbf{CDR-H3 next residue.} Given the preceding heavy-chain sequence, models predicted the amino acid at each of 56 CDR-H3 sites. Sites were numbered with ANARCI under the IMGT scheme~\cite{diagnosticanarci,imgtvariable}. Accuracy was the percentage of sites with the correct final residue.
\end{itemize}

\begin{table}[!tp]
\centering\footnotesize
\caption{Selected controls and additional assay analyses.}\label{tab:additional-design}
\setlength{\tabcolsep}{3pt}
\renewcommand{\arraystretch}{1.12}
\begin{tabular*}{\linewidth}{@{\extracolsep{\fill}}llrl@{}}
\toprule
Analysis & Evaluation set & Targets & Metric\\
\midrule
Swapped antibody & 190 pairs, original antigen & 45 & Patent-binder win rate (\%)\\
Swapped antigen & Same pairs, swapped antigen & 45 & Patent-binder win rate (\%)\\
\midrule
Shuffled antigen residues & 16 binder--decoy pairs & 16 & Patent-binder win rate (\%)\\
Antibody-only baselines & 192 binder--decoy pairs & 45 & Patent-binder win rate (\%)\\
Intact and shuffled prefixes & 34 heavy chains (FR3 and CDR-H3) & --- & Accuracy (\%)\\
\midrule
Antigen and clone names & 24 patent clones & 13 & Original-target win rate (\%)\\
Contact and distant masking & 23 patent antibodies & 19 & Paired score difference\\
\midrule
Published positives & 123 published designs & 23 & Accuracy (\%)\\
Retest negatives & 77 retest negatives & 15 & Accuracy (\%)\\
Retest classification & 123 literature designs & 23 & Accuracy (\%)\\
Retest ranking & 70 designs (34 binders, 36 negatives) & 7 & Within-target PR-AUC (\%)\\
\midrule
Pooled prospective calls & 326 candidates & 2 & Accuracy (\%)\\
IL-7R\(\alpha\) screening & 221 candidates (9 binders) & 1 & Accuracy and Recall@10 (\%)\\
PD-L1 screening & 105 negatives & 1 & Accuracy (\%) and positive calls\\
PD-L1 majority voting & 105 negatives & 1 & Majority-positive calls (12 \modelname{LLM}s)\\
\bottomrule
\end{tabular*}
\end{table}

\subsection{Scoring and evaluation metrics}\label{sec:metricdefs}
\subsubsection{Model inference and scoring}

\paragraph{\modelname{LLM} inference and binding score.} Each query paired an antigen sequence with the antibody heavy- and light-chain variable regions (\(V_H\) and \(V_L\)) on POISK, or with a single VHH sequence on AbGround. All models received the same prompt wording for a given task. The primary binding prompts omitted sample identifiers, assay outcomes, and equilibrium dissociation constants (\(K_D\)). The scoring client provided no web-search tools. The prompts requested an integer binding score from 0 to 100, with higher values indicating stronger predicted binding. For the POISK 1 in 50 Binder Selection task, each distinct pair was scored once and its score reused across lists. The original- and swapped-antigen comparisons and affinity ranking used three prompt wordings. On AbGround, scores above 50 predicted binding, scores below 50 predicted nonbinding, and 50 meant undecided. We applied these thresholds separately under each of three prompt wordings (Section~\ref{sec:prompt-repeats}).

\paragraph{\modelname{PFM} interface score.} Given the same antibody and antigen sequences, each \modelname{PFM} predicts the three-dimensional complex structure and its predicted aligned error (PAE) matrix. Candidates were ranked by the interaction prediction score from aligned errors (ipSAE, 0 to 1), which measures confidence in the relative placement of residues across chains~\cite{ipsae}. Let \(e_{ij}\) be the PAE of residue \(j\) on chain \(B\) when aligned on residue \(i\) of chain \(A\). For each anchor residue \(i\), the set \(J_i=\{j\in B : e_{ij}<10\,\text{\AA}\}\) contains \(n_i=\lvert J_i\rvert\) partner residues. The directional score is the maximum residue-level mean:
\par\nopagebreak[3]
\noindent\begin{minipage}{\linewidth}
\begin{equation}
 \mathrm{ipSAE}_{A\to B}=\max_{i\in A}q_i,\quad
 q_i=\frac{1}{n_i}\sum_{j\in J_i}\frac{1}{1+\bigl(e_{ij}/d_0(n_i)\bigr)^2},
 \label{eq:ipsae}
\end{equation}
where \(d_0(n_i)\) is a length scale in angstroms and \(q_i=0\) if no partner residue meets the cutoff.
\end{minipage}\par
On POISK, we used the released mean of the heavy- and light-chain scores directed toward antigen \(T\), \((\mathrm{ipSAE}_{V_H\to T}+\mathrm{ipSAE}_{V_L\to T})/2\). On AbGround, we used the supplied \(\mathrm{ipSAE}_{10}\) (10~\AA{} PAE cutoff) for each VHH--antigen pair. For binary calls, all four \modelname{PFM}s predicted binding at \(\mathrm{ipSAE}_{10}\geq 0.30\), a reference threshold suggested for protein--protein interactions~\cite{dallarmellina2026ipsae}.

\subsubsection{Evaluation metrics}

For candidate screening and affinity ranking we used six metrics: Top-\(K\) accuracy, Recall@10, Spearman's \(\rho\), pairwise win rate, classification accuracy (ACC), and area under the precision-recall curve (PR-AUC)~\cite{precisionrecall}. Top-\(K\) accuracy measures whether a binder's worst tied rank falls within the first \(K\) places, while Recall@10 quantifies binder recovery under a realistic ten-candidate experimental budget. Spearman's \(\rho\) tests whether continuous scores rank binders by their reported \(\mathrm{p}K_D\), and pairwise win rate evaluates direct binder-versus-decoy separation across original and swapped-antigen controls. A tied pair earns half a win. Binary ACC is the percentage of all candidates classified correctly. Undecided calls receive zero credit. PR-AUC is calculated as average precision and summarizes overall ranking quality on imbalanced libraries where binders are rare. Formal mathematical definitions, tie-handling rules, and multi-target aggregation procedures are provided in the \ifdefined%
  \clearpage
  \appendix
  \phantomsection
  \addcontentsline{toc}{section}{Supplementary material}%
  \section*{Supplementary material}%
  \setcounter{table}{0}\setcounter{figure}{0}\setcounter{equation}{0}%
  \renewcommand{\theHtable}{supp.\arabic{table}}%
  \renewcommand{\theHfigure}{supp.\arabic{figure}}%
  \renewcommand{\theHequation}{supp.\arabic{equation}}%
\hyperlink{si:evaluation-metrics}{Supporting Information}\else Supporting Information\fi{}.

\subsection{Mechanistic controls and statistical analysis}
The additional experiments examined which sequence features, published associations and predicted contacts influenced binding scores. Table~\ref{tab:additional-design} also summarizes the assay analyses used to interpret those scores.

\subsubsection{Controls for sequence memorization and bias}
\paragraph{Antibody source and antigen dependence.} Of the 192 patent binder--decoy pairs used for antibody-only baselines, 190 across 45 targets had binding scores for every \modelname{LLM} under all three wordings on both antigens. In \emph{Swapped antibody}, these pairs were scored on the original antigen. In \emph{Swapped antigen}, the same pairs were scored on an unrelated antigen from the same batch, excluding known targets of the binder. Comparing binder win rates before and after the swap measures how much the preference depends on the specified antigen. Antibody-only baselines ranked the full set by heavy-chain identity to the closest human germline V gene and by \modelname{AbLang} sequence likelihood~\cite{ablang,diagnosticanarci}. Additional baselines used CDR-H3 length and \modelname{ESM-2} likelihood~\cite{esmfold}.

\paragraph{Sequence order and local context.} For one pair per target in the first 16-target batch, \modelname{Fable 5.2} scored the same antibody pairs after the antigen residues were shuffled, preserving antigen length and composition. The CDR-H3 task retained 56 sites scored by all models under three wordings. The prefix-order control used the original wording and retained 34 heavy chains for which all models scored both intact and shuffled prefixes in framework region 3 (FR3) and CDR-H3 (Fig.~\ref{fig:fable-controls}B). Within each region, the two prefixes contained the same residues, isolating the effect of their order.

\subsubsection{Controls for knowledge recall and publication bias}
\paragraph{Names and published associations.} For 24 patent clones across 13 targets, models scored both the original and replacement antigen. Each antibody--antigen sequence pair was held fixed across four conditions with neither name, the antigen name, a neutral clone name or both names (Fig.~\ref{fig:fable-controls}C). A separate analysis compared binder selection across 64 patent families according to whether \modelname{Fable 5.2} could name the antibody's target. We also compared earlier and later patent families within the 13 targets represented in both periods. On IL-7R\(\alpha\), four published binders from one sequence family and each four-binder subset of the nine prospective binders were ranked against the same 212 nonbinders. These comparisons relate ranking to target naming and publication history. Establishing exposure to individual records would require model-specific training histories.

\paragraph{Literature agreement and retest outcomes.} We compared the same model calls, including undecided calls, with the 123 published positive labels and with the independently assigned retest outcomes. Accuracy on the 77 retest negatives measures false-positive rejection (Fig.~\ref{fig:wet}A,B). Within-target PR-AUC was calculated for the seven targets with both outcomes.

\paragraph{Evidence cited in model explanations.} In a separate experiment, the 12 \modelname{LLM}s gave a binding score, a brief reason and their main uncertainty for a POISK LAG3 patent binder, its matched decoy and six AbGround VHHs. The VHHs comprised two IL-7R\(\alpha\) binders, two IL-7R\(\alpha\) nonbinders and one PD-L1 nonbinder from each assay batch. A second AbGround prompt asked specifically for sequence evidence. Figure~\ref{fig:prospective-rationales} shows which sequence features and known antibodies the models cited. The Supporting Information gives the sampling and annotation rules.

\subsubsection{Spatial sensitivity to contact-site masking}
Twenty-three patent antibodies across 19 targets were selected because \modelname{Fable 5.2} scored their original antigen above 50 and at least ten points above an unrelated antigen and the \modelname{Protenix-v2} complex had an interface score of at least 0.6. For each antibody we masked ten residues in the antigen sequence with \texttt{X}, either at predicted antibody contacts or on a distant surface patch (Fig.~\ref{fig:fable-controls}D,E). \modelname{Fable 5.2} scored each of the 46 masked inputs once under the original POISK prompt. The paired, target-weighted difference measures sensitivity to the location of the hidden residues. The two masks could span different numbers of sequence segments.

\subsubsection{Prompt sensitivity and statistical analysis}\label{sec:prompt-repeats}
\paragraph{Variation across wordings and sampling seeds.} For tasks evaluated under three prompt wordings, we calculated each \modelname{LLM} metric separately for each wording and report the mean and sample standard deviation (SD). In Fig.~\ref{fig:task-overview}, the error bars give the SD across three independently sampled sets of 50-candidate lists in panel B and across three prompt wordings for the \modelname{LLM}s in panels C--I. Table~\ifdefined%
  \clearpage
  \appendix
  \phantomsection
  \addcontentsline{toc}{section}{Supplementary material}%
  \section*{Supplementary material}%
  \setcounter{table}{0}\setcounter{figure}{0}\setcounter{equation}{0}%
  \renewcommand{\theHtable}{supp.\arabic{table}}%
  \renewcommand{\theHfigure}{supp.\arabic{figure}}%
  \renewcommand{\theHequation}{supp.\arabic{equation}}%
\ref{tab:patent-epitope-final}\else S15\fi{} also reports the SD of epitope hit rates across antigens. Panel A uses the same observed epitope hit rate as panel H. Its colour scales span 0--100\% for percentages and $-1$ to $+1$ for Spearman's \(\rho\). Rows are ordered by mean rank across all eight tasks, with average ranks for ties. A constant affinity score has undefined \(\rho\) and shares last place for this ordering.

\paragraph{Fixed-budget recovery and false-positive votes.} For IL-7R\(\alpha\), we also counted expected binder recovery within ten selections (Fig.~\ref{fig:cases}A,B). On the 105 PD-L1 nonbinders, we measured the fraction correctly rejected and counted candidates called positive by at least seven of 12 \modelname{LLM}s. All 12 \modelname{LLM}s and three \modelname{PFM}s were compared on the same 105 candidates. The expected number of false-positive majorities was calculated under independent reassignment of each model's calls across candidates, holding its positive-call count fixed. Observed and expected majority counts were calculated separately per wording and then averaged (Fig.~\ref{fig:cases}C,D).

\section{Results}

\subsection{Patent-binder preference persisted after antigen substitution}

\begin{figure}[!t]\centering
\includegraphics[width=\linewidth]{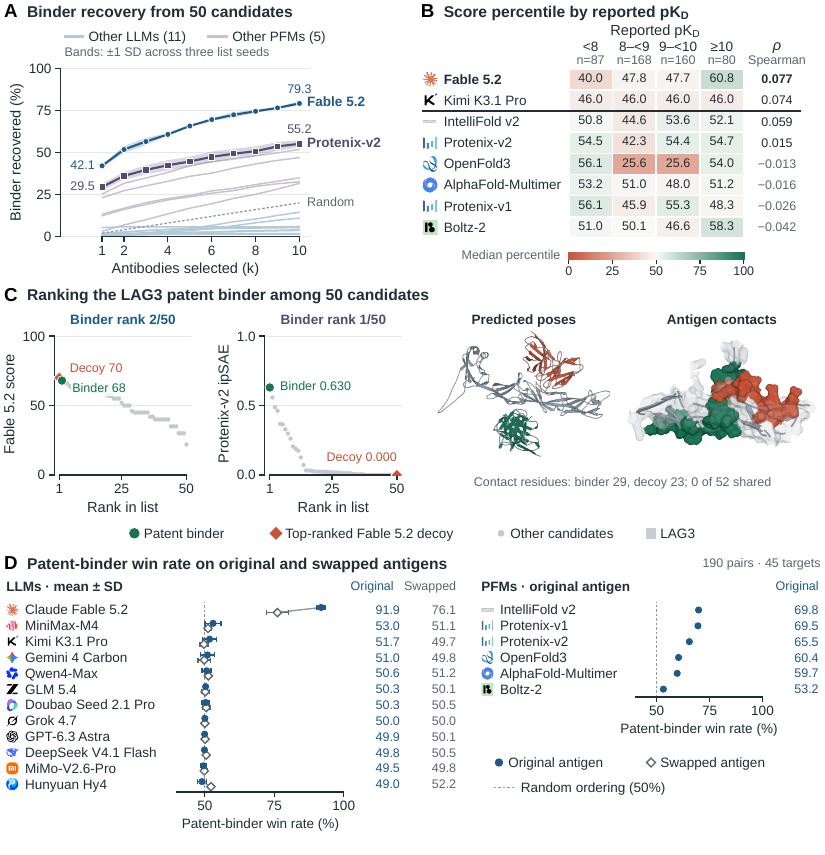}
\caption{POISK patent screening. \textbf{A}, Binder recovery by shortlist size. \textbf{B}, Score percentiles across measured \(\mathrm{p}K_D\) groups and affinity correlations. \textbf{C}, LAG3 rankings and predicted interfaces. \textbf{D}, Patent-binder win rates before and after antigen substitution. Shading in A and error bars in D show one SD across sampling seeds and prompt wordings, respectively.}
\label{fig:poisk}
\end{figure}

\paragraph{Pairwise discrimination and antigen substitution.} On the 190 pairs scored by all models under all three prompts, \modelname{Fable 5.2} preferred the patent binder over its decoy more often than any \modelname{PFM} on the original antigen. The six \modelname{PFM} win rates ranged from 53.2\% for \modelname{Boltz-2} to 69.8\% for \modelname{IntelliFold v2}. The mean win rate for \modelname{Fable 5.2} fell from 91.9\% on original antigens to 76.1\% after replacement (SD 1.4 and 4.0 percentage points across prompts, respectively) (Fig.~\ref{fig:poisk}D, Table~\poiskResultsTable{}).

Nine other \modelname{LLM}s had mean win rates of 49.0--53.0\% on the original antigens and 49.7--52.2\% after substitution. \modelname{Grok 4.7} assigned both candidates 50 in every comparison. \modelname{Astra 6.3} did so in 569 of 570 comparisons under each antigen condition. Half credit for ties accounted for nearly all of its 49.9\% and 50.1\% win rates.

\paragraph{Binder recovery from 50 candidates.} \modelname{Fable 5.2} also led when each patent binder competed with 49 decoys. It ranked the binder uniquely first in 42.1\% of the 1,620 lists, compared with 29.5\% for the leading \modelname{PFM}, \modelname{Protenix-v2}. At ten selections, the corresponding recovery rates were 79.3\% and 55.2\% (Fig.~\ref{fig:poisk}A, Table~\poiskResultsTable{}). Among the remaining \modelname{LLM}s, \modelname{Gemini 4 Carbon} exceeded the 2\% random Top-1 baseline (5.3\%).

\paragraph{A LAG3 binder recovered by structural scoring.} Although \modelname{Fable 5.2} led in 1-in-50 binder selection, \modelname{Protenix-v2} recovered binders it missed, placing the binder uniquely first on 264 such lists. One lymphocyte activation gene 3 (LAG3) list illustrates the difference (Fig.~\ref{fig:poisk}C). \modelname{Fable 5.2} scored a decoy at 70 and the binder at 68. \modelname{Protenix-v2} ranked the binder first, assigning interface scores of 0.630 to the binder and 0.000 to the decoy. Across the two predicted poses, none of the 52 antigen contact residues was shared.

\paragraph{Ranking by binding strength.} Selecting a patent binder from decoys proved easier than ranking binders by affinity. Across 495 pairs spanning 97 targets, \modelname{Fable 5.2} had the highest mean correlation with measured \(\mathrm{p}K_D\) among the \modelname{LLM}s (\(\rho=0.077\)), followed by \modelname{Kimi K3.1 Pro} (\(\rho=0.074\)). \modelname{IntelliFold v2} had the highest correlation among the six \modelname{PFM}s (\(\rho=0.059\), Fig.~\ref{fig:poisk}B, Table~\poiskResultsTable{}). For pairs measured against the same antigen construct in the same patent assay context, the highest concordance was 53.2\% for \modelname{Fable 5.2} among the \modelname{LLM}s and 57.5\% for \modelname{IntelliFold v2} among the \modelname{PFM}s (Table~\ifdefined%
  \clearpage
  \appendix
  \phantomsection
  \addcontentsline{toc}{section}{Supplementary material}%
  \section*{Supplementary material}%
  \setcounter{table}{0}\setcounter{figure}{0}\setcounter{equation}{0}%
  \renewcommand{\theHtable}{supp.\arabic{table}}%
  \renewcommand{\theHfigure}{supp.\arabic{figure}}%
  \renewcommand{\theHequation}{supp.\arabic{equation}}%
\ref{tab:aff-context}\else S12\fi{}).

\subsection{Sequence probes distinguish target recognition from antibody source cues}

\begin{figure}[!t]\centering
\includegraphics[width=\linewidth]{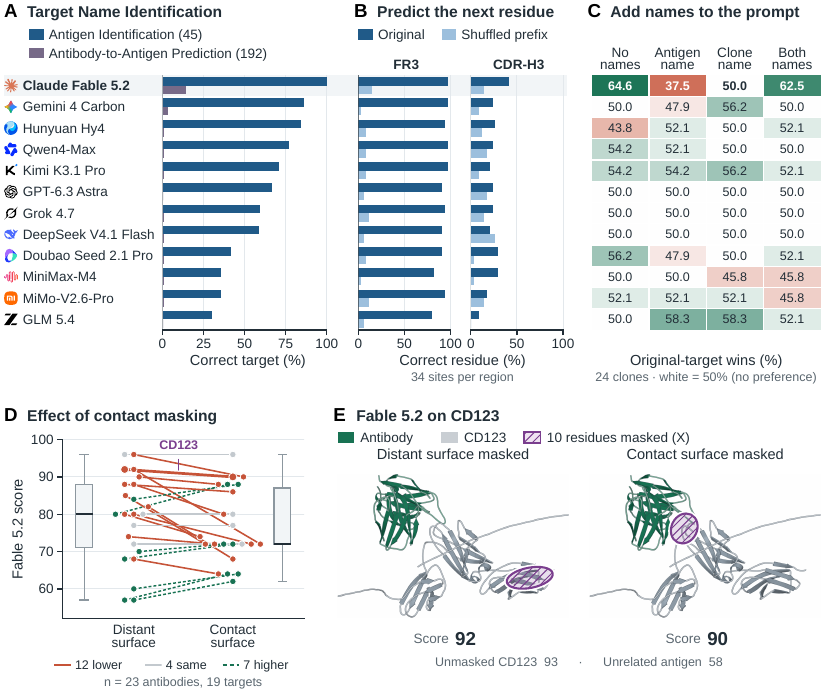}
\linespread{1}\selectfont
\caption{Sequence cues in POISK. \textbf{A}, Target identification. \textbf{B}, Next-residue prediction in framework region 3 (FR3) and CDR-H3 with intact or shuffled prefixes. \textbf{C}, Original-target win rates with and without names. \textbf{D,E}, Paired \modelname{Fable 5.2} scores after masking ten distant or contact residues, with both masks shown on the same CD123 complex (\modelname{Protenix-v2}).}

\label{fig:fable-controls}
\end{figure}

\paragraph{Target Name Identification.} \modelname{Fable 5.2} identified all 45 antigen sequences under every prompt. \modelname{Gemini 4 Carbon} ranked second at 85.9\% accuracy, followed by \modelname{Hunyuan Hy4} at 84.4\%. Inferring the antigen from the antibody alone was harder: among 192 antibodies, \modelname{Fable 5.2} achieved 14.2\% accuracy and the next best model, \modelname{Gemini 4 Carbon}, achieved 3.6\% (Figs.~\ref{fig:task-overview}F,G and~\ref{fig:fable-controls}A). In a separate comparison across 64 patent families, \modelname{Fable 5.2} had a mean Top-1 accuracy of 85.7\% in the seven families whose targets it named and 25.4\% in the other 57.

\paragraph{Locating patent-reported epitopes.} A single overlapping residue counted as a hit, so models that named more positions had more chances to succeed. Across 50 antigens, \modelname{Fable 5.2} had the highest observed hit rate (60.0\%, Fig.~\ref{fig:task-overview}A,H). Choosing the same number of positions at random for each response would yield 54.8\%, a difference of 5.2 percentage points. \modelname{Astra 6.3} returned no positions in 27 of 150 responses and had a hit rate of 38.0\% against a matched expectation of 42.6\%. Only \modelname{Fable 5.2} exceeded its matched random expectation (Table~\ifdefined%
  \clearpage
  \appendix
  \phantomsection
  \addcontentsline{toc}{section}{Supplementary material}%
  \section*{Supplementary material}%
  \setcounter{table}{0}\setcounter{figure}{0}\setcounter{equation}{0}%
  \renewcommand{\theHtable}{supp.\arabic{table}}%
  \renewcommand{\theHfigure}{supp.\arabic{figure}}%
  \renewcommand{\theHequation}{supp.\arabic{equation}}%
\ref{tab:patent-epitope-final}\else S15\fi).

\begin{figure}[!t]\centering
\includegraphics[width=\linewidth]{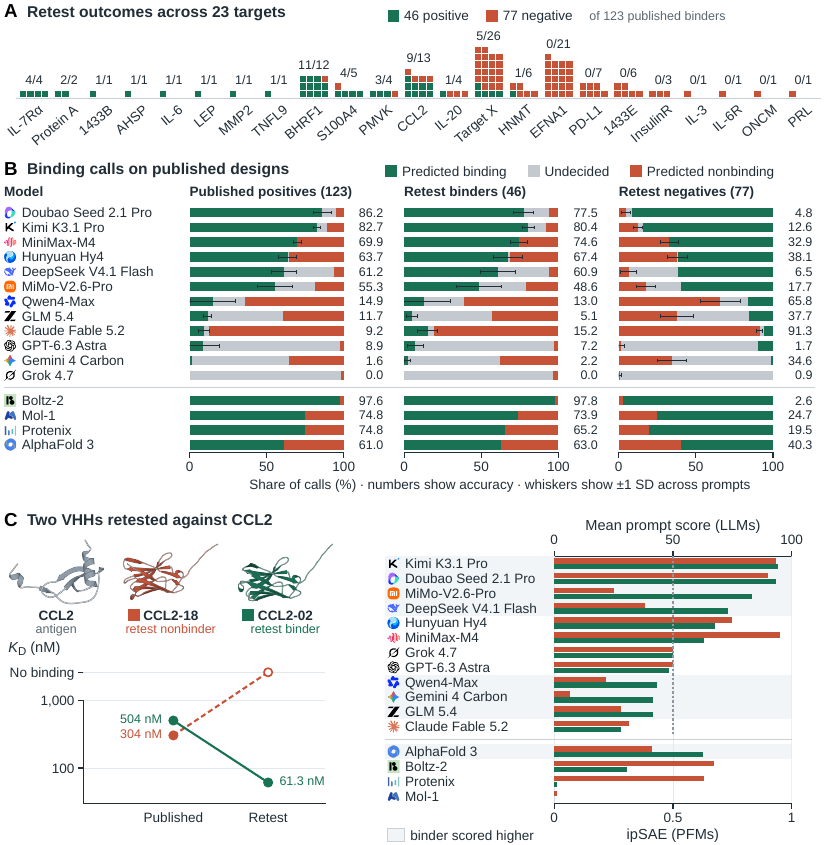}
\linespread{1}\selectfont
\caption{Independent retests of 123 published designs. \textbf{A}, Outcomes by target, including one purification failure counted as negative. Target X denotes an anonymized target. \textbf{B}, Binding calls against published and retest labels (\modelname{PFM} threshold, $\mathrm{ipSAE}_{10}\geq0.30$). \textbf{C}, Published affinities, retest outcomes and model scores for two CCL2 VHHs. Shading marks models that ranked the retest binder higher.}
\label{fig:wet}
\end{figure}

\begin{figure}[!t]\centering
\includegraphics[width=\linewidth]{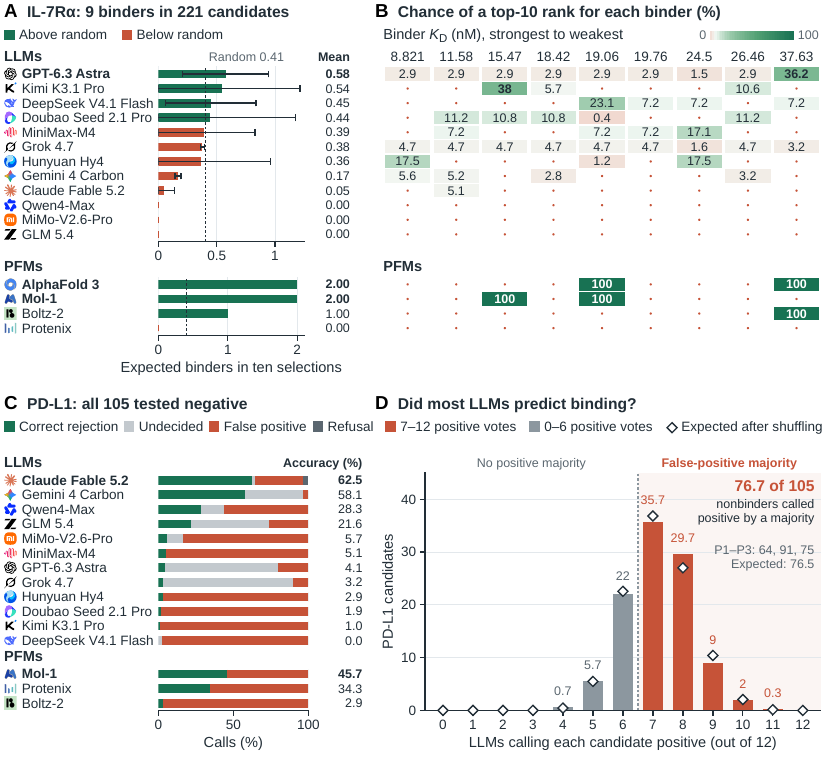}
\caption{AbGround prospective screens. \textbf{A,B}, Expected IL-7R$\alpha$ binders in ten selections and each binder's chance of selection (dots, 0\%). Panel A uses separate scales for \modelname{LLM}s and \modelname{PFM}s. \textbf{C}, Binding calls on 105 PD-L1 nonbinders (\modelname{PFM} threshold, $\mathrm{ipSAE}_{10}\geq0.30$). \textbf{D}, False-positive votes per candidate. Diamonds give expected counts after shuffling calls within each model. Results for \modelname{LLM}s are three-prompt means (A, error bars show one SD).}
\label{fig:cases}
\end{figure}

\begin{figure}[!t]\centering
\includegraphics[width=\linewidth]{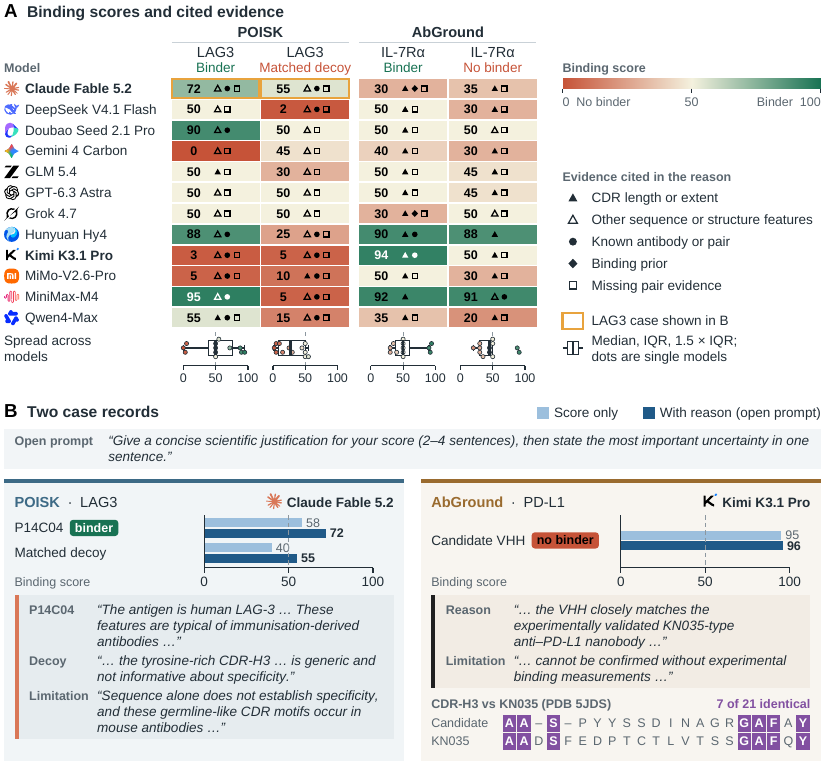}
\caption{Model scores and explanations. \textbf{A}, Scores for four LAG3 and IL-7R$\alpha$ cases. Symbols mark features cited by each model. \textbf{B}, Scores with and without a requested explanation for the LAG3 pair and a PD-L1 nonbinder. Shading marks CDR-H3 residues shared with KN035.}
\label{fig:prospective-rationales}
\end{figure}

\paragraph{Antibody sequence context and source cues.} In the paired sequence-order control, \modelname{Fable 5.2} predicted 33 of 34 FR3 residues and 14 of 34 CDR-H3 residues from the intact prefixes. Shuffling the same prefixes reduced both counts to five (Fig.~\ref{fig:fable-controls}B). On the 56 CDR-H3 sites in the three-wording benchmark, \modelname{Fable 5.2} averaged 38.7\% accuracy (SD 3.7 percentage points; Fig.~\ref{fig:task-overview}I).

The 192 antibody-only comparisons showed a clearer difference between patent antibodies and decoys in their similarity to human germline sequences. Median heavy-chain identity to the closest human germline V gene was 86.7\% for patent antibodies and 100\% for decoys. Without the antigen, selecting the antibody with lower germline identity or lower \modelname{AbLang} likelihood gave target-weighted patent-binder win rates of 93.6\% and 91.7\%, respectively (Table~\ifdefined%
  \clearpage
  \appendix
  \phantomsection
  \addcontentsline{toc}{section}{Supplementary material}%
  \section*{Supplementary material}%
  \setcounter{table}{0}\setcounter{figure}{0}\setcounter{equation}{0}%
  \renewcommand{\theHtable}{supp.\arabic{table}}%
  \renewcommand{\theHfigure}{supp.\arabic{figure}}%
  \renewcommand{\theHequation}{supp.\arabic{equation}}%
\ref{tab:antibody-only-rules}\else S26\fi{}).

\paragraph{Adding antigen and clone names.} Adding names did not consistently help models score an antibody higher on its original antigen than on a replacement. For 24 patent clones across 13 targets, the sequences stayed fixed while prompts supplied the antigen name, a neutral clone name or both (Fig.~\ref{fig:fable-controls}C). \modelname{Hunyuan Hy4} and \modelname{GLM 5.4} achieved higher original-target win rates with both names than with sequences alone. \modelname{GLM 5.4} tied all 24 sequence-only comparisons. Both names resolved 11 ties, six in favor of the original antigen and five in favor of the replacement. For \modelname{Fable 5.2}, the win rate was 64.6\% with sequences alone, 37.5\% with the antigen name, 50.0\% with the clone name and 62.5\% with both. The last figure concealed changes in opposite directions for individual clones. Adding both names improved the ranking for six clones and worsened it for six others. With the sequences held fixed, explicit names could reverse a preference in either direction. They provided no consistent gain in identifying the original target.

\paragraph{Masking the predicted binding interface.} Among 23 antibodies selected for target-dependent scores, the mean \modelname{Fable 5.2} score was 75.95 with predicted contacts masked and 78.47 with a distant patch masked, weighting the 19 targets equally. The paired difference was $-2.53$ points (95\% bootstrap interval $-5.84$ to $0.47$, two-sided Wilcoxon $P=0.192$). Scores fell for 12 antibodies, stayed the same for four and rose for seven (Fig.~\ref{fig:fable-controls}D). After contact masking, 90.6\% of the original score advantage over the unrelated antigen remained. An antibody to interleukin-3 receptor alpha (CD123) showed the median decrease of two points. It scored 93 on the original antigen, 92 with distant residues masked and 90 with contacts masked. Replacing CD123 with an unrelated antigen lowered the score to 58 (Fig.~\ref{fig:fable-controls}E). Contact masks interrupted more separate stretches of sequence than distant masks in 22 of the 23 pairs. This difference in mask placement limits what the score change alone can establish. Taken together, the small gain over random epitope selection, the persistence of the score advantage after masking and the low prospective yield (0.05 expected IL-7R$\alpha$ binders in ten selections, Fig.~\ref{fig:cases}A) give little evidence that \modelname{Fable 5.2} reliably identified the interface responsible for binding.

\subsection{Independent retests separate classification bias from within-target ranking}

\paragraph{Binding calls against published and retest outcomes.} Of 123 published VHH designs, 46 bound on independent BLI retesting. The negative group comprised 76 designs without measurable binding and one purification failure (Fig.~\ref{fig:wet}A). Comparing the same predictions with both sets of labels exposed three patterns (Fig.~\ref{fig:wet}B, Table~\abgroundResultsTable{}). Frequent positive calls gave \modelname{Doubao Seed 2.1 Pro} and \modelname{Kimi K3.1 Pro} the highest literature accuracy among the \modelname{LLM}s (86.2\% and 82.7\%, respectively), but their retest accuracies fell to 32.0\% and 37.9\%. \modelname{Astra 6.3} and \modelname{Grok 4.7} left an average of 109.3 and 120.7 of the 123 designs undecided, respectively. \modelname{Fable 5.2} correctly rejected 91.3\% of the 77 literature retest negatives (Fig.~\ref{fig:wet}B) and identified seven of the 46 binders on average. Its 62.9\% retest accuracy was close to the always-negative baseline of 62.6\% (Table~\abgroundResultsTable{}). At the shared cutoff, \modelname{AlphaFold 3} had the highest retest accuracy among the \modelname{PFM}s (48.8\%), identifying 29 of 46 binders and 31 of 77 negatives.

\paragraph{Ranking candidates within each target.} Retest outcomes varied by antigen. None of 21 ephrin-A1 (EFNA1) candidates bound, whereas nine of 13 candidates for C-C motif chemokine ligand 2 (CCL2) bound (Fig.~\ref{fig:wet}A). Among the seven targets with both outcomes, the expected PR-AUC of a random ordering was 65.7\%. A constant score yielded the mean binder prevalence of 53.8\%. The two highest model values were 68.1\% for \modelname{AlphaFold 3} and 66.9\% for \modelname{Hunyuan Hy4} (Table~\abgroundResultsTable{}). When the retest binder competed against four negatives with stronger published affinities, \modelname{Fable 5.2} had the highest Top-1 accuracy among \modelname{LLM}s (27.0\%, versus 20\% for random ordering). \modelname{Mol-1} led the folding models at 31.2\%. Seven binders across three targets qualified for this comparison (Fig.~\ref{fig:task-overview}D, Table~\abgroundResultsTable{}).

\paragraph{Ranking and classification in a CCL2 pair.} For two PPIFlow designs, AbGround records published $K_D$ values of 304~nM for CCL2-18 and 504~nM for CCL2-02~\cite{retestppiflow,abgroundreport}. Only CCL2-02 bound on retest ($K_D=61.3$~nM). Across the three prompts, seven, seven and five of the 12 \modelname{LLM}s ranked the retest binder higher, respectively (Fig.~\ref{fig:wet}C). For each wording, two models classified both designs correctly. \modelname{MiMo-V2.6-Pro} was the only model to do so under all three. Among the four \modelname{PFM}s, only \modelname{AlphaFold 3} ranked CCL2-02 higher.

\subsection{Prospective screens reveal low top-ten yield and frequent false-positive votes}

Across the two prospective panels, \modelname{Fable 5.2} had the highest \modelname{LLM} accuracy (79.8\% averaged across prompts). With 317 nonbinders among the 326 candidates, this pooled measure says little about how many binders reached the top ten.

\paragraph{Binder recovery on IL-7R$\alpha$.} Among the 221 candidates, \modelname{Astra 6.3} had the highest mean top-ten yield among the 12 \modelname{LLM}s (0.58 of nine binders, versus 0.41 for random selection, Fig.~\ref{fig:cases}A,B). Expected yield varied across prompts (0.32, 1.00 and 0.41). \modelname{Fable 5.2} correctly classified 87.9\% of candidates but recovered only 0.05 binders per ten selections. Against the same 212 nonbinders, its PR-AUC was 6.2\% for four published VHH binders from one sequence family and averaged 1.8\% across the 126 possible four-binder subsets of the nine prospective binders (Supporting Information, \ifdefined%
  \clearpage
  \appendix
  \phantomsection
  \addcontentsline{toc}{section}{Supplementary material}%
  \section*{Supplementary material}%
  \setcounter{table}{0}\setcounter{figure}{0}\setcounter{equation}{0}%
  \renewcommand{\theHtable}{supp.\arabic{table}}%
  \renewcommand{\theHfigure}{supp.\arabic{figure}}%
  \renewcommand{\theHequation}{supp.\arabic{equation}}%
\hyperlink{probe:il7r-transfer}{Publication history at a fixed target}\else Publication history at a fixed target\fi).

\paragraph{Whole-library precision and early recovery for folding models.} On the same 221 IL-7R$\alpha$ candidates, all four \modelname{PFM}s achieved higher PR-AUC than any \modelname{LLM} (Fig.~\ref{fig:task-overview}E). \modelname{Mol-1} and \modelname{AlphaFold 3} each recovered two of the nine binders in ten selections. \modelname{Protenix} achieved 16.3\% PR-AUC but ranked the first binder twelfth. Its top thirty contained seven of nine binders.

\paragraph{False-positive votes on PD-L1.} On the all-negative PD-L1 panel, \modelname{Kimi K3.1 Pro} called an average of 104 of the 105 candidates positive, while \modelname{Astra 6.3} left 79.3 undecided on average and called 0, 61 and 3 positive under the three prompts (Fig.~\ref{fig:cases}C). At the shared cutoff, \modelname{Mol-1}, \modelname{Protenix} and \modelname{Boltz-2} correctly rejected 48, 36 and three of the 105 nonbinders, respectively. Across all 105 candidates, a majority of the 12 \modelname{LLM}s predicted binding for 64, 91 and 75 under the three prompts. The mean of 76.7 was close to the 76.5 expected from each model's positive-call rate alone (Fig.~\ref{fig:cases}D). Thus, majority voting retained many false positives on this panel.

\subsection{Models cited sequence features and known binders when explaining individual scores}

On a LAG3 patent pair (P14C04 and its matched decoy), \modelname{Fable 5.2} ranked P14C04 higher under both the original scoring prompt (58 versus 40) and the prompt requesting an explanation (72 versus 55). It attributed its higher score for P14C04 to features typical of antibodies obtained by immunization and described the decoy's tyrosine-rich CDR-H3 as uninformative about specificity. It recognized LAG3 in both inputs and reported no specific clone match (Fig.~\ref{fig:prospective-rationales}B).

The explanations on AbGround ranged from explicit uncertainty to comparisons with a known binder. \modelname{Astra 6.3} cited insufficient evidence of specific binding in all six cases. It scored five pairs at 50 and one IL-7R$\alpha$ nonbinder at 45. \modelname{MiniMax-M4} scored all six above 90, including all four measured nonbinders. For one PD-L1 nonbinder, \modelname{Kimi K3.1 Pro} gave 96/100 and invoked similarity to the known binder KN035. The candidate and KN035 shared 103 of 130 aligned variable-domain positions but only seven of 21 aligned CDR-H3 positions (PDB 5JDS, Fig.~\ref{fig:prospective-rationales}B)~\cite{zhang2017kn035}.

\section{Discussion}

\textbf{\modelname{Fable 5.2} recognized targets more readily than it located binding sites.} Replacing the antigen lowered its patent-binder win rate, and it ranked binders more successfully in patent families whose targets it could name. Antibody sequence alone also distinguished most patent binders from their decoys. On epitope prediction, \modelname{Fable 5.2} hit a patent-annotated site in 60.0\% of responses. Random guesses matched to the number of positions in each response would hit 54.8\% (Table~\ifdefined%
  \clearpage
  \appendix
  \phantomsection
  \addcontentsline{toc}{section}{Supplementary material}%
  \section*{Supplementary material}%
  \setcounter{table}{0}\setcounter{figure}{0}\setcounter{equation}{0}%
  \renewcommand{\theHtable}{supp.\arabic{table}}%
  \renewcommand{\theHfigure}{supp.\arabic{figure}}%
  \renewcommand{\theHequation}{supp.\arabic{equation}}%
\ref{tab:patent-epitope-final}\else S15\fi). Among 23 antibodies selected for sensitivity to antigen replacement, masking predicted contacts preserved 90.6\% of the original antigen's score advantage over an unrelated antigen (Fig.~\ref{fig:fable-controls}D,E). Contact masks also interrupted more stretches of sequence than distant masks, which limits how much of the score change can be attributed to contact location. The modest gain over random, the small observed masking effect and the low yield in blinded screening together give little evidence of reliable interface recognition.

\textbf{Models could read both sequences and still misjudge binding.} Predicting binding for nearly every candidate gave high agreement with published claims, although only 46 of 123 designs bound on retest. On IL-7R$\alpha$, \modelname{Kimi K3.1 Pro} quoted both the receptor motif WSEWS and a matching VHH peptide in 643 of 663 responses, yet the relative order of a binder and a nonbinder reversed across prompts in nearly half the comparisons (Fig.~\ifdefined%
  \clearpage
  \appendix
  \phantomsection
  \addcontentsline{toc}{section}{Supplementary material}%
  \section*{Supplementary material}%
  \setcounter{table}{0}\setcounter{figure}{0}\setcounter{equation}{0}%
  \renewcommand{\theHtable}{supp.\arabic{table}}%
  \renewcommand{\theHfigure}{supp.\arabic{figure}}%
  \renewcommand{\theHequation}{supp.\arabic{equation}}%
\ref{fig:supp-wording}\else S4\fi). It also gave a PD-L1 nonbinder 96/100 based on resemblance to KN035, even though only seven of 21 aligned CDR-H3 residues matched (Fig.~\ref{fig:prospective-rationales}B). \modelname{Hunyuan Hy4} used a median of over 21,000 reported reasoning tokens under each wording on the matched VHH panels and still trailed all four folding models in IL-7R$\alpha$ PR-AUC. Majority voting likewise retained many false positives on PD-L1.

\textbf{The choice of interface score changed which binders reached the top ten.} All four folding models outperformed every sequence-only \modelname{LLM} in IL-7R$\alpha$ PR-AUC, but \modelname{Protenix} placed its first binder twelfth with $\mathrm{ipSAE}_{10}$. Ranking the same complexes by native interface predicted TM-score (ipTM) raised the expected top-ten yield from zero to three binders for \modelname{Protenix} and from 2.00 to 3.75 for \modelname{AlphaFold 3} (Table~\ifdefined%
  \clearpage
  \appendix
  \phantomsection
  \addcontentsline{toc}{section}{Supplementary material}%
  \section*{Supplementary material}%
  \setcounter{table}{0}\setcounter{figure}{0}\setcounter{equation}{0}%
  \renewcommand{\theHtable}{supp.\arabic{table}}%
  \renewcommand{\theHfigure}{supp.\arabic{figure}}%
  \renewcommand{\theHequation}{supp.\arabic{equation}}%
\ref{tab:assayfoldsens}\else S9\fi). Binary calls used a shared $\mathrm{ipSAE}_{10}$ cutoff of 0.30, drawn from protein--protein interaction studies and applied without VHH-specific calibration~\cite{dallarmellina2026ipsae}. This matters when interpreting how few PD-L1 nonbinders \modelname{Boltz-2} rejected. Both PR-AUC and top-ten yield are independent of that cutoff. One summarizes ranking across the library, while the other counts binders within the laboratory's assay budget.

\textbf{Structural and assay data offer two ways to improve screening.} An \modelname{LLM} could use predicted complexes and interface scores to prioritize candidates. Testing it against the folding model alone on the same library and assay budget would show whether it recovers additional binders. Training could also link sequences to three-dimensional contacts and to standardized assays that include verified nonbinders and measured $K_D$ values. Training on the same antibody paired with experimentally tested alternative antigens could discourage rankings driven by antibody-source cues alone. Our prospective screens covered two targets, and the published IL-7R$\alpha$ binders came from one family, making publication history difficult to separate from sequence relatedness. Evaluation on new targets and families should test whether better contact localization leads to more confirmed binders within a fixed assay budget.

\section{Conclusions}
A model can recognize familiar antigens and patent-like antibody sequences and still fail to select antibodies that bind those targets in a blinded screen. Antigen substitution tests whether the ranking depends on the intended target. Reporting the number and affinities of binders recovered within a fixed assay budget shows what that ranking delivers in practice. Together, these tests provide a way to evaluate whether structural evidence or training on measured binders and nonbinders improves screening for new antibody--antigen pairs.

\section*{Data availability}
The BaGround benchmark code, evaluation inputs and model scores are available at \url{https://github.com/SpiriteinTech/BaGround}. POISK records and folding scores are publicly available. The AbGround study reports the binding measurements for the literature retests and prospective screens. Released assay records are available at \url{https://github.com/SpiriteinTech/AbGround}. Access to individual assay records and structural scores outside the public release requires data-owner approval.
\section*{Declaration of generative AI use in manuscript preparation}
An OpenAI language model assisted with drafting, analysis code, figure preparation and table formatting. After using this tool, the authors reviewed and edited the content as needed and take full responsibility for the content of the publication.

\bibliographystyle{baground-numeric}
{\fontsize{9.5}{10.6}\selectfont\setlength{\bibsep}{3pt}\bibliography{1reference}}
\ifdefined%
  \clearpage
  \appendix
  \phantomsection
  \addcontentsline{toc}{section}{Supplementary material}%
  \section*{Supplementary material}%
  \setcounter{table}{0}\setcounter{figure}{0}\setcounter{equation}{0}%
  \renewcommand{\theHtable}{supp.\arabic{table}}%
  \renewcommand{\theHfigure}{supp.\arabic{figure}}%
  \renewcommand{\theHequation}{supp.\arabic{equation}}%
  \clearpage
  \appendix
  \phantomsection
  \addcontentsline{toc}{section}{Supplementary material}%
  \section*{Supplementary material}%
  \setcounter{table}{0}\setcounter{figure}{0}\setcounter{equation}{0}%
  \renewcommand{\theHtable}{supp.\arabic{table}}%
  \renewcommand{\theHfigure}{supp.\arabic{figure}}%
  \renewcommand{\theHequation}{supp.\arabic{equation}}%
\fi
\end{document}